\pdfoutput=1

\PassOptionsToPackage{svgnames}{xcolor}
\PassOptionsToPackage{table}{xcolor}
\documentclass[letterpaper,12pt,reqno]{article}
\usepackage[markup=underlined]{changes}
\RequirePackage{etex}

\usetikzlibrary{patterns}
\usepackage{makecell}
\usetikzlibrary{decorations.pathreplacing}
\usepackage{placeins}   
\usepackage{etex}
\usepackage{graphicx}
\usepackage{amsmath}
\usepackage{amssymb}
\usepackage{amsfonts}
\usepackage{titlesec}
\usepackage{pictex}
\usepackage{comment}
\usepackage{caption}
\usepackage{subcaption}
\usepackage{amsthm}
\usepackage{graphics,epsfig,verbatim,bm,latexsym,url,amsbsy}
\usepackage{rotating}
\usepackage{wrapfig}
\usepackage[authoryear,round]{natbib}
\usepackage{float}
\usepackage{mathrsfs}
\usepackage{multirow}
\usepackage{array}
\usepackage{bigints}
\usepackage{bbm}
\usepackage[ruled,vlined]{algorithm2e}
\usepackage{soul}
\usepackage{mathtools,nccmath}
\usepackage{enumitem}
\usepackage[table]{xcolor}
\usepackage{hhline}
\usepackage{pgfplots}
\pgfplotsset{compat=1.18}
\usetikzlibrary{arrows.meta}
\pgfplotsset{
    dompanel/.style={
    x=0.58cm, y=0.85cm,
    axis lines=middle,
    axis line style={-{Latex[length=2mm]}, gray},
    xmin=0, xmax=11.4, ymin=-3.5, ymax=5.9,
    xtick={0,2,5,10},
    xticklabels={$\underline{V}$,$p^*$,$v_0$,$\overline{V}$},
    ytick=\empty,
    tick style={black, thin},
    clip=false,
  }
}

\usepackage{hyperref}
\hypersetup{
	colorlinks=true,
	linkcolor={red!70!black},
	citecolor={blue!70!black},
	filecolor=magenta,      
	urlcolor={blue!70!black},
}
\hypersetup{
  pdftitle={Robustness and Simple Contracts in Sequential Screening},
  pdfauthor={Sivakorn Sanguanmoo}
}
\usepackage{mathpazo} 
\usepackage{booktabs}

\usepackage[nameinlink,noabbrev,sort,capitalise]{cleveref}

\DeclarePairedDelimiterX{\inp}[2]{\langle}{\rangle}{#1, #2}

\newcommand{\Ex}{\mathbb{E}}

\newcommand{\e}{\epsilon}

\renewcommand{\Pr}{\mathbb{P}}

\DeclareSymbolFont{largesymbolsA}{U}{txexa}{m}{n}
\DeclareMathSymbol{\varprod}{\mathop}{largesymbolsA}{16}

\theoremstyle{definition} 
\theoremstyle{definition} 
\theoremstyle{definition} \newtheorem{corollary}{Corollary}

\theoremstyle{definition} 
\theoremstyle{definition} \newtheorem{definition}{Definition}
\theoremstyle{definition} 
\theoremstyle{plain} 
\theoremstyle{plain} \newtheorem{lemma}{Lemma}

\theoremstyle{plain}\newtheorem{theorem}{Theorem}
\theoremstyle{plain}\newtheorem{proposition}{Proposition}

\theoremstyle{definition} 
\theoremstyle{definition} 
\theoremstyle{definition} 
\theoremstyle{definition} 

\theoremstyle{definition} 
\theoremstyle{definition} 
\theoremstyle{definition} 
\theoremstyle{definition} 
\theoremstyle{definition} 
\theoremstyle{definition} 

\theoremstyle{definition} 
\theoremstyle{definition} \newtheorem{observation}{Observation}

\usepackage{mathtools}
\usepackage[letterpaper, left=2.5cm,right=2.5cm,top=2cm,bottom=2cm, includefoot,heightrounded]{geometry}
\usepackage{setspace}
\titleformat{\section}
		{\scshape \bfseries\center}
         {\thesection}
        {0.5em}
        {}
        []

\titleformat{\subsection}[runin]
        {\normalfont\bfseries}
        {\thesubsection}
        {0.5em}
        {\addperiod}
        []
\newcommand{\addperiod}[1]{#1.}

\titleformat{\paragraph}[runin]
		{\normalfont\bfseries}
         {}
        {0}
        {}
        []

\titlespacing*{\paragraph}{0pt}{1ex}{2ex}

\expandafter\def\expandafter\normalsize\expandafter{
    \normalsize%
    \setlength\abovedisplayskip{3pt}%
    \setlength\belowdisplayskip{3pt}%
    \setlength\abovedisplayshortskip{-10pt}%
    \setlength\belowdisplayshortskip{10pt}%
}

\title{Robustness and Simple Contracts in Sequential Screening}
\date{This version: \today \\ \href{https://drive.google.com/file/d/1EyRhhLXaS1ZZC1jXLyzKiaheSbjlavnS/view?usp=sharing}{Click here for the most recent version}}
\author{\makebox[.3\linewidth]{{Sivakorn Sanguanmoo}\thanks{MIT Department of Economics; email: \protect\texttt{sanguanm@mit.edu} \newline I am especially grateful to Stephen Morris, Parag Pathak, and Alexander Wolitzky for their guidance and support, and for suggestions which substantially improved this paper. I also thank Ian Ball, Gabriel Carroll, Yifan Dai, Piotr Dworczak, Eric Gao, Andrew Koh, Haruki Kono, Ellen Muir, Nancy Wang, and Weijie Zhong as well as audiences at the MIT Theory Lunch and Northwestern Economics-Kellogg Summer School in Economic Theory Workshop 2026 for valuable comments.} } \\ \emph{Job Market Paper}}

\begin{document}
\maketitle
\begin{abstract}
    Sellers often contract with buyers before buyers learn their valuations, but observed contracts are usually simpler than the theory of Bayesian sequential screening predicts. To explain this gap, we study a sequential-screening environment in which the seller knows the buyer’s initial willingness to pay and the distribution of his final valuation (demand), but not how the buyer learns. The seller maximizes her worst-case profit over all information structures consistent with what she knows. Under natural conditions on cost and the shape of demand, a single refund contract that the buyer always accepts is essentially the unique robustly optimal mechanism. When these conditions fail, a menu of non-refundable and refundable contracts can dominate all single refund contracts. We quantify how much the seller gains from knowing how the buyer learns and show that this knowledge can also raise total welfare.
\end{abstract}

\newpage

\section{Introduction}
People often learn how much they value a good over time, sometimes even after they have already paid for it. For instance, a shopper who pre-orders a product learns how well it suits him only when it arrives, or a guest who books a hotel room may learn later that he cannot travel. Sellers often contract with buyers before this uncertainty resolves, and buyers may cancel or return the good later. Designing such contracts is the problem of \emph{sequential screening}. In practice, sellers use strikingly simple refund contracts. Retailers accept returns subject to  a restocking fee, and hotels may offer two rates for a room: a cheaper non-refundable one and a pricier refundable one. Yet the Bayesian theory of sequential screening predicts that a seller should offer a complex menu of options tailored to each buyer's information \citep{Courty2000seqscreening}. What rationalizes such simple sequential contracts?

Our explanation is that the seller knows demand but not the distribution of the buyer's information before purchase. For example, suppose a retailer knows that the buyer's initial willingness to pay for a product is $\frac{1}{2}$ and that the valuation he learns after receiving the product is uniform on $[0,1]$. The following two scenarios are both consistent with this demand but differ in how uncertain the buyer initially is about his valuation:
 \begin{description} [leftmargin=2em,labelindent=2em,itemsep=2pt,topsep=4pt,font=\normalfont\bfseries]
     \item[\textbf{Scenario 1:}]  {the buyer believes his valuation is uniform on $[0,1]$.}
     \item[\textbf{Scenario 2:}]  {the buyer privately knows whether he is confident, believing his valuation is uniform on $[\frac14,\frac34]$, or polarized, believing it is uniform on $[0,\frac14]\cup[\frac34,1]$. The two cases are equally likely.}
 \end{description}
A menu of contracts can raise the retailer's profit only in the second scenario, by selling non-refundable and partially refundable contracts to the confident and the polarized buyer, respectively, as in \cite{Courty2000seqscreening}.\footnote{In Scenario 1, the retailer can extract all surplus by refunding the production cost on return and charging the upfront price that gives the buyer zero expected surplus.} The retailer's gain from a menu therefore depends on the distribution of the buyer's information, which is identified only under strong assumptions.\footnote{A long-standing empirical literature has developed methods to estimate demand. See  \cite{berry1994demand} and \cite{berry2014nonparametricdemand}. In contrast, structural models of consumer learning differ in their assumptions on signals, priors, and the timing of information arrival, which are difficult to identify from choice data \citep{erdem1996learningdemand,crawford2005learningdemand,ching2013learningdemand}.} Our main result is that, under conditions on cost and the shape of demand, a seller who knows demand but not how the buyer learns should offer a simple refund contract that the buyer accepts regardless of what he privately knows.

Formally, we study a two-period sequential screening problem \citep{Courty2000seqscreening}. At time $0$, the buyer holds a private belief about his valuation, and at time $1$ he learns his valuation. The distribution over his possible beliefs, which we call the \emph{information structure}, specifies how he learns. The seller can commit to any sequential mechanism whose allocation and payment depend on the buyer's decisions at both times. Unlike a Bayesian seller, our seller does not know the information structure. 
She knows only the distribution of the buyer's valuation and his expected valuation $v_0$ at time $0$, that is, his initial willingness to pay.\footnote{\cite{Courty2000seqscreening} also consider buyer types ordered by mean-preserving spreads, which share the same mean. \cref{sec: small mean heterogeneity} extends the analysis to small ambiguity about the buyer's expected valuation.} The seller evaluates each mechanism by its \emph{guaranteed} profit, its lowest profit over all information structures consistent with this knowledge. We call a mechanism that maximizes the guarantee \emph{robustly optimal}.

To ease exposition, we represent deterministic sequential mechanisms as menus of refund contracts.\footnote{Unless otherwise noted, all results extend to stochastic mechanisms. We present deterministic mechanisms in the main text for clarity and intuition.} Under a refund contract, the buyer pays a price at time $0$, before learning his valuation, and may return the good at time $1$ for a refund. Equivalently, the contract is an \emph{option}: the buyer pays the non-refundable part of the price as an \emph{upfront fee} for the right to buy the good at time $1$, at a \emph{strike} equal to the refund.  When the seller offers one refund contract that the buyer accepts regardless of his belief, we call such a mechanism a \emph{single option}.




We organize our results around two primitives: the seller's cost relative to the valuation mean and the skewness of demand. We measure skewness by pairing each valuation above the mean with one below it, so that the valuations between them average to the mean. Demand is right-skewed if the high valuation moves away from the mean faster than its low paired valuation as pairs widen, which captures a long and thin right tail.\footnote{Skewness has no universal definition (see \cite{macgillivray1986skewness} for a comparison of common measures). Our pairing-based notion implies that, for unimodal demand, the median and the mode lie at or below the mean. Symmetric distributions satisfy both right- and left-skewness, and right-skewed demand includes decreasing densities such as Pareto and hump-shaped ones such as Gumbel
(\cref{lem: decreasing pdf -> right-skewed} and \cref{app: right skew verification}).}





We show that a single option is robustly optimal whenever cost and skewness align: either demand is right-skewed and cost is below the valuation mean, or demand is left-skewed and cost is above the valuation mean. The first case arises naturally when production cost is low and valuations are concentrated below the mean. The optimal single option then takes the form of a partial refund in which the buyer pays a price upfront and recovers only part of it if he returns the good. For example, the non-refundable part is a restocking fee in retail and a cancellation fee for hotel bookings. Uncertainty about the buyer's learning offers an explanation for the simple refund contracts seen in practice.

The proof constructs an information structure, which we call the \emph{nested-pair} information structure, under which no mechanism earns more than the single option when cost and skewness align. Each belief in this structure assigns weight only to a high valuation and its low paired valuation from the definition of skewness. The following two forces determine the direction of the strike:


\begin{enumerate}
    \item The \emph{cost force} shapes the option for the buyer when he is nearly certain of his valuation. Learning his valuation then has limited value for the exercise decision, so the seller either serves him at both high and low valuations or at neither. When cost is below the mean, serving him at both valuations is profitable: a low strike induces him to exercise at either valuation, and the seller extracts a total payment of $v_0$. When cost is above the mean, serving him is unprofitable, so the seller sets a high strike above both valuations.


    \item The \emph{skewness force} shapes the option for the buyer when he is more uncertain of his valuation. He then exercises the option only at the high valuation.
    A higher strike raises revenue on each exercise but must be offset by a lower upfront fee to preserve participation. Under right-skewed demand, the high valuation is realized less often when the buyer is more uncertain. The fee reduction then outweighs the gain from the higher strike, so the seller sets a lower strike with a higher upfront fee. On the other hand, left-skewed demand favors a high strike.

    
\end{enumerate}

When both forces favor the same strike direction, the option for the nearly certain buyer and the option for the more uncertain buyer coincide. A single option is then optimal under the nested-pair structure. This option earns the same profit regardless of the information structure because whether the buyer gets the good depends only on his realized valuation. The single option thus secures the highest possible guarantee.

In fact, the single option is not only \emph{a} robustly optimal mechanism but essentially the only one.\footnote{More precisely, for generic costs, every robustly optimal mechanism coincides with the single option in allocation and transfer with probability one under every information structure consistent with the observed demand.} Uniqueness yields the sharp prediction that a seller who does not know how the buyer learns will offer a simple refund contract. It also implies that the single option is undominated, unlike maxmin solutions in many other settings \citep{Borgers2017nofoundation}. \footnote{That is, no other mechanism yields weakly higher profit under every information structure and strictly higher profit under some.}
Since the single option earns its guarantee under every information structure, another robustly optimal menu would earn at least as much under every information structure. Uniqueness rules this possibility out: any additional option the buyer might choose exposes the seller to an information structure under which she earns less than the best guarantee. Intuitively, there always exists a belief under which the single option already achieves the maximum total surplus but the buyer prefers the additional option, so the menu extracts less from this belief than the single option.\footnote{The full proof embeds this belief in an information structure in which the menu earns no more than the single option from the other beliefs (\cref{sec: uniqueness}).}

When the cost and skewness forces conflict, the performance of the single option depends on the cost level. For sufficiently low or high costs, the cost force solely determines the strike direction, and the single option is uniquely robustly optimal regardless of skewness. For costs sufficiently close to the mean, the cost force no longer outweighs the skewness force. All single options are then dominated by a two-option menu of non-refundable and refundable contracts, so uncertainty about learning does not always favor simple contracts. \cref{table: regime} summarizes the regimes.

\begin{table}[htbp]
\centering
\begin{tabular}{lcc}
\toprule
 & Below-mean cost & Above-mean cost \\
\midrule
\makecell{Right-skewed\\ demand}
& \makecell{uniquely optimal}
&  \makecell{uniquely optimal at high costs;\\ dominated at costs near the mean} \\
\addlinespace
\makecell{Left-skewed\\ demand}
& \makecell{uniquely optimal at low costs;\\ dominated at costs near the mean}
& \makecell{uniquely optimal} \\
\bottomrule
\end{tabular}
\caption{Performance of the single option by cost and skewness.}
\label{table: regime}
\end{table}


If the seller knows the information structure, her optimal mechanism is instead a complex menu of options. How much is this knowledge worth, and how does it affect welfare? We answer both questions by comparing a Bayesian seller who knows the information structure with a robust seller who does not. The gain from this knowledge vanishes when cost is sufficiently low or high. It is locally maximized when cost equals the valuation mean, where the Bayesian seller can earn at least twice the profit from single options.\footnote{These results use the class of information structures in \cite{Courty2000seqscreening}. More precisely, \cref{prop: quantitative value of info} shows that the Bayesian seller earns at least twice the robust guarantee at this cost when all types are equally uncertain and valuation shocks have a symmetric, unimodal density.} This knowledge can also raise welfare. The robust seller's upfront fee must be low enough for the buyer to accept under any belief.\footnote{This parallels a two-part tariff with a single known buyer type, where the seller sets the usage price equal to marginal cost and extracts the entire consumer surplus through the fixed fee, so the outcome is efficient \citep{oi1971twopart-tariff}.} For costs close to the mean, she therefore sets the strike further from cost than the Bayesian seller does, distorting the allocation.

\paragraph{Related literature}
First, the paper contributes to sequential screening. In the Bayesian model, a seller
who knows how the buyer learns can sequentially screen him with a menu of options  \citep{Courty2000seqscreening,eso2007auctionscreening,pavan2014dynamicmysersonian}, and randomization can strictly improve revenue when standard regularity conditions fail \citep{li2025stochasticseqscreeening}.\footnote{See \cite{bergemann2019dynamicmechanismsurvey} for a survey of dynamic mechanism design.} Other Bayesian models obtain simple contracts
under ex post participation constraints \citep{Krahmer2015expostscreening,Bergemann2020expostscreening} or when the buyer's learning is endogenous \citep{lyu2026refundmechanism}. We instead keep the
standard ex ante participation constraint and the buyer's private information. We characterize when robustness to the learning process reduces the sequential-screening menu to a single deterministic option.




Second, the paper contributes to robust mechanism design. The maxmin criterion provides a foundation for simple contracts such as linear contracts in moral hazard \citep{chassang2013calibrated,carroll2015linearcontract} and simple procurement menus \citep{garrett2014simpleprocurement}.\footnote{See \cite{carroll2019robustnesssurvey} for a survey.} We use this criterion to explain simple contracts in sequential screening. An extensive literature studies robustness to fundamentals such as the valuation distribution \citep{bergemann2011robustmonopoly}, including when the seller knows only some of its moments
\citep{BrooksDu2021KnownExpectedValues,che2021robustmultidimsceening} and in sequential screening \citep{bergemann2025robustpricingcloudcomputing}. In multidimensional environments, \cite{carroll2017multidimrobustscreening} and \cite{He2022correlationauction} assume that the seller observes the marginal distribution of each value, across goods and across bidders, respectively, but is uncertain about how these values are correlated. In a similar spirit, our seller observes the distribution of willingness to pay at each time but is uncertain about how the buyer's information before purchase is correlated with his realized valuation.\footnote{In our model, one can think of the distribution of willingness to pay at time $0$ as a Dirac measure at $v_0$.}


The paper also relates to mechanism design in which the designer does not know the agents’ beliefs \citep{bergemann2005robustmechdesign,Chung2007foundationdominant}. This approach has been applied to static environments \citep{du2018robustcommonvalue,bergemeann2019revenueguarantee,brooks2021robustcommonvalue,deb2024robustmultidimscreening} and to dynamic
settings with restricted mechanisms such as dynamic pricing or regulation \citep{libgober2021informational,li2025robustdynamicpricing_nocommitment,koh2026robustregulation}. In our setting, the buyer learns his valuation after contracting, so the seller is uncertain about the buyer's interim learning. We optimize over all sequential-screening mechanisms, which include partial refunds that dynamic pricing cannot offer. Closest to our paper, \cite{Hinnosaar2020robustsequential} study refunds for an experience good with binary values, where each return imposes a restocking cost on the seller. With binary values, the seller's uncertainty about the buyer's information is equivalent to uncertainty about his willingness to pay before learning his valuation. Instead, we study the uncertainty about learning that remains when this willingness to pay is known. Their robustly optimal mechanism screens on the buyer's initial willingness to pay, whereas our single option conditions only on his realized valuation.

The uniqueness result relates to mechanism selection under non-Bayesian criteria. These criteria often admit many optimal mechanisms. Some papers refine the selection by eliminating dominated mechanisms \citep{Borgers2017nofoundation,borgers2025undominated,koh2026robustregulation}, including under regret minimization \citep{guo2023regret}. \cite{dworczak2022robustpersuasion} and \cite{mishra2026robustprocurementbayesiandesign} select the worst-case optimal mechanism that performs best under a conjectured prior. In our setting, no refinement is needed since the single option is essentially the only robustly optimal mechanism. A key reason is that any robustly optimal mechanism must also be optimal under the nested-pair structure, so it coincides with the single option on every nested-pair belief. These beliefs are rich enough to largely determine the rest of the mechanism.\footnote{This intuition is incomplete. Beliefs outside the nested-pair information structure could still choose additional options. \cref{sec: uniqueness} completes this argument. In contrast, the lower bound on worst-case regret in \cite{guo2023regret}, for example, is derived from a pair of types at a single critical project, which pins down the mechanism only at those types, so multiple mechanisms can attain the bound.}

On the technical front, our screening problem under the nested-pair structure differs from standard sequential screening. Unlike in \citet{Courty2000seqscreening}, where belief types have a common continuous valuation support, nested-pair beliefs are binary and have disjoint supports. Since the usual first-order approach can fail \citep{Battaglini2019dynamicmechanismFOC}, we exploit the
binary support to reduce the optimal mechanism to a menu of at most two options.\footnote{\cite{Liu2020shiftingsupport} solve a sequential-screening problem where the support of valuations varies across beliefs, as in our setting. Their argument does not apply directly, however, because our valuations are discrete.} For stochastic mechanisms, we adapt the unidirectional incentive logic of \cite{krahmer2025unidirectional}. When the seller is also uncertain about the buyer's expected valuation (\cref{sec: small mean heterogeneity}), the information structures consistent with demand can be viewed as martingale couplings between expected and realized valuations, as studied in martingale optimal transport \citep{beiglbock2013mot}. The proof uses the \emph{left-curtain coupling} of \cite{Beiglbock2016MOT}, which extends the nested-pair structure to uncertain expected valuations.



\paragraph{Roadmap} The rest of the paper proceeds as follows. \cref{sec: model} presents the model. \cref{sec: optimality} presents the main result, showing that a single option is robustly optimal when cost and skewness align. \cref{sec: uniqueness} shows that the single option is essentially the unique robustly optimal mechanism and is undominated. \cref{sec: force conflict} examines the case where cost and skewness conflict. \cref{sec: Bayes vs maxmin} compares the robust seller with the Bayesian benchmark and measures the value of information. \cref{sec: small mean heterogeneity} extends the results to small ambiguity about the buyer's expected valuation. \cref{sec: conclusion} concludes.

\section{Model} \label{sec: model}
We follow the sequential-screening environment of \cite{Courty2000seqscreening}. There are two periods, time $0$ and time $1.$ A seller produces a durable good at cost $c$ and sells it to a buyer with unit demand.\footnote{Throughout, we refer to the seller as ``she'' and to the buyer as ``he.''} At time $0$, the buyer does not know his valuation $v \in V = [\underline{V},\overline{V}] \subseteq \mathbb{R}_+$ and holds a private belief $\mu \in \Delta(V)$. The buyer learns his true valuation $v \sim \mu$ at time $1.$ The seller knows the buyer's expected valuation at time $0$, $v_0$, which is his willingness to pay for the good before he learns $v$. The buyer's belief thus lies in
\begin{align*}
    \Delta_{v_0} \coloneqq \Big\{ \mu \in \Delta(V): \Ex_{v \sim \mu}[v]= v_0 \Big\},
\end{align*}
 the set of beliefs with mean $v_0$. The buyer's belief $\mu$ is drawn from an \emph{information structure} $\tau \in \Delta(\Delta_{v_0})$.  Preferences are quasilinear: the buyer's payoff from obtaining the good at total payment $t$ is $v-t$.

Each information structure $\tau \in \Delta(\Delta_{v_0})$ induces a \emph{distribution of valuations}, the CDF $F_{\tau} : V \to [0,1]$ given by
\begin{align*}
    F_{\tau}(u) &\coloneqq \iint  1\big\{v\leq u\big\} d\mu(v) d \tau(\mu).
\end{align*}

The seller does not know the information structure $\tau $. She knows only the distribution $F$ of the buyer's valuation, which we also call \emph{demand}. Let 
\begin{align*}
    \mathcal{T}(F) \coloneqq \bigg\{\tau \in \Delta(\Delta_{v_0}): F_\tau = F \bigg\}
\end{align*}
be the set of information structures consistent with $F.$ We assume $F$ has mean $v_0,$ which is necessary and sufficient for $\mathcal{T}(F)$ to be nonempty. Throughout, we further assume $F$ admits a continuously differentiable, strictly positive density $f$ on the interior $V^\circ$ of $V.$



The seller can fully commit to a mechanism. By the revelation principle, it is without loss to restrict attention to \emph{direct} mechanisms, in which the buyer reports a belief $\mu \in \Delta_{v_0}$ at time $0$ and, after learning his value, a valuation $v \in V$ at time $1$.\footnote{\label{footnote: off-support}Beliefs in $\Delta_{v_0}$ need not have full support, so a direct mechanism could instead use the report space $\{(\mu,v):v\in\text{supp }\mu\}$. \cref{app: optimality proof} shows that extending the
time-1 report space to all of $V$ is without loss.} Thus, a direct mechanism is an allocation rule $q: \Delta_{v_0}\times V\to[0,1]$ and a transfer rule $t:\Delta_{v_0}\times V\to\mathbb R$. Write
 \begin{align*}
    U(\mu,v) \coloneqq q(\mu,v)v - t(\mu,v)
\end{align*}
for the buyer's payoff when he has reported belief $\mu$ and truthfully reports valuation $v$ at time $1.$ A direct mechanism satisfies incentive compatibility and participation if, for all $v,v' \in V$ and $\mu,\mu' \in \Delta_{v_0}$,
\begin{align*}
    &U(\mu,v)  \geq q(\mu,v')v - t(\mu,v') \tag{$IC$-1 } \\
    &\Ex_{v \sim \mu}[U(\mu,v)] \geq \Ex_{v \sim \mu}[U(\mu',v)] \tag{$IC$-0} \\
    &\Ex_{v \sim \mu} [U(\mu,v)] \geq 0 \tag{$P_0$}.
\end{align*}
Constraint (IC-1) is the time-1 incentive-compatibility constraint after \emph{any} reported belief.\footnote{See \cref{footnote: off-support}: imposing (IC-1) off support is without loss.} Constraint (IC-0) is the time-0 incentive-compatibility constraint, given truthful reporting at time 1. These together imply that double deviations are unprofitable. If the buyer with belief $\mu$ reports $\mu'$ at time $0$ and then uses any valuation-reporting rule $\sigma:V \to V$, then
\begin{align*}
        \Ex_{v\sim \mu}[U(\mu,v)] \overset{\text{IC-0}}{\geq} \Ex_{v\sim \mu}[U(\mu',v)] \overset{\text{IC-1}}{\geq}\Ex_{v \sim \mu} \big[q(\mu',\sigma(v))v - t(\mu',\sigma(v))\big].
    \end{align*}
 Finally, Constraint ($P_0$) is the participation constraint at time $0$. The buyer accepts or rejects the mechanism before learning his valuation and cannot opt out afterwards.

Let $\Phi$ denote all direct mechanisms that satisfy (IC-1), (IC-0), and ($P_0$).

\paragraph{Seller's robust optimization problem}
If the seller commits to a mechanism $(q,t) \in \Phi$, her expected profit under an information structure $\tau \in \Delta(\Delta_{v_0})$ is
\begin{align*}
\Pi((q,t) ; \tau) \coloneqq \Ex_{\mu \sim \tau, v \sim \mu} \Big[t(\mu,v) - cq(\mu,v) \Big].
\end{align*}
The \emph{guaranteed profit} of a mechanism is its lowest profit across information structures in $\mathcal{T}(F)$.
 The seller chooses a mechanism to maximize the guaranteed profit,
\begin{align*}
    \Pi^* \coloneqq \sup_{(q,t) \in \Phi} \inf_{\tau \in \mathcal{T}(F)} \Pi((q,t) ; \tau).
\end{align*}
A mechanism $(q,t) \in \Phi$ is \textit{robustly optimal} if it attains the maximum guaranteed profit $\Pi^*$.\footnote{The direct-mechanism formulation implicitly selects truthful reporting when several equilibria are possible. Our results do not rely on favorable equilibrium selection \citep[see, e.g.,][]{brooks2021robustcommonvalue,deb2024robustmultidimscreening}. For the single option in \cref{def: SOFP}, this issue is
immaterial because any $\eta>0$ makes participation strict. The converse
dominance argument is also selection-free (\cref{prop: sofp dominated}).}

\subsection{Discussion}

\paragraph{Known valuation mean} If the seller knew only $F$ but not the buyer’s expected valuation, her problem would reduce to static pricing. The set of information structures consistent with her knowledge would then be
\begin{align*}
    \mathcal{T}_0(F) \coloneqq \Big\{\tau \in \Delta(\Delta(V)): F_\tau = F \Big\}.
\end{align*}
This set contains the fully revealing structure $\overline{\tau} = \int \delta_v dF(v)$, under which the buyer already knows his valuation at time $0.$ Under $\overline{\tau}$ the seller faces static screening, and the standard argument of \cite{myerson1981auction} implies that no mechanism earns more than the static monopoly profit $\max_{p} (p-c)(1-F(p))$. Conversely, a posted price attains that profit under \emph{every} $\tau \in \mathcal{T}_0(F)$ because whether the buyer buys depends only on his realized valuation, and $v \sim F$ under each such $\tau.$ The seller's guarantee would be exactly the static monopoly profit, the same profit she earns by ignoring learning altogether.\footnote{In \cite{Hinnosaar2020robustsequential}, a restocking cost that the seller incurs on each return keeps the problem from reducing to static pricing.} Knowing $v_0$ excludes the fully revealing structure, and the seller is then uncertain only about how the buyer's belief spreads around $v_0$. \cref{sec: small mean heterogeneity} extends the analysis to small ambiguity about the buyer's expected valuation around $v_0$.

\paragraph{Ex ante participation} Since participation is imposed at time $0$, the seller can charge upfront fees, such as booking or restocking fees, that the buyer cannot recover if he returns the good. These fees would violate ex post participation because
a buyer who declines after learning would receive negative surplus.


\paragraph{General mechanisms versus dynamic pricing} We let the seller commit to any mechanism rather than only post a possibly time-varying and random price. No dynamic pricing policy guarantees more than one upfront fee paired with a single strike price  (\cref{app: dynamic pricing}). As in \cite{Courty2000seqscreening}, the seller gains from sequential screening through partial refunds, which dynamic pricing cannot offer.


\subsection{Single Option} \label{sec: SOFP} We now define a simple class of mechanisms that offer the same allocation and transfer rules at time $1$ whatever belief the buyer reports.

\begin{definition} [Single Option] \label{def: SOFP} 
  A mechanism $(q,t) \in \Phi$ is a \emph{single option} if $q(\mu,\cdot) = q(\mu', \cdot)$ and $t(\mu,\cdot) = t(\mu', \cdot)$ for every $\mu , \mu' \in \Delta_{v_0}$. Let $\Phi_{SO} \subseteq \Phi$ denote the set of single options.
\end{definition}


Under a single option, the seller offers only one option at time $0$, which the buyer can exercise at time $1$. Since the mechanism satisfies the ex ante participation constraint, the buyer accepts this option under every belief. The participation constraint for every belief is implied by that of the buyer who is certain of his valuation $v_0$. Formally, for every $\mu \in \Delta_{v_0},$
\begin{align} \label{eqn: participation v_0}
    \Ex_{v \sim \mu}[U(\mu ,v)] = \Ex_{v \sim \mu}[U(\delta_{v_0} ,v)] \geq U(\delta_{v_0}, \Ex_{v \sim \mu} [v]) = U(\delta_{v_0},v_0).
\end{align}
The equality holds because of the definition of a single option. The inequality follows from Jensen's inequality since $U(\delta_{v_0},\cdot)$ is convex. The last equality holds because $\mu$ has mean $v_0$.


By \cref{def: SOFP}, we can write the allocation and transfer rules of a single option as functions that depend only on the realized valuation, $q(v)$ and $t(v)$. Its profit then depends only on the valuation distribution: for every $\tau \in \mathcal{T}(F)$,
\begin{align*}
    \Pi\big((q,t); \tau\big) = \Ex_{\mu \sim \tau, v \sim \mu}\big[t(\mu,v) - c q(\mu,v) \big] =  \Ex_{v \sim F}\big[t(v) - c q(v) \big].
\end{align*}
A single option thus earns the same profit under every information structure in $\mathcal{T}(F)$, so its guarantee equals its expected profit under $F$. Hence, the seller's guarantee is at least the highest expected profit of a single option:
\begin{align} \label{eqn: pre-guaranteed lower bound}
\Pi^* \geq \sup_{(q,t) \in \Phi_{SO}} \Ex_{v \sim F} [t(v) - cq(v)].
\end{align}

We say that a single option has \emph{binding participation} if $U(\delta_{v_0},v_0) = 0$. The seller then charges as much as she can while the buyer accepts the option under every belief. The following lemma characterizes the set of single options with binding participation.
\begin{lemma} \label{lem: SOFP characterization}
    The set of single options with binding participation is convex, and its extreme points are the deterministic single options, each indexed by a strike $p \in V$:
    \begin{align*}
        q(v) = 1\{v \geq p\}, \quad t(v) = (v_0-p)^+ + p \cdot 1\{v \geq p\}.
    \end{align*}
\end{lemma}
    The number $p$ is the \emph{strike}. The buyer pays the upfront fee $(v_0-p)^+$ at time 0 and takes the good at strike $p$ at time 1 if his valuation is at least $p$. A single strike pins down the mechanism, which follows one of two forms:
   \begin{itemize}
   \item a \emph{single partially refundable  option} when $p < v_0$: the upfront fee $v_0-p$ buys the right to exercise at $p.$ Equivalently, the buyer pays $v_0$ and receives $p$ back on return;
   \item a \emph{single fully refundable  option} when $p \geq v_0$: no upfront fee, and the buyer pays $p$ only if he buys. Equivalently, the buyer pays $p$ and receives the same amount back on return.
   \end{itemize}


In both forms, participation binds when the buyer is certain that his valuation is $v_0$ because he pays exactly $v_0$ to obtain the good under the partially refundable option and pays nothing and returns the good under the fully refundable option.

Since the objective of \cref{eqn: pre-guaranteed lower bound} is linear in $(q,t)$, the supremum is attained at an extreme point of the set of single options with binding participation. Maximizing over the strike gives
\begin{align} \label{eqn: guaranteed lower bound}
        \Pi^* \geq \sup_{p \in V} \Big\{\ (v_0-p)^+ + (1-F(p))(p-c) \Big\}.
    \end{align}
The next section shows when \cref{eqn: guaranteed lower bound} holds with equality.
\paragraph{Example} Suppose $F = U[0,1]$ and $c = \frac{1}{4}$. A seller who ignores the buyer's private information treats his belief as  $U[0,1]$. She then offers the efficient option, with strike $p=c=\frac{1}{4}$ and an upfront fee equal to the expected buyer surplus. This option earns the first best if the buyer knows nothing beyond $F$.

But the fee $t=\frac{9}{32}$ is the \emph{average} exercise value at strike $p=c$ across the buyer's possible beliefs under $F$. Since the exercise payoff is convex in the valuation, the buyer whose belief is less dispersed than $F$ values the option below the fee and does not buy it. Concretely, split demand $F$ into two types. With probability $1-2\epsilon$, the buyer is of a \emph{normal} type with uniform belief over $[\epsilon,1-\epsilon]$, and with probability $2\epsilon$, he is of an \emph{extreme} type with uniform belief over $[0,\epsilon] \cup [1-\epsilon,1]$. Only the extreme type values the option above the fee.\footnote{The option payoff $\max\{v-p,0\}$ is convex, so its expected value rises under a mean-preserving spread. For the normal type and $p=c$,
\begin{align*}
    -\frac{9}{32} + \int_{\epsilon}^{1-\epsilon} \max\{v-c,0\} \cdot \frac{1}{1-2\epsilon} dv = \frac{\epsilon (\epsilon - 3/8) }{2(1-2\epsilon )} < 0.
\end{align*}
} Profit is then $2\epsilon \cdot t$, which converges to  $0$ as $\epsilon \to 0$, so the efficient option guarantees zero profit.

The seller can guarantee a positive profit by lowering the upfront fee to the option's value under the least-dispersed belief $\delta_{v_0}$, which is $t = v_0-c = \frac{1}{4}$. She extracts less upfront, but the buyer now accepts the option regardless of his belief, so this is a single option with binding participation. Holding the strike at $c$, this fee maximizes the guaranteed profit since a higher fee would again exclude the less dispersed beliefs and lower the guarantee below $v_0-c$.\footnote{More precisely, consider the same information structure with $\epsilon= c = \frac{1}{4}$. The normal type $U[\frac{1}{4},\frac{3}{4}]$ values the option at $v_0-c = \frac{1}{4}$, while the extreme type values it at $\frac{5}{16}$. Any fee above $\frac{1}{4}$ makes only the extreme type buy, for profit at most $\frac{1}{2} \times \frac{5}{16} = \frac{5}{32} < \frac{1}{4}$.}


Lowering the strike also improves the guaranteed profit. With fee $v_0-p$, profit is
\begin{align*}
    \Pi(p) = (v_0-p) + (p-c)(1-p) = \frac{1}{4} + \frac{p}{4}-p^2,
\end{align*}
maximized at $p^* = \frac{1}{8}$, below cost. A loss on exercise allows the seller to charge a higher upfront fee $v_0-p^* = \frac{3}{8}$, raising the guarantee to $\frac{17}{64}$.

The seller cannot do better with a single fully refundable option. At strike $p \geq v_0$, it earns $(p-\frac{1}{4})(1-p)$ which is maximized at $p = \frac{5}{8}$ with guaranteed profit of $\frac{9}{64}$.  Because the cost is low, the gains from trade are large, so the seller prefers to serve the buyer at a low strike and extract his surplus through an upfront fee.\footnote{Whether the cost is low or high is measured relative to the mean, and we call this comparison the \emph{cost force}. See \cref{sec: optimality} for further discussion.} The next section shows this partially refundable option is robustly optimal.


\section{Optimality of the Single Option} \label{sec: optimality}

We give conditions under which the lower bound in \cref{eqn: guaranteed lower bound} is the best the seller can guarantee. The answer depends on two forces: the cost relative to the valuation mean and the skewness of demand. 

At extreme costs, a single option is always robustly optimal. If $c \leq \underline{V}$, trade is always efficient, so the seller always sells and extracts the full surplus $v_0-c$ upfront. If $c \geq\overline{V}$, trade is never efficient, and she never sells. Either way, screening shuts down and the shape of demand is irrelevant.

The analysis of interior cases depends on the skewness of demand, which we define through pairings of high and low valuations around the mean $v_0$. This notion covers standard skewed families (\cref{lem: decreasing pdf -> right-skewed}), and the same pairings will later build the worst-case information structure.

\begin{definition} [Pairing and Skewness]
    For every $\overline{v}  \geq v_0$, the \textit{paired valuation} of $\overline{v}$ is the unique solution  $\underline{v}(\overline{v}) \in V$ to\footnote{Existence and uniqueness follow because 1) the LHS is strictly increasing and continuous in $\underline{v}$, and 2) the limits of the LHS when $\underline{v}$ approaches $\underline{V}$ and $\overline{v}$ are less than and greater than $v_0$, respectively.}
    \begin{align*}
    \Ex_{v \sim F} \Big[v \Big \lvert v \in [\underline{v}(\overline{v}) , \overline{v}] \Big] = v_0.
\end{align*}
The \emph{high-atom weight} associated with $\bar v$ is defined by
    \begin{align*}
        (1-\alpha(\overline{v})) \underline{v}(\overline{v}) + \alpha(\overline{v}) \overline{v}  = v_0.
    \end{align*}
The distribution $F$ is \emph{(weakly) right-skewed} if the high-atom weight $\alpha(\bar v)$ is
(weakly) decreasing in $\bar v\ge v_0$. It is \emph{(weakly) left-skewed} if $\alpha(\bar v)$ is (weakly)
increasing.
\end{definition}


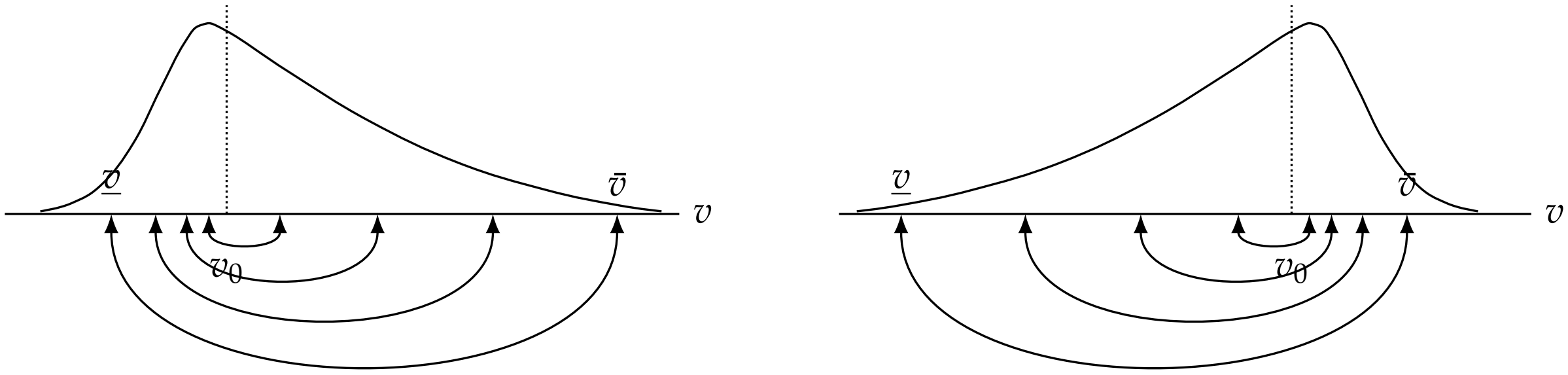
\begin{figure}[ht]
  \centering
  \resizebox{\textwidth}{!}{
  \begin{tikzpicture}[>=Latex, line width=0.7pt]
  \begin{scope}
    \draw[densely dotted] (0,0) -- (0,2.35);
    \draw[smooth,tension=0.72] plot coordinates
  {(-2.1,0.03) (-1.75,0.12) (-1.4,0.34) (-1.05,0.80) (-0.75,1.40)
   (-0.48,1.92) (-0.28,2.13) (0.0,2.06) (0.7,1.60) (1.6,1.05)
   (2.6,0.58) (3.6,0.27) (4.4,0.10) (4.9,0.03)};
    \draw (-2.5,0) -- (5.1,0);
    \node[anchor=west] at (5.1,0) {$v$};
    \foreach \l/\r/\d in {-0.2/0.6/0.42, -0.45/1.7/0.95, -0.8/3.0/1.55, -1.3/4.4/2.25}{
      \draw[<->] (\l,0) .. controls (\l,-\d) and (\r,-\d) .. (\r,0);}
    \node[anchor=south] at (-1.3,0.05) {$\underline v$};
    \node[anchor=south] at ( 4.4,0.05) {$\bar v$};
    \node[anchor=north] at (0,-0.35) {$v_0$};
    \node[anchor=north] at (0.5,-2.75) {(a) right-skewed demand};
  \end{scope}
  \begin{scope}[xshift=12cm]
    \draw[densely dotted] (0,0) -- (0,2.35);
    \draw[smooth,tension=0.72] plot coordinates
  {(-4.9,0.03) (-4.4,0.10) (-3.6,0.27) (-2.6,0.58) (-1.6,1.05)
   (-0.7,1.60) (0.0,2.06) (0.28,2.13) (0.48,1.92) (0.75,1.40)
   (1.05,0.80) (1.4,0.34) (1.75,0.12) (2.1,0.03)};
    \draw (-5.1,0) -- (2.7,0);
    \node[anchor=west] at (2.7,0) {$v$};
    \foreach \l/\r/\d in {-0.6/0.2/0.42, -1.7/0.45/0.95, -3.0/0.8/1.55, -4.4/1.3/2.25}{
      \draw[<->] (\l,0) .. controls (\l,-\d) and (\r,-\d) .. (\r,0);}
    \node[anchor=south] at (-4.4,0.05) {$\underline v$};
    \node[anchor=south] at ( 1.3,0.05) {$\bar v$};
    \node[anchor=north] at (0,-0.35) {$v_0$};
    \node[anchor=north] at (-0.5,-2.75) {(b) left-skewed demand};
  \end{scope}
\end{tikzpicture}}
  \caption{Pairings and high-atom weights under right-skewed (a) and left-skewed (b) demand.}
  \label{fig:coupling-skew}
\end{figure}
 By the definition of paired valuation,
 \begin{align*}
     \frac{\alpha(\overline{v})}{1-\alpha(\overline{v})} = \frac{v_0 - \underline{v}}{\overline{v} - v_0}.
 \end{align*}
Higher $\alpha$ means that the high valuation is close to the mean relative to the low valuation. Right-skewness ($\alpha$ decreasing) then means that, as $\overline{v}$ increases, the high valuation moves away from the mean faster than its paired valuation moves below the mean, as \cref{fig:coupling-skew}(a) illustrates. Under left-skewness, the low valuation moves away from the mean faster.
 



Checking skewness from the definition requires solving for the paired valuation of each $\overline{v}$. The next result gives simple sufficient conditions on the density $f$.

\begin{proposition}\label{lem: decreasing pdf -> right-skewed} The distribution $F$ is weakly right-skewed if any of the following conditions holds: 
\begin{enumerate} [label = (\roman*)]
    \item $f$ is symmetric,
    \item $f$ is non-increasing, or
    \item there exists a distribution $H$ with the same mean $v_0$ as $F$, support unbounded above, and density $h$ such that $F$ is the conditional distribution of $H$ on $V$ and $(\log h)'$ is convex and $H$-integrable.
\end{enumerate}

Symmetrically, $F$ is weakly left-skewed if $f$ is symmetric, $f$ is non-decreasing, or (iii) holds with ``unbounded above'' replaced by ``unbounded below'' and ``convex'' by ``concave.''
\end{proposition} 
These conditions are easy to check because they do not require computing valuation pairs. The right-skewness condition covers several standard demand cases, including symmetric densities such as the Normal, monotone densities such as
Pareto, and hump-shaped densities such as Gumbel with a suitable truncation. \cref{table: right-skewed distribution} in \cref{app: right skew verification} lists additional examples satisfying the right-skewness conditions.

A distribution with a symmetric density (Condition (i)) is both right- and left-skewed because the high-atom weight is constant, $\alpha \equiv \frac{1}{2}$. Each valuation $\overline{v} > v_0$ and its paired valuation are equidistant from the mean $v_0$.

Under a non-increasing density (Condition (ii)), as the high valuation $\overline v$
rises, the density at the high valuation decreases while the density at its paired valuation increases. The high valuation therefore moves away from the mean faster than the low valuation, so $\alpha$ decreases and $F$ is right-skewed.

Condition (iii) covers the hump-shaped right-skewed distributions such as the Gamma and Gumbel. Convexity of $(\log h)'$ at $v_0$ implies that $h$ is decreasing at the mean, so the mode lies below the mean and $H$ is \emph{locally} right-skewed at the mean $v_0$. Global convexity extends this to every pair $(\underline{v},\overline{v})$. \cref{app: right skew verification} provides the argument.



\subsection{Optimality when cost and skewness align}
We say that cost and skewness \emph{align} if $v_0 \geq c$ and $F$ is weakly right-skewed, or $v_0 \leq c$ and $F$ is weakly left-skewed. They \emph{conflict} if $v_0 > c$ and $F$ is left-skewed, or $v_0 < c$ and $F$ is right-skewed.
\begin{theorem}\label{thrm: full characterization}
Suppose $c \in (\underline{V},\overline{V})$ and cost and skewness align. Then, a single option is robustly optimal. In particular,
\begin{enumerate}
  \item if $v_0 \geq c$ and $F$ is weakly right-skewed, a single partially refundable option with
      strike $p^*<c$ is robustly optimal;
  \item if $v_0\le c$ and $F$ is weakly left-skewed, a single fully refundable option with
      strike $p^*>c$ is robustly optimal.
\end{enumerate}
\end{theorem}
We write $(q_{SO},t_{SO})$ for a robustly optimal single option from \cref{thrm: full characterization} and $p^*$ for its strike.\footnote{The strike never equals the cost. The derivative of the objective in \eqref{eqn: guaranteed lower bound} is $-F(p) - f(p)(p-c)$ for $p<v_0$ and $1-F(p) - f(p)(p-c)$ for $p> v_0$. At $p=c$, a strike slightly below $c$ does better when $c<v_0 $, a strike slightly above $c$ does better when $c>v_0$, and $p=c$ is a local minimum when $c=v_0.$}

The theorem reduces a menu of infinitely many options to a single one when cost and skewness align. The leading case is retail returns or advance purchases, where production cost is below the buyer's expected valuation and demand is right-skewed, as in standard models of valuations such as the log-normal, the Gamma, and the Gumbel case above. Under right-skewed demand, a high strike is unlikely to be exercised because high valuations are rare. A robustly optimal mechanism therefore sets a low strike with a high upfront fee, which is the form of a return policy with a restocking fee. The opposite case is left-skewed demand with cost above the mean, where the seller earns only on exercise, as in a fully refundable option.

\paragraph{Example (linear density)} Let demand have a linear density, indexed by $\lambda \in [-2,2]$, 
\begin{align*}
    f(v) = 1 +  \lambda\Big(v - \frac{1}{2} \Big) \quad \text{on} \quad [0,1].
\end{align*}
The density is decreasing for $\lambda <0$ (right-skewed) and increasing for $\lambda>0$ (left-skewed) by \cref{lem: decreasing pdf -> right-skewed}. For $\lambda = 0$, valuation is uniformly distributed, recovering the example of \cref{sec: SOFP}. The mean is $v_0(\lambda) = \frac{1}{2} + \frac{\lambda}{12}.$

\begin{figure}[htbp]
  \centering
  \includegraphics[width=0.65\textwidth]{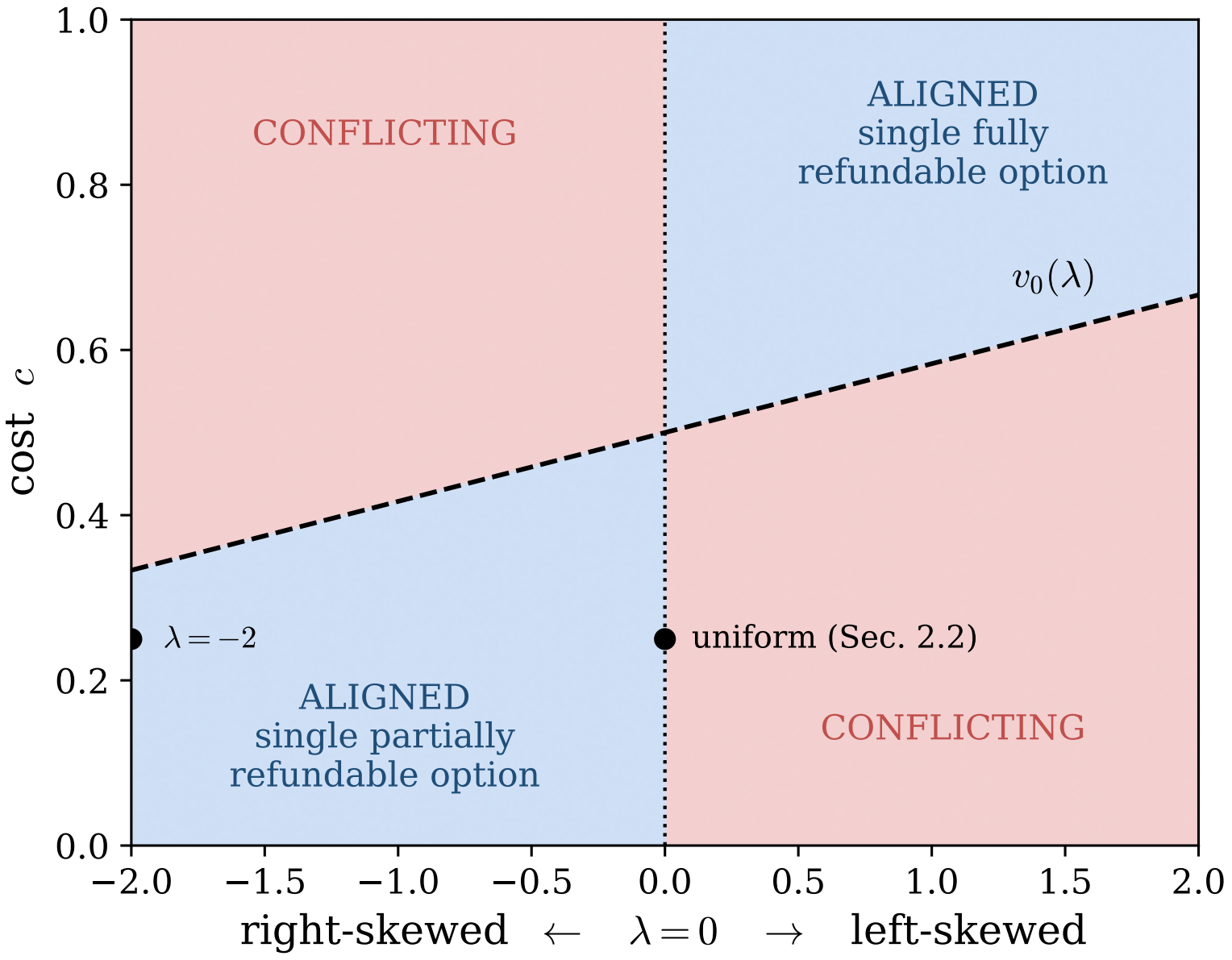}
  \caption{Regime map for the linear-density family $f(v) = 1 + \lambda \big(v-\frac{1}{2} \big)$ for $\lambda \in [-2,2]$}
  \label{fig:prelim regime map}
\end{figure}

\cref{fig:prelim regime map} maps the regime over the $(\lambda,c)$ plane. The dashed line is the mean $v_0(\lambda)$. The dotted vertical line $\lambda =0$ indicates symmetric demand. In the two blue regions the conditions of \cref{thrm: full characterization} hold and a single option is robustly optimal: a partially refundable option in the lower-left, where demand is right-skewed and cost lies below the mean, and a fully refundable option in the upper-right, where demand is left-skewed and cost lies above the mean. \cref{sec: force conflict} discusses the red regions, where the conditions of \cref{thrm: full characterization} fail.

The uniform example of \cref{sec: SOFP} is the point $(\lambda,c) = \big(0, \frac{1}{4}\big)$ on the symmetric axis $\lambda = 0$, where the single partially refundable option with strike $\frac{1}{8}$ and upfront fee $\frac{3}{8}$ is robustly optimal. A partially refundable option stays optimal beyond the symmetric case. Consider the right-skew extreme where $(\lambda,c) = \big(-2, \frac{1}{4}\big)$, so $f(v) = 2(1-v)$ with mean $v_0 = \frac{1}{3}$. The mean lies above the cost, so the point lies in the lower-left region. The optimal single partially refundable option has strike $p^* \approx 0.12$, below cost, and upfront fee $v_0-p^* \approx 0.21$. As in the uniform example, it earns more than the best fully refundable option, guaranteeing about $0.113$ against at most $0.0625$. Both the low cost and the right skew favor the partially refundable option.

\paragraph{Symmetric benchmark}
Before sketching the proof, we discuss the case of symmetric demand, where skewness plays no role.


\begin{corollary}[Symmetric Benchmark] \label{thrm: optimal symmetric}
    If $F$ is symmetric and $c \in (\underline{V},\overline{V})$, the single option $(q_{SO},t_{SO})$ is robustly optimal, and its strike lies on the opposite side of cost from the mean:
    \begin{itemize}
        \item if $v_0 \geq c$, a single option with strike $p^* < c$,
        \item if $v_0 \leq c$, a single option with strike $p^* > c$.
    \end{itemize}
    
\end{corollary}
Because symmetric demand is both weakly right- and left-skewed, the corollary directly follows from \cref{thrm: full characterization}. When $v_0=c$, both cases apply. The objective in \eqref{eqn: guaranteed lower bound} is then symmetric around $v_0$, so the strikes $p^*$ and $2v_0-p^*$ are both optimal.

When demand is symmetric, a single option is robustly optimal regardless of cost. Whether it is partially or fully refundable depends on whether the mean exceeds the cost. This dependence is called the \emph{cost force}. When $v_0>c$, the seller offers a partially refundable option with strike below cost. Relative to the efficient strike $p =c$, she distorts the allocation upward and sells at some valuations below cost. When $v_0<c$, she offers a fully refundable option with strike above cost, so she distorts the allocation downward and does not sell at some valuations above cost.

This cost force also appears in Bayesian sequential screening \citep{Courty2000seqscreening}, where the allocation is distorted upward when $v_0 >c$ and downward otherwise. The difference is the complexity of optimal mechanisms. In the Bayesian model, the optimum is a menu with a continuum of options. When the information structure is unknown, screening on beliefs does not improve the seller's guarantee, so a single option suffices.

\paragraph{Proof strategy} We prove \cref{thrm: full characterization} by finding a saddle point of the seller's maxmin problem. We construct an information structure $\tau^*$ consistent with $F$ and show that a single option is the seller's best response against it. The guaranteed profit of any mechanism is at most its profit under $\tau^*$, which holds with equality for a single option because its profit does not depend on the information structure. Formally, if such $\tau^*$ exists and $(q_{SO},t_{SO})$ is optimal under it, then
\begin{align} \label{eqn: robust inequality chain}
    \Pi^* &= \sup_{(q,t)} \inf_{\tau} \Pi((q,t);\tau)\leq \sup_{(q,t)}  \Pi((q,t);\tau^*) = \Pi((q_{SO},t_{SO});\tau^*) \leq \Pi^*,
\end{align}
where the last inequality holds because a single option's profit under $\tau^*$ equals its guarantee, which is at most $\Pi^*$ by \cref{eqn: guaranteed lower bound}. Every inequality is therefore an equality, and the single option attains the robust optimum $\Pi^*$. 

Binary beliefs with mean $v_0$ recur throughout, so we use the following notation. For $a \leq v_0 \leq b$, let $\widehat{\mu}_{a,b}$ be the binary belief on $\{a,b\}$ with mean $v_0$. We now construct the worst-case information structure in the saddle point, which takes the form of a \emph{nested-pair} information structure.
\begin{definition} [Nested-pair beliefs and information structure] \label{def: canonical learning}
For $\overline{v} \geq v_0$, the \emph{nested-pair belief} $\mu_{\overline{v}}$ is
\begin{align*}
\mu_{\overline{v}} \coloneqq \widehat{\mu}_{\underline{v}(\overline{v}),\overline{v}} = (1-\alpha(\overline{v})) \delta_{\underline{v}(\overline{v})} + \alpha(\overline{v}) \delta_{\overline{v}},
\end{align*}
the binary belief on the high valuation $\overline{v}$ and its paired valuation $\underline{v}(\overline{v})$, with weight $\alpha(\overline{v})$ on $\overline{v}$ (see the arcs in \cref{fig:coupling-skew}). 
The \emph{nested-pair information structure} $\tau^*$ is supported on the set of nested-pair beliefs $\{\mu_{\overline{v}}: \overline{v} \geq v_0\}$, with the distribution of the high valuation $\overline{v}$ pinned down by
    \begin{align} \label{eqn: marginal condition}
        \tau^*\Big( \big\{\mu_{\overline{u}}: \overline{u} \in [v_0,\overline{v}]\big\}\Big) = F(\overline{v}) - F(\underline{v}(\overline{v})), \quad \overline{v} \geq v_0.
    \end{align}

\end{definition}

The nested-pair information structure represents the observed demand using only
binary beliefs, ordered by spread $\overline{v}-v_0$. The buyer with belief $\mu_{\overline{v}}$ faces two possible valuations, the high valuation $\overline{v}$ and the low valuation $\underline{v}(\bar v)$, which we write as
$\underline v$. The weight $\alpha(\overline{v})$ is then the probability that the buyer with belief $\mu_{\overline{v}}$ has the high valuation. The buyer's type is one-dimensional, indexed by the spread. Condition \eqref{eqn: marginal condition} pins down the distribution over nested-pair beliefs so that the valuation distribution is exactly \(F\).

Under $\tau^*$, the screening problem is tractable because beliefs are ordered by
spread. \cref{fig:coupling-skew} illustrates the construction. Each arc is a binary belief, and the arcs nest outward as the spread grows, covering the valuation distribution $F.$

\begin{proposition} \label{prop: best response of symmetric}
If $v_0\ge c$ and $F$ is weakly right-skewed, or if $v_0\le c$ and $F$ is weakly left-skewed, the single option $(q_{SO},t_{SO})$ is optimal under the nested-pair information structure $\tau^*.$
\end{proposition}

The proposition delivers \cref{thrm: full characterization} by the inequality chain \eqref{eqn: robust inequality chain}. 

\paragraph{Roadmap of the proof}
The next subsections explain the proof of \cref{prop: best response of symmetric} for deterministic mechanisms.\footnote{Deterministic mechanisms allocate the good with probability zero or one.}  We first show that the cost force restricts the optimal mechanism to a menu of
at most two options. We then show that skewness determines whether this menu reduces to a single option. Finally, we discuss stochastic mechanisms and how the argument breaks down when \cref{thrm: full characterization}'s conditions fail. The full proof is in \cref{app: optimality proof}.

\subsection{Cost force and reduction to two options}
Under the nested-pair information structure $\tau^*$, the cost force first restricts allocation patterns of optimal mechanisms. 
\begin{lemma} [Cost force] \label{lem: no distortion on top}
    For every optimal mechanism $(q,t)$ under $\tau^*$:
    \begin{itemize}
        \item if $v_0>c$, every high valuation is served: $q(\mu_{\overline{v}} , \overline{v}) = 1$ for $\tau^*$-almost every $\overline{v} > v_0$.
        \item if $v_0<c$, every low valuation is excluded: $q(\mu_{\overline{v}} , \underline{v}) = 0$ for $\tau^*$-almost every $\overline{v} > v_0$.
    \end{itemize}
\end{lemma}

The cost--mean comparison also shapes
the optimal allocation under $\tau^*.$ For symmetric demand, the optimal partially refundable option for $v_0>c$ has a strike
below the mean, so every high valuation is served. The optimal fully refundable option for
$v_0<c$ has a strike above the mean, so every low valuation is excluded. \cref{lem: no distortion on top} shows that the same allocation restriction holds for any optimum under $\tau^*$, even when demand is not
symmetric.

We sketch the argument. Suppose some nested-pair belief $\mu_{\overline{v}}$ receives the good with probability below one at its high valuation $\overline{v}$. Raise its allocation and transfer uniformly: for small $\epsilon >0$ and every $v \in \{\underline{v},\overline{v}\}$, set
\begin{align*}
    q'(\mu_{\overline{v}}, v) &= q(\mu_{\overline{v}}, v) +\epsilon \\
    t'(\mu_{\overline{v}}, v) &= t(\mu_{\overline{v}},v) + v_0 \epsilon.
\end{align*}
Since the belief has mean $v_0$, the uniform increase in the allocation raises the buyer's expected value by $v_0 \epsilon$. This gain is offset by an equal increase in transfer, so his time-0 payoff is unchanged and incentive compatibility is preserved.

The seller, however, gains from this perturbation. She collects an extra $v_0 \epsilon$ and pays only $c\epsilon$ more to provide the good, earning $\epsilon(v_0 -c) > 0$. The original mechanism was therefore suboptimal, and she raises the allocation until every high valuation is served with probability one. When $v_0<c$, the same perturbation loses $\epsilon(c-v_0) > 0$, so she lowers the allocation until no low valuation is served.

The next lemma shows the optimum under $\tau^*$ uses at most two options.

\begin{lemma}[Two options] \label{lem: two options} 
There exists an optimal mechanism $(q,t)$ under $\tau^*$ among deterministic mechanisms, a cutoff $\overline{v}^* \geq v_0$, and constants  $p_l$ and $p_h$ such that, for every nested-pair belief $\mu_{\overline{v}}$,
\begin{enumerate}
    \item (Lower-spread beliefs unscreened) if $\overline{v} < \overline{v}^*$, then $q(\mu_{\overline{v}},\overline{v}) = q(\mu_{\overline{v}},\underline{v}) = 1\{v_0 \geq c\}$, and $t(\mu_{\overline{v}}, \cdot) = v_0 1\{v_0 \geq c\}$.
    \item (Higher-spread beliefs screened) if $\overline{v} > \overline{v}^*$, then $q(\mu_{\overline{v}},\underline{v}) = 0$ and $q(\mu_{\overline{v}},\overline{v}) = 1$, 
    $t(\mu_{\overline{v}},\underline{v}) = p_l$ and $t(\mu_{\overline{v}},\overline{v}) = p_h.$
\end{enumerate}
\end{lemma}
The threshold $\overline{v}^*$ divides beliefs into lower-spread beliefs $(\overline{v} < \overline{v}^*)$, under which the buyer chooses the first option, and higher-spread beliefs $(\overline{v} > \overline{v}^*)$, under which he chooses the second. The cost force shapes the first option. By \cref{lem: no distortion on top}, when $v_0>c$ the high valuation must be served, so this option sells the good at every valuation for an upfront fee of $v_0$, extracting all of the buyer's surplus. When $v_0<c$, it never sells and charges nothing.  Let $\underline{v}^* \coloneqq \underline{v}(\overline{v}^*)$ denote the paired valuation of the threshold.

We focus on $v_0>c$, and \cref{app: optimality proof} handles the opposite case.  Call the two options the \emph{outright option} (pay $v_0$ at time $0$ for the good) and the \emph{screening option} (pay $p_l$ upfront, plus a strike $p_h-p_l$ if exercised), respectively.

The argument has two parts. First, a threshold $\overline{v}^*$ separates beliefs served at both valuations from beliefs served only at the high valuation. Being served only above a strike gives a payoff that is convex in the valuation, while being served at both valuations gives a linear payoff. As a result, the value of the former relative to the latter increases with spread, so higher-spread beliefs prefer the screening option and lower-spread beliefs prefer the outright option.\footnote{See \cref{lem: 1-1 must come before 0-1 common mean} in \cref{app: optimality proof} for a formal statement.}  

Second, one option suffices for all lower-spread beliefs, and another for all higher-spread beliefs. Beliefs that receive the same allocation could pay different transfers, but these differences are not needed:
\begin{itemize}
    \item Lower-spread beliefs ($\overline{v} < \overline{v}^*$) all exercise, so they must pay a common upfront fee. Any belief facing a higher fee would switch to the cheapest option that sells the good outright. This common fee must be exactly $v_0$ to extract as much as possible from the least-dispersed belief $\mu_{v_0}$ while keeping it participating. The outright option with fee $v_0$ then serves every lower-spread belief.
    \item For higher-spread beliefs ($\overline{v} > \overline{v}^*$), the seller reassigns each to the threshold type's option, which charges $p_h \coloneqq t(\mu_{\overline{v}^*},\overline{v}^*)$ if the buyer exercises and $p_l \coloneqq t(\mu_{\overline{v}^*},\underline{v}^*)$ if he does not, without losing profit. To see why, consider the following double deviation. The buyer with belief $\mu_{\overline v}$ reports $\mu_{\overline v^*}$ at time 0 and then reports $\overline v^*$ and  $\underline v^*$ when his true valuation is $\overline{v}$ and $\underline v$, respectively. This deviation gives him the same allocation as truthful reporting since he still obtains the good at his high valuation but not at his low one. Because this deviation is unprofitable by incentive compatibility and the allocation is unchanged, his expected transfer under $\mu_{\overline{v}^*}$'s option is at least that under his own option:
    \begin{align*}
        \alpha(\overline{v})p_h + (1-\alpha (\overline{v}))p_l \geq \Ex_{v \sim \mu_{\overline{v}}}\big[t(\mu_{\overline{v}}, v)\big].
    \end{align*}
    Reassigning him to $\mu_{\overline{v}^*}$'s option therefore weakly raises profit, and one screening option suffices for all higher-spread beliefs.
\end{itemize}
 \cref{app: optimality proof} verifies the remaining incentive compatibility constraints.

\subsection{Skewness force and reduction to a single option}

The skewness of the valuation distribution determines whether the two options in \cref{lem: two options} reduce to a single option. The skewness force determines the trade-off between the screening option's upfront fee and its strike.


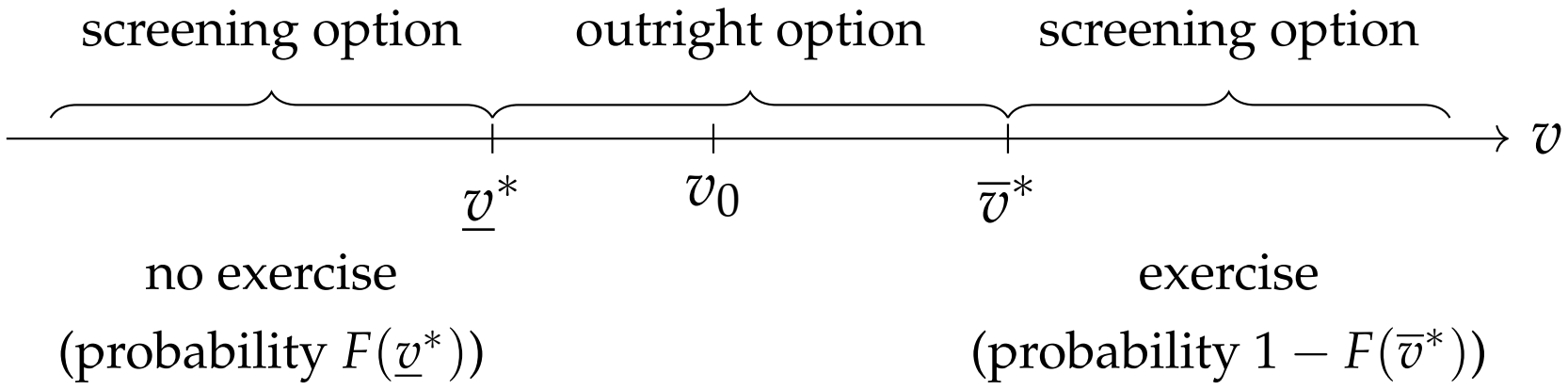
\begin{figure}[ht]
  \centering
  \resizebox{0.7\textwidth}{!}{
  \begin{tikzpicture}
  \def\vlo{-1.5}   
  \def\vhi{2.0}    

  \draw[->] (-4.8,0) -- (5.4,0) node[right] {$v$};

  \foreach \x/\lab in {\vlo/{\underline v^*}, 0/{v_0}, \vhi/{\overline{v}^*}}{
    \draw (\x,0.1) -- (\x,-0.1) node[below] {$\lab$};
  }

  \draw[decorate,decoration={brace,amplitude=5pt},yshift=4pt]
    (-4.5,0) -- (\vlo,0) node[midway,above=7pt] {\footnotesize screening option};
  \draw[decorate,decoration={brace,amplitude=5pt},yshift=4pt]
    (\vlo,0) -- (\vhi,0) node[midway,above=7pt] {\footnotesize outright option};
  \draw[decorate,decoration={brace,amplitude=5pt},yshift=4pt]
    (\vhi,0) -- (5.0,0) node[midway,above=7pt] {\footnotesize screening option};
  \node[below=18pt] at (-3.0,0) {\footnotesize no exercise};
  \node[below=18pt] at (-3.0,-0.5)  {\footnotesize (probability $F(\underline{v}^*)$)};
  \node[below=18pt] at (3.5,0)  {\footnotesize exercise};
   \node[below=18pt] at (3.5,-0.5)  {\footnotesize (probability $1-F(\overline{v}^*)$)};
  
\end{tikzpicture}}
  \caption{The two options under $\tau^*$: Lower-spread beliefs have valuations in the middle interval $[\underline{v}^*,\overline{v}^*]$; higher-spread beliefs have valuations in the extremes $[\underline{V},\underline{v}^*] \cup [\overline{v}^*, \overline{V}]$.}
  \label{fig:two-options}
\end{figure}

Suppose $F$ is right-skewed. By \cref{lem: two options}, the problem reduces to three parameters: the threshold $\overline{v}^*$ and the screening option's prices $p_h$ and $p_l.$ Fixing $\overline{v}^*$, the seller splits the screening option's price between an upfront fee $p_l$, paid whenever the buyer chooses the option, and a strike $p \coloneqq p_h-p_l$, paid only on exercise. The strike must lie between $\underline{v}^*$ and $\overline{v}^*$ (\cref{fig:two-options}) because the buyer with  a higher-spread belief exercises at his high valuation above $\overline{v}^*$ but not at his low valuation below $\underline{v}^*.$

Suppose the seller raises the strike by a small $\epsilon$. The buyer exercises at the same valuations, but revenue shifts in two ways:

 
\begin{itemize}
    \item The extra strike is collected whenever the buyer chooses the screening option and has his high valuation, which occurs with probability $1-F(\overline{v}^*)$. Revenue increases by $\big(1-F(\overline{v}^*)\big) \epsilon$.
    \item The higher strike raises the threshold type's expected payment by $\alpha(\overline{v}^*) \epsilon$ since he exercises with probability $\alpha(\overline{v}^*)$. To keep him participating, the seller lowers the upfront fee by this amount for every higher-spread belief, which the buyer holds with probability $P \coloneqq \Pr(v \geq \overline{v}^*) + \Pr (v \leq \underline{v}^*).$
\end{itemize}
The net profit change is 
\begin{align*}
    (1 - F(\overline{v}^*)) \epsilon - \alpha(\overline{v}^*)P \e = \big[\overline{\alpha}(\overline{v}^*)- \alpha(\overline{v}^*)\big]P \e, \qquad  \overline{\alpha}(\overline{v}^*) \coloneqq \frac{1 - F(\overline{v}^*)}{P},
\end{align*}
where $\overline{\alpha}(\overline{v}^*)$ is the probability that the buyer exercises given that he chooses the screening option, the average high-atom weight across higher-spread beliefs. Intuitively, the fee cut is determined by how often the threshold type exercises, while the strike gain depends on how often a buyer with a higher-spread belief exercises on average. Since $\alpha$ is decreasing (skewness force), the threshold type exercises more often: $\overline{\alpha}(\overline{v}^*) \leq \alpha(\overline{v}^*)$.\footnote{Formally, 
   $\alpha(\overline{v}^*) \geq \Ex[\alpha(\overline{v}) | \overline{v} \geq \overline{v}^*] = \Pr(v \geq \overline{v}^* | \overline{v} \geq \overline{v}^*) = \frac{1-F(\overline{v}^*)}{P} = \overline{\alpha}(\overline{v}^*),$ where the inequality follows from $\alpha$ being decreasing.
} The fee cut thus outweighs the strike gain, and the net change is nonpositive. 

Raising the strike never benefits the seller, so she sets the lowest strike that still excludes low valuations, $p = \underline{v}^*$. At this strike the threshold type values the option at
\begin{align*}
\alpha(\overline{v}^*) (\overline{v}^*-\underline{v}^*) + \big(1-\alpha(\overline{v}^*)\big)(\underline{v}^*-\underline{v}^*) = v_0-\underline{v}^*,
\end{align*}
where the equality follows because his valuations average to $v_0.$ This is exactly how much the lowest-spread type $\delta_{v_0}$ values the same option, so the threshold type earns no information rent from belief spread. The seller extracts this surplus through the upfront fee $p_l = v_0 - \underline{v}^*$, and the buyer pays $p_h = p_l + p = v_0$ in total if he exercises.



\paragraph{Reduction to a single option} 
 The single partially refundable option  with strike $\underline{v}^*$ is outcome-equivalent to the two-option mechanism. For higher-spread beliefs, the screening option is exactly the single option. Lower-spread beliefs have valuations in $[\underline{v}^*,\overline{v}^*]$, all at least the strike $\underline{v}^*$. Under the single option, they all exercise and pay $(v_0 - \underline{v}^*) + \underline{v}^* = v_0$, which is exactly the outright option's fee. The single option attains the optimum.  Intuitively, the optimal screening option already has a strike low enough that even  lower-spread beliefs exercise, so the separate outright option is redundant. Choosing the threshold $\overline{v}^*$ is then the same as choosing the strike $\underline{v}^* = \underline{v}(\overline{v}^*)$ in \cref{eqn: guaranteed lower bound}, which gives the strike $p^*$ of \cref{thrm: full characterization}.

\subsection{Extension to stochastic mechanisms} 
\label{subsection: proof sketch of right skew + stochastic allocation}

Robust mechanism design frequently yields random mechanisms \citep{du2018robustcommonvalue,Hinnosaar2020robustsequential,brooks2021robustcommonvalue,libgober2021informational}, and randomization may strictly raise revenue in Bayesian screening \citep{Courty2000seqscreening,li2025stochasticseqscreeening}.\footnote{ \cite{Courty2000seqscreening} give a simple example in which randomization strictly improves revenue: the second of two types faces more uncertainty but has a lower valuation mean than the first. \cite{li2025stochasticseqscreeening} show that randomization can improve revenue even when types are ordered by first-order stochastic dominance.}
Nevertheless, the single option is also optimal among stochastic mechanisms, with no further restriction on demand. 

The deterministic proof does not extend directly because the threshold structure in \cref{lem: two options} does not apply to stochastic mechanisms. 
We bound the buyer's information rent directly, replacing the threshold argument with downward incentive constraints, where a higher-spread type can mimic a lower-spread one. Under right-skewness, his information rent is bounded by the monotone envelope of the allocation rule, rather than
the allocation rule itself.\footnote{Formally, the monotone envelope of the allocation rule for low valuations is $q^\downarrow(\underline{v}) \coloneqq \inf_{\overline{u} \in [v_0,\overline{v}]} q(\mu_{\overline{u}}, \underline{u})$. This is the same unidirectional incentive-compatibility logic as in \cite{krahmer2025unidirectional}.} Optimizing over these envelopes yields a
threshold allocation, attained by a single option. The argument does not require a monotone allocation, so it may apply to other screening problems where monotonicity fails; the details are in \cref{app: optimality proof}.

\subsection{The conflict case}  \label{sec: prelim force conflict}
The robust optimality of a single option requires that it be the seller's best response to the nested-pair structure $\tau^*$, which holds when cost and skewness align. This subsection explains why the argument fails when cost and skewness conflict; \cref{sec: force conflict} analyzes this case.

First, the reduction to one option no longer holds. Consider $v_0>c$ with left-skewed $F$. Since $\alpha$ is increasing, the threshold type exercises less often than a buyer with a higher-spread belief does on average. Raising the strike on the screening option benefits the seller, so she sets the highest strike that still includes high valuations, with $p = \overline{v}^*$. As before, the threshold type earns no information rent, but now the seller extracts surplus through the strike: $p_l = 0$ and $p_h = \overline{v}^*$. The screening option becomes the fully refundable option with strike $\overline{v}^*$, and the menu pairs it with the outright option. The two options cannot reduce to a single option because no single strike implements the outcomes for both lower-spread and higher-spread beliefs. The lower-spread beliefs, with valuations in $[\underline{v}^*,\overline{v}^*]$, exercise at both valuations only under a strike below $\underline{v}^*$, whereas the fully refundable option's strike is $\overline{v}^*$, above $\underline{v}^*$.

Moreover, such a two-option menu cannot form a saddle point with the nested-pair information structure $\tau^*$. Unlike the single option, the menu screens on beliefs, so its profit varies across feasible information structures. Consider the information structure in which the buyer has no private information at time $0$, so his belief is $F$ itself. Under this belief, the two options give payoffs
\begin{align*}
    \Ex_{v \sim F}[v-v_0] =0,\quad \Ex_{v \sim F}[(v-\overline{v}^*)^+] > 0,
\end{align*}
so the buyer chooses the fully refundable option. The seller then earns only when $v > \overline v^*$ and loses the outright profit she earns from lower-spread beliefs under $\tau^*$. The menu therefore yields strictly lower profit under this information structure than under $\tau^*$, so the menu and $\tau^*$ do not form a saddle point.\footnote{\cref{prop: conflict and impossible saddle point} in \cref{app: force conflict} generalizes this by showing that no mechanism forms a saddle point with $\tau^*$.} Optimality under $\tau^*$ no longer implies robust optimality.

\section{Uniqueness and Dominance} \label{sec: uniqueness}
\cref{sec: optimality} showed that a single option is robustly optimal when cost and skewness align. This section shows that it is also the \emph{essentially unique} robustly optimal mechanism. Essential uniqueness implies that the single option is \emph{undominated}: no richer menu performs weakly better across information structures and strictly better under some \citep{borgers2025undominated}.




We first rule out ties among optimal single options.
\begin{definition}
    Cost $c$ is \textit{generic} if  the optimal-single-option problem
    \begin{align*}
        &\max_{p \in V} \big\{(v_0-p)^+ + (1-F(p))(p-c) \big\}
    \end{align*}
    has a unique maximizer.
\end{definition}
Every cost is generic except for at most countably many.\footnote{See a formal proof in \cref{lem: generic} in \cref{app: uniqueness proof}.} Without genericity, two optimal strikes would give two distinct optimal single options, and uniqueness would fail.

\begin{theorem} \label{thrm: uniqueness}
    Suppose cost is generic and cost and skewness align:
    either $v_0 >c$ and $F$ is weakly right-skewed, or $v_0<c$ and $F$ is weakly left-skewed. Then, $(q_{SO},t_{SO})$ is
    \begin{enumerate}
        \item  \textbf{the essentially unique robustly optimal mechanism}: for every robustly optimal mechanism $(q^*,t^*)$ and $\tau \in \mathcal{T}(F)$,
    \begin{align*}
        \Pr_{\mu \sim \tau, v \sim \mu}\Big( q^*(\mu,v) = q_{SO}(\mu,v), t^*(\mu,v) = t_{SO}(\mu,v)  \Big) = 1;
    \end{align*}
        \item \textbf{undominated}: no other mechanism performs at least as well under every information structure in $\mathcal{T}(F)$ and strictly better under some.
    \end{enumerate}
\end{theorem}
Essential uniqueness lies between \emph{revenue} uniqueness and \emph{mechanism} uniqueness. It is stronger than revenue uniqueness: two robustly optimal mechanisms agree in allocation and transfer at every valuation in the support of each belief, not just in revenue. It is weaker than mechanism uniqueness: they may differ at valuations outside the support, but these differences never affect outcomes.



Part 2 follows from essential uniqueness.  Any mechanism that weakly improves on
the single option for every information structure $\tau\in \mathcal{T}(F)$ would also be robustly optimal. Essential uniqueness would then imply that it coincides with the single option
in allocation and transfer almost surely under each $\tau$. It would then give the seller the same profit as the single option under every
information structure, so it cannot strictly improve on the single option. As a partial converse, \cref{sec: force conflict} shows that
the single option can be dominated when cost and skewness conflict.

We prove the theorem using the menu representation of mechanisms. Given a
mechanism $(q,t)$, let
\begin{align*}
    \mathcal{M}_{q,t} \coloneqq \Big\{\big(q(\mu, \cdot), t(\mu,\cdot ) \big): \mu \in \Delta(V), \Ex_\mu[v] = v_0 \Big\}.
\end{align*}
By IC-0, each belief selects its preferred \emph{option} from $\mathcal{M}_{q,t}$, so the mechanism is equivalent to offering the buyer this menu at time $0$, with the chosen option's allocation and transfer determined at time $1$.\footnote{Without loss of generality, we assume $\mathcal{M}_{q,t}$ is compact under the topology defined in  \cref{app: uniqueness proof}. Adding the limit points of existing options to the menu does not change the options the buyer chooses.}
Write the buyer's payoff from option $(q_i,t_i)$ at valuation $v$ as $u_i(v) = v q_i(v) - t_i(v)$, and its value under a belief $\mu$ as $U_i(\mu) = \Ex_{v \sim \mu}[u_i(v)].$ In this representation, the single option $(q_{SO},t_{SO})$ is the singleton menu $\{(q_{SO},t_{SO})\}$, and we call its only element the \emph{robust option}.

The rest of this section sketches why the single option is essentially the unique robustly optimal mechanism. Every robustly optimal mechanism must be optimal under the nested-pair information structure $\tau^*$, but this optimum is not unique, for two reasons. First, two optimal mechanisms under $\tau^*$ can differ on the support of $\tau^*$. Second, a menu can agree with the single option on the support of $\tau^*$ yet contain an option that some non-nested-pair belief would choose.

\cref{subsection: SOFP is in the menu} addresses the first by showing that every robustly optimal menu contains the robust option. \cref{subsection: no other option} addresses the second by showing that any additional option is either harmful under some
information structure or outcome-equivalent to the robust option. The formal proofs are in \cref{app: uniqueness proof}.

\subsection{Every robustly optimal menu contains the robust option} \label{subsection: SOFP is in the menu}


\begin{lemma} \label{lem: unique on support}
    Suppose cost is generic and that cost and skewness align. Then,
    \begin{enumerate}
        \item for any two optimal mechanisms $(q,t)$ and $(q',t')$ under $\tau^*$, 
        \begin{align*}
            \Pr_{\mu \sim \tau^*, v \sim \mu} \Big(q(\mu,v) = q'(\mu,v)\Big) = 1;
        \end{align*}
        \item the robust option $(q_{SO},t_{SO})$ belongs to every robustly optimal menu $\mathcal{M}^*.$
    \end{enumerate}
\end{lemma}

Part 1 says that genericity uniquely determines the allocation under nested-pair beliefs up to a measure-zero set of valuations. Part 2 says that every robustly optimal menu includes the robust option, possibly alongside others.

Part 2 does not follow from optimality under $\tau^*$ because the single option need
not be the unique optimal mechanism under $\tau^*$. To see this, consider a symmetric distribution with $v_0>c$. By \cref{thrm: optimal symmetric}, a single partially refundable option with strike $\underline{v}^* < v_0$ is robustly optimal. Let $\overline{v}^*$ denote its
paired valuation. Under $\tau^*$, the two-option menu from \cref{lem: two options} attains the same
profit: lower-spread beliefs choose the outright option, and higher-spread beliefs choose the fully refundable option with strike $\overline v^*$. Under symmetry, the gain from raising the strike exactly offsets the loss from lowering the upfront fee.


A menu can tie the single option under $\tau^*$ without containing the robust option. Such a menu is not robustly optimal, by the argument of \cref{sec: prelim force conflict}: when the buyer's belief is $F$ itself, the seller earns strictly less than under $\tau^*$. \cref{app: uniqueness proof} shows that the same logic rules out every optimal menu under $\tau^*$ that omits the robust option.




\subsection{No additional option can improve upon the single option} \label{subsection: no other option}

Although every robustly optimal menu contains the robust option, it might contain other options as well.
\cref{def: competing and dominated option} classifies them into two kinds. A \emph{competing} option is one that some belief strictly prefers to the robust option, and a \emph{dominated} option is one that no belief strictly prefers to the robust option. We show that a competing option strictly lowers the seller's profit under some information structure, while a dominated option never improves her profit.


\begin{definition} \label{def: competing and dominated option}
    Fix the robust option $(q_{SO},t_{SO})$. The option $(q_i,t_i)$ is \emph{weakly dominated} by the robust option if $U_i(\mu) \leq U_{SO}(\mu)$ for every $\mu \in \Delta_{v_0}$ and \emph{strictly dominated} if the inequality is strict for every such $\mu$. The option is a \emph{competing} option if $U_i(\mu) > U_{SO}(\mu)$ for some $\mu \in \Delta_{v_0}$.
\end{definition}

The next lemma gives a simple test that classifies an option using a single belief.

\begin{figure}[t]
  \centering
    \resizebox{0.42\textwidth}{!}{
      \begin{tikzpicture}
\begin{axis}[dompanel]
  \addplot[blue,   very thick] coordinates {(0,-3)     (2,-3)     (10,5)};
  \addplot[orange, very thick] coordinates {(0,-0.375) (8,-0.375) (10,1.625)};
  \addplot[orange, dashed, semithick, opacity=0.6] coordinates {(2,-0.375) (10,1.625)};
  \addplot[only marks, mark=*, color=green!55!black, mark size=2.8pt]
           coordinates {(2,0)};
  \addplot[only marks, mark=*, color=green!55!black, mark size=2.2pt]
           coordinates {(10,0)};
  \fill[red, opacity=0.12] (axis cs:4.7,0.375) rectangle (axis cs:5.3,0);
  \draw[red!75!black, {Latex[length=1.6mm]}-{Latex[length=1.6mm]}, thick]
        (axis cs:5,0) -- (axis cs:5,0.375);
  \addplot[only marks, mark=*, red!75!black, mark size=2pt] coordinates {(5,0.375)};
  \addplot[only marks, mark=*, blue,        mark size=2pt] coordinates {(5,0)};
  \node[anchor=north] at (axis cs:0,-0.15) {$\underline{V}$};
  \node[anchor=west]  at (axis cs:11.4,0)   {$v$};
  \node[anchor=south] at (axis cs:0,5.9)    {$u(v)$};
  \draw[blue,   very thick] (axis cs:0.5,5.4) -- (axis cs:1.7,5.4);
  \node[anchor=west, font=\footnotesize] at (axis cs:1.8,5.4) {Robust option $(q_{SO},t_{SO})$};
  \draw[orange, very thick] (axis cs:0.5,4.6) -- (axis cs:1.7,4.6);
  \node[anchor=west, font=\footnotesize] at (axis cs:1.8,4.6) {Competing option $(q_i,t_i)$};
  \node[anchor=north, font=\footnotesize] at (axis cs:5,-4.0)
       {testing belief $\widehat{\mu}_{p^*,\overline{V}}$};
\end{axis}
\end{tikzpicture}}%
    \label{fig:dom-testing}
  \caption{The dominance test. The value of the robust option  is zero on every belief supported in $[p^*,\overline{V}]$; the competing option is preferred to the robust option under the testing belief $\widehat{\mu}_{p^*,\overline{V}}$.}
  \label{fig:dominance}
\end{figure}
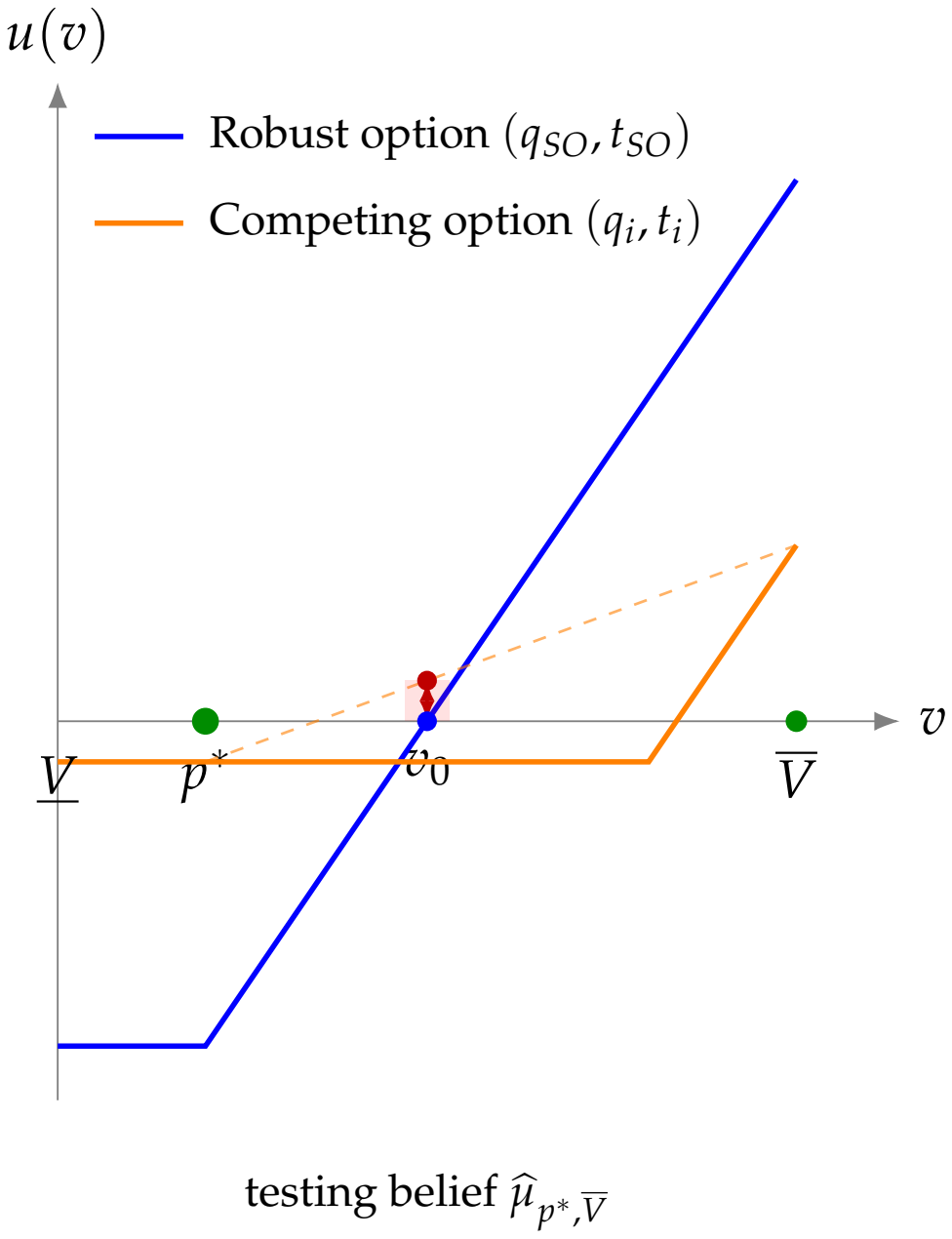

\begin{lemma} \label{lem: testing belief}
    An option $(q_i,t_i)$ is competing, strictly dominated by the robust option, or weakly but not strictly dominated, if and only if $U_i(\widehat{\mu}_{p^*,\overline{V}})$ is positive, negative, or zero, respectively.
\end{lemma}
Call $\widehat{\mu}_{p^*,\overline{V}}$ the \emph{testing belief}: if the buyer prefers the robust option to $(q_i,t_i)$ under this belief, then he prefers it under every other belief. On beliefs supported in $[p^*,\overline{V}]$, the robust option's payoff is affine and gives the buyer zero surplus, while the value of $(q_i,t_i)$ is increasing in spread because its payoff is convex (\cref{fig:dominance}). The gain $U_i(\mu) - U_{SO}(\mu)$ is therefore maximized at the most dispersed of these beliefs, $\widehat{\mu}_{p^*,\overline{V}}$. Extending the support below the strike $p^*$ does not raise this gain because below the strike the buyer also earns information rent from the robust option's refund.

\paragraph{An optimal mechanism offers no competing option.}

\begin{lemma} \label{lem: no undominated contract}
    No robustly optimal mechanism offers a competing option.
\end{lemma}
\cref{lem: no undominated contract} says that adding a competing option must lower the seller's guarantee. The single option earns the same profit under every information structure because the buyer chooses the robust option regardless of his belief. When the menu contains an additional option, his choice of option depends on his belief, and the seller becomes exposed to information structures that put weight on beliefs under which the new option is better for the buyer but worse for the seller. For a competing option, beliefs close to the testing belief are such beliefs. It remains to construct an information structure consistent with $F$ that puts positive probability on such a belief and under which the menu earns no more from other beliefs than the single option does.

To illustrate this, suppose the menu consists of the robust option and one competing option $(q_i,t_i)$. Consider an information structure that assigns probability $\rho$ to an \emph{eccentric} belief $\mu_{ecc}$ supported on $[p^*-\epsilon,p^*] \cup [\overline{V} - \epsilon,\overline{V}]$ for small $\epsilon>0$, so that $\mu_{ecc}$ is close to the testing belief, and probability $1-\rho$ to a \emph{residual} belief $\mu_{res}$ chosen so that $\rho \mu_{ecc} + (1-\rho)\mu_{res} = F$.

Because the eccentric belief is close to the testing belief, the buyer with the eccentric belief strictly prefers the competing option by \cref{lem: testing belief}. By construction, the eccentric belief puts no weight on valuations in $[p^*,c]$,\footnote{It is always suboptimal to have $p^* \in (c,v_0)$; otherwise,
\begin{align*}
    \max\{v_0-p^*,0\} + (1-F(p^*)) (p^*-c) < v_0 - c,
\end{align*}} so this belief exercises if and only if the valuation exceeds the cost. The robust option then generates the maximum total surplus from the eccentric belief.  Since profit is total surplus minus the buyer's surplus, the seller earns less from the eccentric belief than she would if the buyer chose the robust option.

In contrast, the residual belief strictly prefers the robust option. Because the value of an option is linear in the belief,
\begin{align*}
    \underbrace{U_{SO}(F) - U_i(F)}_{\geq 0} = \rho \underbrace{\big[U_{SO}(\mu_{ecc}) - U_i(\mu_{ecc}) \big]}_{< 0} + (1-\rho)\big[ U_{SO}(\mu_{res}) - U_i(\mu_{res}) \big].
\end{align*}
The left side is nonnegative because $F$ is the average of the nested-pair beliefs, each of which weakly prefers the robust option by \cref{lem: unique on support}.  The first term on the right is negative by \cref{lem: testing belief}. The second term must then be positive, so under the residual belief the buyer chooses the robust option, and the seller earns the same profit as if she offered just the robust option. Under this information structure, the menu earns strictly less than the single option's guarantee, so it is not robustly optimal. \cref{app: uniqueness proof} extends the construction to general menus.

\paragraph{Dominated options are redundant.} By \cref{lem: no undominated contract}, a robustly optimal menu consists of the robust option and weakly dominated options. Strictly dominated options are never chosen, so we drop them without loss. We now consider options that are weakly but not strictly dominated, with $U_i(\widehat{\mu}_{p^*, \overline{V}}) = 0.$

\begin{figure}[tb]
\centering
\begin{tikzpicture}
\begin{axis}[dompanel, x=0.42cm, y=0.52cm]
  \fill[gray, opacity=0.08] (axis cs:2,-3.2) rectangle (axis cs:10,5.3);

  \addplot[blue, very thick] coordinates {(0,-3) (2,-3) (10,5)};
  \addplot[violet, very thick] coordinates {(0,-1.5) (2,-1.5) (10,2.5)};

  \addplot[only marks, mark=*, black, mark size=2pt] coordinates {(5,0)};
  \node[anchor=east, font=\footnotesize] at (axis cs:4.6,0.55) {tie};

  \node[anchor=west]  at (axis cs:11.4,0) {$v$};
  \node[anchor=south] at (axis cs:0,5.9)  {$u(v)$};

  \draw[blue, very thick] (axis cs:0.4,5.4) -- (axis cs:1.6,5.4);
  \node[anchor=west, font=\footnotesize] at (axis cs:1.7,5.4)
       {$u_{\mathrm{SO}}$};
  \draw[violet, very thick] (axis cs:0.4,4.6) -- (axis cs:1.6,4.6);
  \node[anchor=west, font=\footnotesize] at (axis cs:1.7,4.6)
       {$u_i$ };

  \node[anchor=north, font=\footnotesize, gray!50!black] at (axis cs:6,-3.7)
       {};
\end{axis}
\end{tikzpicture}
\caption{A weakly dominated option: the flattened robust option, $u_i = \gamma \cdot u_{SO}$.}
\label{fig: tie option}
\end{figure}
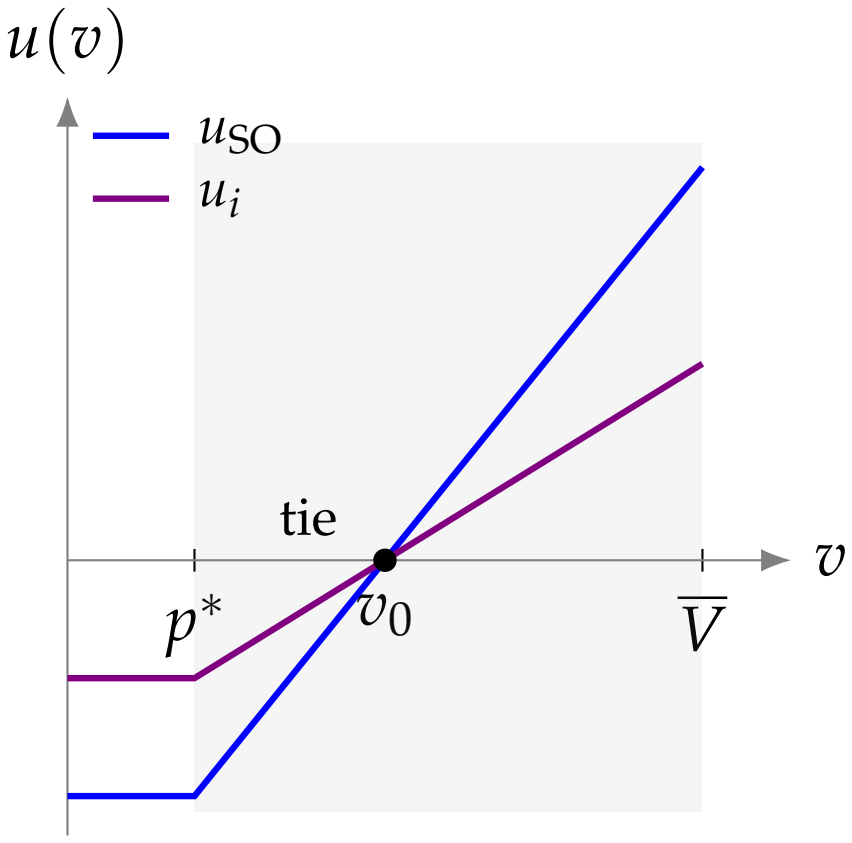

To illustrate why such an option does not help, consider the \emph{flattened} robust option, which scales the robust option's allocation and transfer by $\gamma < 1$:
\begin{align*}
    q_i(v) = \gamma q_{SO}(v), \quad t_i(v) = \gamma t_{SO}(v),
\end{align*}
so $u_i = \gamma \cdot u_{SO}$ (\cref{fig: tie option}).
No belief strictly prefers this option to the robust option because its value is a $\gamma$-fraction of the robust option's nonnegative value. Indifference holds exactly on beliefs supported in $[p^*,\overline{V}]$, where the robust option's value is zero.

On these beliefs, the robust option earns \emph{strictly} more than the flattened option. Every valuation in $[p^*,\overline{V}]$ exceeds the strike, so the robust option sells the good for sure at margin $v_0-c$, while the flattened option sells it with probability $\gamma$ and earns  $\gamma(v_0-c).$ Since $v_0>c$, the robust option earns $(1-\gamma) (v_0-c)$ more. The flattened option thus cannot raise the seller's profit. \cref{app: uniqueness proof} extends this argument to all weakly dominated options
and completes the proof of \cref{thrm: uniqueness}.



\section{When Cost and Skewness Conflict} \label{sec: force conflict}
\cref{sec: optimality,sec: uniqueness} show that a single option is essentially uniquely robustly optimal, and undominated, whenever cost and skewness align. When they conflict, no mechanism forms a saddle point with the nested-pair information structure $\tau^*$ (\cref{sec: prelim force conflict}). This section analyzes the conflict case.

The results depend on the cost level. At sufficiently low or high cost, the single option is uniquely robustly optimal regardless of skewness (\cref{prop: small cost}). At costs sufficiently close to the mean, all single options can be dominated by a two-option menu (\cref{prop: sofp dominated}), and finding a robustly optimal mechanism in this cost range remains an open question.

\subsection{Unique optimality of the single option at extreme costs} 
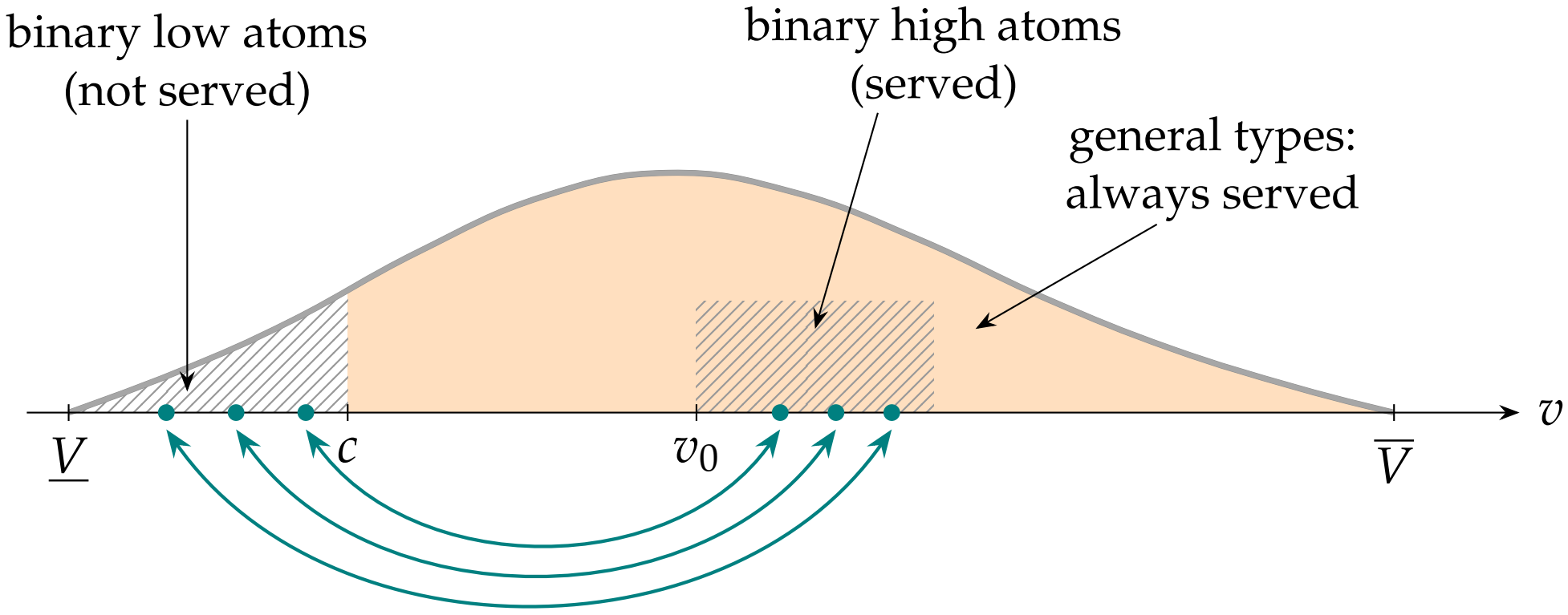
\begin{figure}[t]
\centering
\begin{tikzpicture}[>=Stealth, scale=1.15]
\def\den{plot[smooth,tension=0.75] coordinates{
 (0.5,0) (1.3,0.30) (2.1,0.66) (3.0,1.15) (3.9,1.55) (4.8,1.72)
 (5.7,1.58) (6.6,1.24) (7.5,0.82) (8.4,0.46) (9.3,0.18) (10.0,0)}}
\begin{scope}
  \clip \den -- (10.4,0) -- (0.5,0) -- cycle;
  \fill[orange!25] (2.5,0) rectangle (10.4,2);
  \fill[pattern=north east lines, pattern color=gray!80] (0.5,0) rectangle (2.5,2);
  \fill[pattern=north east lines, pattern color=gray!80] (5.0,0) rectangle (6.7,0.8);
\end{scope}
\draw[line width=1.4pt, gray!90] \den;
\draw[very thick, gray!70] \den;
\draw[->] (0.2,0) -- (10.9,0) node[right] {$v$};
\foreach \x/\lab in {0.5/{\underline V}, 2.5/{c}, 5/{v_0}, 10.0/{\overline V}}{
  \draw (\x,0.06) -- (\x,-0.06);
  \node[below] at (\x,-0.05) {$\lab$};
}
\foreach \l/\h in {1.2/6.4, 1.7/6.0, 2.2/5.6}{
  \draw[<->, teal, thick] (\l,-0.12) to[out=-55,in=-125] (\h,-0.12);
  \fill[teal] (\l,0) circle (1.7pt);
  \fill[teal] (\h,0) circle (1.7pt);
}
\node[align=center, font=\small] at (1.35,2.5) {binary low atoms\\ (not served)};
\draw[gray!200,->] (1.35,2.1) -- (1.35,0.15);
\node[align=center, font=\small] at (6.7,2.55) {binary high atoms\\ (served)};
\draw[gray!200,->] (6.3,2.15) -- (5.85,0.6);
\node[align=center, font=\small] at (8.7,1.75) {general types:\\ always served};
\draw[gray!200,->] (8.3,1.35) -- (7,0.6);
\end{tikzpicture}
\caption{Construction at low cost. Below-cost valuations (left band) each pair with a valuation just above $v_0$ (right band) into a right-skewed binary belief, to which \cref{thrm: full characterization} applies; all other valuations above $c$ are served.}
\label{fig:extreme-cost}
\end{figure}

\begin{proposition} \label{prop: small cost}
    Suppose cost is generic. There exist $\underline c_1,\overline c_1 \in (\underline{V},\overline{V})$ such that, whenever $c < \underline{c}_1$ or $c > \overline{c}_1$, a single option is essentially the unique robustly optimal mechanism.
\end{proposition}
Skewness is therefore relevant to unique optimality only at intermediate costs, where both forces shape how the seller splits the price between the upfront fee and the strike.

At extreme costs, the cost force outweighs the skewness force and determines the strike direction. When the cost is sufficiently low, trade is profitable at nearly every valuation, so the seller sells at most valuations, with a low strike and a high upfront fee. When the cost is sufficiently high, only high valuations are worth serving, so she sets a high strike and no upfront fee. A Bayesian seller would still offer the rich menu
of \cite{Courty2000seqscreening} at any interior cost. Ambiguity about the information structure reduces it to a single option.


 The proof constructs a non-nested-pair information structure, shown in \cref{fig:extreme-cost} for low cost, under which the single option is optimal. Each below-cost valuation is paired with a valuation just above the mean to form a binary belief with mean  $v_0$. Because below-cost valuations have small probability relative to the valuations available for matching, the pairs can be chosen so that the high-atom weight decreases with spread, which is the right-skewness condition used in \cref{thrm: full characterization}. Therefore, a single partially refundable option is optimal under these binary beliefs. All other valuations lie above cost and are pooled into a \emph{general} belief under which the same option always sells the good. The single option is thus optimal under the constructed information structure.

\subsection{Single options can be dominated when cost and skewness conflict}
At costs sufficiently close to the mean where cost and skewness conflict, 
there exists a menu with two options that dominates all single options, even though a single option can still be robustly optimal. We say that one mechanism \emph{dominates} another if it earns weakly more under every information structure in $\mathcal T(F)$ and strictly more under some.
\begin{proposition} \label{prop: sofp dominated}
    If $F$ is left-skewed, then there exists $\underline c_2<v_0$ such that, for every $c\in[\underline c_2,v_0)$, there exists a mechanism $(q,t)$ with two options, $|\mathcal{M}_{q,t}| = 2$, that dominates all single options.

    If $F$ is right-skewed, then there exists $\overline c_2>v_0$ such that, for every $c\in(v_0,\overline c_2]$, there exists a mechanism $(q,t)$ with two options that dominates all single options.
\end{proposition}

Dominance arises because the single option forgoes a profitable sale in this cost range. Take $F$ left-skewed with $c< v_0$. If the cost is sufficiently close to $v_0$, the best fully refundable option earns at least as much as every partially refundable option: for every $c \in [\underline{c}_2,v_0)$, with $\underline{c}_2$ as in \cref{prop: sofp dominated},
\begin{align*}
    \max_{p \geq v_0} (p-c)\big(1-F(p)\big) \geq \max_{p\leq v_0} \Big\{(v_0-p) +  (p-c)\big(1-F(p)\big)\Big\},
\end{align*}
so the optimal single option is a fully refundable option with strike $p > v_0$. It sells only at high valuations. If the buyer is certain that his valuation will be less than $p$, he never exercises even though his expected valuation $v_0$ exceeds the cost. Selling to him outright would earn $v_0-c$.

To recover this profit, the seller adds the outright option, which charges $v_0$ upfront for the good. When the buyer is certain that his valuation will be less than $p$, he gets zero surplus from both options, and when he chooses the outright option the seller earns $v_0-c$ instead of nothing. Under every other belief, the buyer strictly prefers the fully refundable option, so the seller's profit is unchanged. The menu therefore dominates the optimal single option.\footnote{The dominance result does not depend on seller-favorable tie-breaking, which is implicit in a direct mechanism. The menu dominates the single option in the strong set order: under the worst resolution of the buyer's choice it earns at least as much, and under the best resolution it earns strictly more.} It also dominates all other single options because a single option’s profit does not depend on the information structure. This reverses the logic of \cref{sec: uniqueness}, where no added option improves on the single option. The next result shows that two options suffice for an undominated menu.

\begin{proposition} \label{prop: two option undominated}
    Suppose cost is generic. If $F$ is either left-skewed or right-skewed, there exists an undominated mechanism $(q,t)$ with at most two options, $|\mathcal{M}_{q,t}| \leq 2.$
\end{proposition}
Consider below-mean costs. If $F$ is right-skewed, cost and skewness align, and the single option is undominated by \cref{thrm: uniqueness}. If $F$ is left-skewed, some menu of the same form as the one constructed above, an outright option paired with a fully refundable option, is undominated.\footnote{Whether this menu is also robustly optimal is an open question. It is optimal under $\tau^*$ but cannot form a saddle point, as discussed in \cref{sec: prelim force conflict}.}  The cost force favors the outright option, which sells at every valuation, while the skewness force favors the fully refundable option, which sells only at high valuations.

This may explain why simple two-option menus also appear in practice. A hotel offers a cheap non-refundable rate for a traveler sure of his plans and a refundable rate for an uncertain traveler.



\paragraph{Back to examples} \cref{fig:regime-and-loss}a combines these results for the linear-density family $f(v) = 1+\lambda\big(v-\frac{1}{2} \big)$, $\lambda \in [-2,2]$. A single option is uniquely robustly optimal when cost and skewness align (\cref{thrm: full characterization}) and at extreme costs (\cref{prop: small cost}). Below the blue dashed boundary the same conclusion holds among deterministic mechanisms, using the non-nested-pair information structure of \cref{fig:extreme-cost}.\footnote{Numerically, single-option optimality holds among stochastic mechanisms in this region. \cref{app: force conflict} describes the numerical implementation.} At every skewness level, a single option is uniquely robustly optimal, at least among deterministic mechanisms, for at least 70 percent of costs, and is dominated by adding an outright option for at most 1.4 percent of costs (\cref{prop: sofp dominated}), a thin band next to the mean line. Neither result applies to the remaining costs, at most 29 percent, which form the open region.

\cref{fig:regime-and-loss}b bounds the \emph{simplicity loss}: the fraction of the robust optimum that the seller forgoes by restricting attention to a single option,
\begin{align*}
    \mathcal{L}(c) \coloneqq 1- \frac{\Pi^*_{SO}}{\Pi^*},
\end{align*}
where $\Pi^*_{SO}$ is the best guaranteed profit of a single option and $\Pi^*$ is the maximum guaranteed profit over all mechanisms. The loss is zero wherever a single option is robustly optimal. In the open region, we derive an upper bound on the simplicity loss. The robust guarantee $\Pi^*$ is at most the Bayesian profit under any single information structure. Applying this to the information structure $\tau(c)$ from the proof of \cref{prop: small cost} gives\footnote{The formal definition of $\tau(c)$ is in \cref{app: force conflict}. Intuitively, a general belief pools valuations in $[c,v_0] \cup [\overline{V}_c,\overline{V}]$ for some $\overline{V}_c > v_0$, while binary beliefs pair each below-cost valuation in $[\underline{V},c] $ with one in $[v_0,\overline{V}_c]$.}
\begin{align*}
     \mathcal{L}(c) \leq 1- \frac{\Pi^*_{SO}}{\sup_{(q,t) \in \Phi} \Pi((q,t); \tau(c))}.
\end{align*}
\cref{fig:regime-and-loss}b plots this upper bound.  The simplicity loss is at most 13 percent. For left-skewed densities $(\lambda>0)$, the bound vanishes as the cost approaches the mean, where the single option is robustly optimal, or the dashed boundary of deterministic optimality. In between, it is maximized near the domination threshold of \cref{prop: sofp dominated}. When the cost is below the mean by more than $0.07$, the simplicity loss is at most 5 percent. 


\begin{figure}[p]
  \centering
  \begin{subfigure}[t]{\textwidth}
    \centering
    \includegraphics[height=.50\textheight]{full-regime-map.png}
    \caption{Full regime map. The single option is uniquely optimal when cost and
      skewness align and when cost is sufficiently low or high; all single options are dominated near the mean (red).}
  \end{subfigure}\par\hspace{1.2em}
  \begin{subfigure}[t]{\textwidth}
    \centering
    \includegraphics[height=.38\textheight]{ratio-heatmap.png}
    \caption{Worst-case profit loss of the single option under $\tau(c)$.}
  \end{subfigure}
  \caption{Regime map and performance loss for $f(v)=1+\lambda(v-\tfrac12)$.}
  \label{fig:regime-and-loss}
\end{figure}

\section{The Value of Knowing the Information Structure} \label{sec: Bayes vs maxmin}
The maxmin criterion can appear excessively pessimistic. How much would the seller gain from knowing how the buyer learns? We measure this gain by comparing the robust profit with the profit of a Bayesian seller who knows the information structure. To keep the Bayesian problem tractable, we use the class of information structures in \cite{Courty2000seqscreening}, under which the first-order approach is valid. Within this class, the gain depends on the cost. It vanishes as the cost approaches either extreme and, among costs near the mean, is maximized at $v_0$. For costs close to the mean, knowing the information structure also raises welfare.

In this class, the buyer’s valuation is his expected valuation plus a multiplicative dispersion shock:
\begin{align*}
    v = v_0+t \epsilon,
\end{align*}
where the shock $\epsilon$ (cdf $H$, density $h$, symmetric about zero) and the dispersion $t > 0$ (cdf $G$, density $g$) are independent. The buyer privately knows $t$ at time 0 and learns $v$ at time 1, so $t$ indexes his belief, and a higher $t$ means a more spread-out belief. Assume $\epsilon$ and $t$ have bounded support, so $v$ lies in a compact interval.\footnote{\cite{Courty2000seqscreening} assume full support, but the characterization still holds under our compact support. The case of full support further requires a transversality condition (we thank Eric Gao for this point).} This class excludes the nested-pair information structure because the shock has a density.

Under the assumption that $\lambda(t) \coloneqq \frac{1-G(t)}{tg(t)}$ is decreasing and below $1$, \cite{Courty2000seqscreening} characterize the optimal Bayesian allocation:
\begin{align*}
    q^*_{Bayes}(t,v) = 1 \bigg\{v > \frac{c-\lambda(t)v_0}{1-\lambda(t)} \bigg\}.
\end{align*}
When $v_0>c$, each type is served above a threshold increasing in the cost and decreasing in the dispersion.

The robust seller knows only the valuation distribution:
\begin{align*}
    F(u) = \Pr_{t,\epsilon}(v \leq u) = \Ex_t \bigg[H\Big(\frac{u-v_0}{t}\Big) \bigg].
\end{align*}
Since $\epsilon$ is symmetric, $F$ is symmetric about $v_0$, so the single option is robustly optimal (\cref{thrm: optimal symmetric}). The robust profit $\Pi_{Robust}(c)$ is then the profit of the optimal single option under $F$. The Bayesian profit $\Pi_{Bayes}(c)$ is the profit under the optimal Bayesian allocation above. Their difference is the \emph{seller's information value},
\begin{align*}
     \Delta_\Pi(c) \coloneqq \Pi_{Bayes}(c) - \Pi_{Robust} (c) \geq 0,
\end{align*}
which is nonnegative because the informed seller can always offer the same single option.

Writing total surplus as $\Ex[q(t, v)(v -c)]$, let $TS_{Bayes}(c)$ and $TS_{Robust}(c)$ be the surplus under  the Bayesian and robust mechanisms, respectively. Information is \emph{socially valuable} when $TS_{Bayes}(c) > TS_{Robust}(c)$. The next result analyzes both the seller's information value and the surplus comparison.

\begin{proposition} \label{prop: Bayes vs Robust}
There exists an open interval $B \subset (\underline{V},\overline{V})$ with $v_0 \in B$  such that:
\begin{enumerate}
    \item (Vanishes at the extremes) $\lim_{c \to \underline{V}} \Delta_\Pi(c) = \lim_{c \to \overline{V}} \Delta_\Pi(c)=0.$

    \item (Maximized at the mean) $\Delta_\Pi$ attains its maximum over $B$ at $c = v_0.$
    \item (Socially valuable in between) When $c \in B$, robustness distorts the allocation further from efficiency than the Bayesian mechanism, pointwise in $(t, v)$:
    \begin{enumerate}
        \item for $c\in B$ below $v_0$: $q^*_{Robust} \geq q^*_{Bayes} \geq q^*_{eff}$, so both oversell and the robust seller sells more; 
        \item for $c\in B$ above $v_0$: $q^*_{Robust} \leq q^*_{Bayes} \leq q^*_{eff}$, so both undersell and the robust seller sells less,
    \end{enumerate}
    where $q^*_{eff}(t,v) \coloneqq 1\{v \geq c\}$ is the efficient allocation. Consequently, $TS_{Robust}(c) < TS_{Bayes}(c)$ for every $c \in B$.
\end{enumerate}
\end{proposition}
The seller's information value vanishes at extreme costs. At low cost the robust seller already extracts almost all surplus through the upfront fee, and at high cost there is almost no surplus to extract. When cost is near the mean, the Bayesian seller varies the strike substantially across belief types, so a complex menu is most valuable there.

A better-informed seller also raises welfare. By Part 3 of \cref{prop: Bayes vs Robust}, at intermediate costs the robust allocation is pointwise further from efficiency than the Bayesian allocation. Below the mean, the robust seller sells at more valuations below cost than the Bayesian seller does. Above the mean, she sells at fewer valuations above cost. In both cases, total surplus is strictly lower under robustness. Knowing how the buyer learns reduces the allocative distortion that robustness creates.

The difference in distortion comes from the upfront fee. When $c \approx v_0$, the Bayesian threshold  $\frac{c - \lambda(t)v_0}{1-\lambda(t)}$ is close to $c$, so every belief type is offered a strike close to cost and the Bayesian seller trades nearly efficiently. The robust seller could set the same strike, but, to guarantee participation, her upfront fee can be at most $ (v_0-p)^+$, the surplus of the least-dispersed belief. As the uniform example of \cref{sec: SOFP} shows, this constraint distorts the optimal strike away from cost.

\paragraph{Quantitative value of information}

The next result shows that the value of information is substantial when cost is at the mean.

\begin{proposition}[Value of information at the mean] \label{prop: quantitative value of info}
Suppose $c=v_0$ and $\epsilon$ has a symmetric unimodal density. Define
\begin{align*}
    \rho_H :=
\frac{\Ex[\epsilon^+]}{\max_{u\ge 0}u (1-H(u))} .
\end{align*}
Then, $\rho_H\ge 2$, with equality for the uniform distribution. If $G$ is degenerate, then $\frac{\Pi_{\mathrm{Bayes}}(v_0)}
{\Pi_{\mathrm{Robust}}(v_0)} = \rho_H\ge 2$. More generally, if $\lambda$ is decreasing and below 1,
\begin{align*}
    \rho_H\frac{\underline t}{\Ex[t]}
\le
\frac{\Pi_{\mathrm{Bayes}}(v_0)}
{\Pi_{\mathrm{Robust}}(v_0)}
\le
\rho_H .
\end{align*}
\end{proposition}
When the dispersion $t$ is known, the Bayesian seller's profit at $c= v_0$ is exactly $\rho_H$ times the robust guarantee. The ratio $\rho_H$ compares the efficient surplus from positive shocks, $\Ex[\epsilon^+]$, with the monopoly profit under $H$, and it is at least two for symmetric unimodal noise. \cref{tab:rho} reports $\rho_H$ for several standard symmetric noise distributions.

When the dispersion is uncertain, the lower bound on the profit ratio is attenuated by the factor $\frac{\underline t}{\Ex[t]}.$ In the numerical example below, the lower bound is nearly tight.


\begin{table}[t]
\centering
\begin{tabular}{lcc}
\toprule
Distribution of $\epsilon$ & Density $h(\epsilon)$ & $\rho_H$ \\
\midrule
Uniform      & $\tfrac{1}{2}\, 1\{|\epsilon|\le 1\}$                 & $2.00$ \\
Epanechnikov & $\tfrac{3}{4}(1-\epsilon^{2})\,1\{|\epsilon|\le 1\}$ & $2.15$ \\
Triangular   & $(1-|\epsilon|)\,1\{|\epsilon|\le 1\}$               & $2.25$ \\
Normal       & $\tfrac{1}{\sqrt{2\pi}}\,e^{-\epsilon^{2}/2}$                 & $2.35$ \\
Logistic     & $\dfrac{e^{-\epsilon}}{\left(1+e^{-\epsilon}\right)^{2}}$     & $2.49$ \\
Laplace      & $\tfrac{1}{2}\,e^{-|\epsilon|}$                               & $2.72$ \\
\bottomrule
\end{tabular}
\caption{The value-of-information ratio $\rho_H$ across symmetric noise distributions.}
\label{tab:rho}
\end{table}

\paragraph{A numerical illustration}

Let the noise $\epsilon$ be parabolic on $[-a,a],$ with the Epanechnikov density $h(x) = \frac{3}{4a}\left(1-(x/a)^2\right)$, and let $t$ be uniform on $[\underline{t},\overline{t}]$. We set $v_0 = 5$, $\underline{t}=1$, $\overline{t} = 1.3$, and $a=2$ so that $\lambda$ is decreasing and $\lambda(t) < 1$.

\begin{figure}[htbp]\centering
\includegraphics[width=0.5\linewidth]{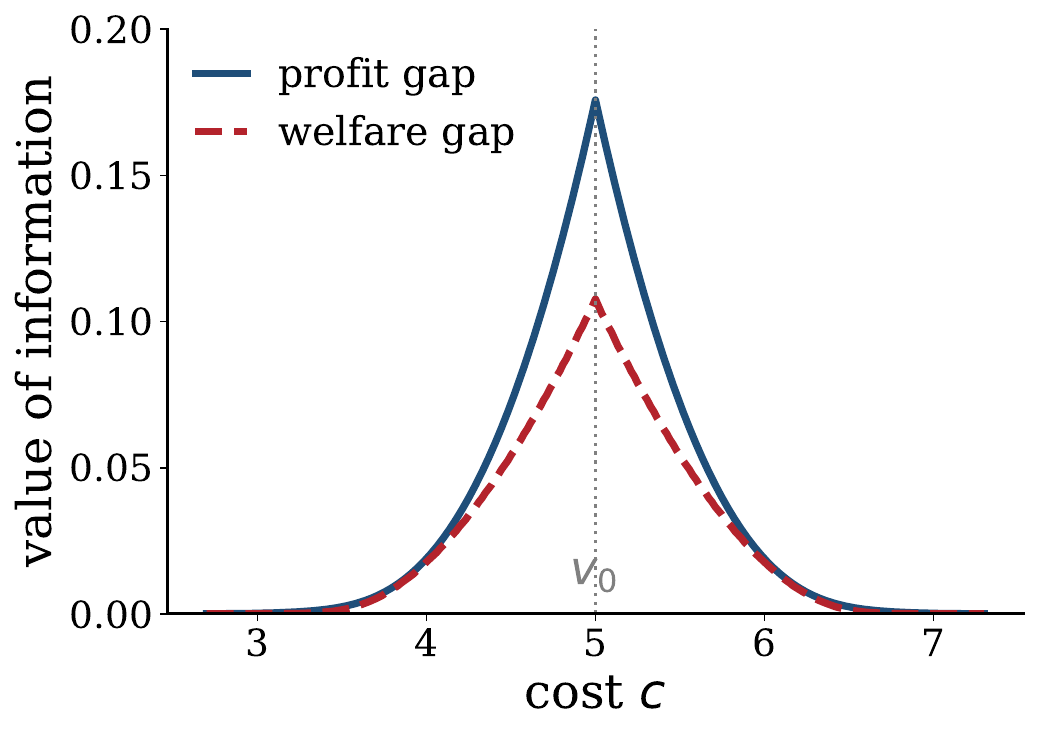}\caption{Seller's and social value of information} \label{fig:single-peak value}
\end{figure}

\cref{fig:single-peak value} plots the seller's information value $\Delta_\Pi(c)$ and the total-surplus gap $TS_{Bayes} (c) - TS_{Robust}(c)$. 
Both are maximized at the mean $v_0$ and vanish at the extremes.\footnote{The numerical specification satisfies stronger global properties than
\cref{prop: Bayes vs Robust} guarantees. These properties need not hold in general, and finding sufficient conditions for such global comparisons is an open question.} At $c=v_0$, the profit ratio is $1.88$, just above the lower bound of $1.87$ from \cref{prop: quantitative value of info}, so the factor $\frac{\underline t}{\Ex[t]}$ accounts for almost all of the effect of uncertain dispersion.

\begin{figure}[htbp]
  \centering
  \includegraphics[width=\textwidth]{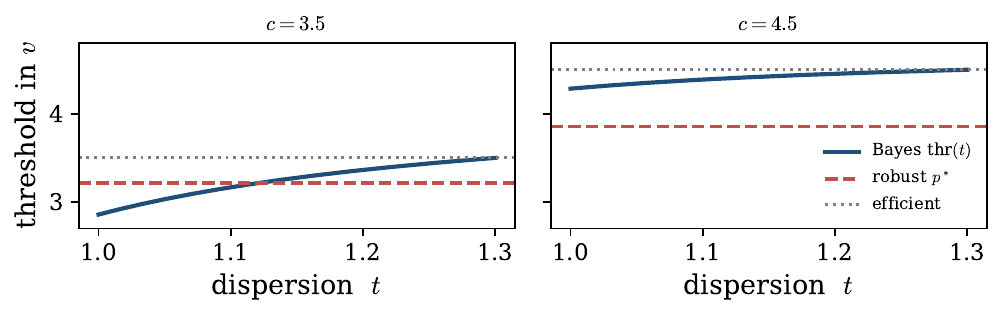}
  \caption{Allocation thresholds as functions of the dispersion $t$, for $c = 3.5$ (left) and $c=4.5$ (right)}
  \label{fig:voi_thresh}
\end{figure}

Each panel of \cref{fig:voi_thresh} plots the type-contingent Bayesian threshold $\mathrm{thr}_{Bayes}(t)$, the  robust threshold $p^*$, and the efficient threshold $c$. For a cost near the mean $(c = 4.5)$,  the thresholds are ordered the same way for every type, with $p^* \leq \mathrm{thr}_{Bayes}(t) \leq c$, so the robust seller oversells at every type and the welfare ranking is unambiguous, as in Part 3 of \cref{prop: Bayes vs Robust}. For a cost farther from the mean ($c=3.5$), the Bayesian threshold crosses $p^*$. The robust seller sells more to low-dispersion types and less to high-dispersion types, which illustrates why the pointwise comparison in Part 3 of \cref{prop: Bayes vs Robust} holds only for costs near the mean.

\section{Extension to Small Ambiguity about the Mean} \label{sec: small mean heterogeneity}

In this section, we allow  small ambiguity about the buyer's expected valuation around $v_0$, since a single partially refundable option is sensitive to misspecification of $v_0$. A buyer who always exercises pays $v_0$, so he would reject the option if his expected valuation were slightly below $v_0.$ In the terminology of \cite{ball2026robustrobustness}, the guarantee of the single option is not robust because the seller's profit decreases discontinuously as the buyer's expected valuation is perturbed slightly below $v_0$. When cost and skewness \emph{strictly} align, we show that a single option with a slightly lower upfront fee is still robustly optimal among deterministic mechanisms (\cref{prop: optimality mean ambiguity}).


Fix a small $\epsilon>0$. Write $m(\mu) \coloneqq \Ex_{v \sim \mu}[v]$. The seller now knows only that the buyer's expected valuation is within $\epsilon$ of $v_0$, so his belief lies in
\begin{align*}
    \Delta^\epsilon_{v_0} \coloneqq \Big\{ \mu \in \Delta(V): m(\mu) \in [v_0-\epsilon, v_0 + \epsilon] \Big\}
\end{align*}
An information structure is now $\tau \in \Delta(\Delta^{\epsilon}_{v_0})$, and for a valuation distribution $F$,
\begin{align*}
    \mathcal{T}^\epsilon(F) \coloneqq \Big\{\tau \in \Delta(\Delta^\epsilon_{v_0}): F_\tau = F \Big\}
\end{align*}
is the set of information structures consistent with $F$. The seller's robust problem becomes
\begin{align*}
    \Pi^*_{amb} &\coloneqq \sup_{(q,t) \in \Phi} \inf_{\tau \in \mathcal{T}^\epsilon(F)} \Pi((q,t);\tau). 
\end{align*}
A mechanism $(q,t) \in \Phi$ is \emph{robustly optimal under mean ambiguity} if it attains the maximum guaranteed profit $\Pi^*_{amb}.$

A single option must now be accepted under every belief in
$\Delta^{\epsilon}_{v_0}$. Participation binds for the point-mass belief at the lowest expected valuation $v_0-\epsilon$, so the upfront fee is $(v_0-\epsilon-p)^+$. As in the baseline, a fully refundable option has no upfront fee. 

\begin{proposition}\label{prop: optimality mean ambiguity}
Suppose $f$ is Lipschitz and strictly positive on $V$, and there exists $\delta> 0$ such that either
\begin{enumerate}
    \item $v_0>c$ and $F$ is uniformly strictly right-skewed, i.e., $\alpha' < -\delta$; or
    \item $v_0<c$ and $F$ is uniformly strictly left-skewed, i.e., $\alpha' > \delta$.
\end{enumerate}
Then there exists $\overline{\epsilon}>0$ such that, for every $\epsilon < \overline{\epsilon}$, a single option is robustly optimal under mean ambiguity among deterministic mechanisms. 


\end{proposition}
\cref{prop: optimality mean ambiguity} shows that, when cost and skewness \emph{strictly} align, a single option with a slightly lower upfront fee is robustly optimal under mean ambiguity among deterministic mechanisms when $\epsilon$ is small. The main result therefore does not require the seller to know $v_0$ exactly. \cref{app: mean heterogeneity proof} also considers a seller who knows the distribution of the buyer's expected valuation. When $\epsilon$ is small, this additional information does not improve the robust guarantee. When $\epsilon$ is large, the seller may screen only on the expected valuation.

\begin{figure}[tbp]
  \centering
  \includegraphics[width=0.5\textwidth]{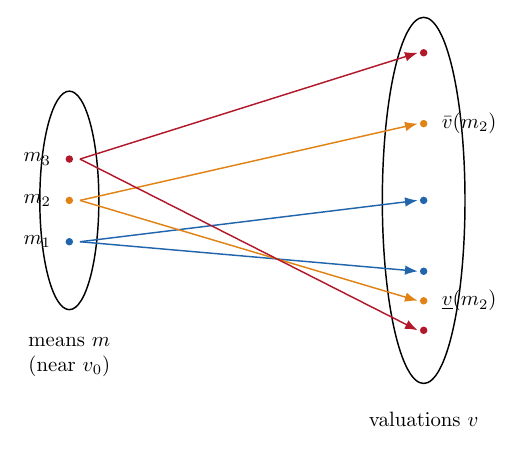}
  \caption{The left-curtain coupling for three means $m_1<m_2<m_3$ near $v_0$. Each mean $m_i$ is assigned a binary
belief $\{\underline{v}(m_i),\overline{v}(m_i)\}$ with mean $m_i$.}
  \label{fig:leftcurtain}
\end{figure}

In the baseline, the worst-case information structure pairs low and
high valuations into binary beliefs with mean $v_0$. When the mean is uncertain, we use the left-curtain coupling of \cite{Beiglbock2016MOT} as the information structure. We choose a distribution $F_0$ of means within $\epsilon$ of $v_0$, and the coupling assigns a binary belief to each mean so that the means are distributed according to $F_0$ and the valuations according to $F$. Binary beliefs with higher means are more spread out as \cref{fig:leftcurtain} illustrates. \cref{app: mean heterogeneity proof} gives the formal definition and proof.

\section{Conclusion} \label{sec: conclusion}
We have shown that ambiguity about how the buyer learns can make simple sequential-screening contracts optimal. When cost and skewness align, a single option is robustly optimal and undominated. A richer menu then
does not raise the seller's guarantee and can lower her profit under some information structures. Richer screening contracts therefore require information about learning beyond the demand curve.

We close with two open questions. First, which coarse signals about learning  make richer screening worthwhile? For example, if the seller could ask the buyer his willingness to pay at a given strike, how much of the value of sequential screening would that single answer restore? Second, under what weaker restrictions on demand is a single option
robustly optimal? These questions are relevant to many dynamic markets, including insurance, credit, durable goods, and
labor, where sellers often observe static demand more readily than the learning process.

\setstretch{0.8}
\setlength{\bibsep}{0pt}
\bibliography{references}

\appendix
\crefalias{section}{appendix}

\normalsize 
\setstretch{1.1}

\section{Omitted Proofs from \cref{sec: model,sec: optimality}} \label{app: optimality proof}
This appendix collects the remaining proofs from \cref{sec: model,sec: optimality}.
\subsection{On-support and full-support direct mechanisms}
The revelation principle also takes a form in which the buyer reports only a valuation in the support of his reported belief. We show that this form is
equivalent to the full-support form used in \cref{sec: model}.

Let  $M \coloneqq \big\{(\mu,v) \in \Delta_{v_0} \times V: v \in \text{supp } \mu \big\}$. An \emph{on-support direct mechanism} is a pair $(\underline q,\underline t)$ with $\underline q:M\to[0,1]$ and $\underline t:M\to\mathbb{R}$, satisfying incentive compatibility: for all beliefs $\mu,\mu'\in\Delta_{v_0}$ and a mapping $\sigma: \text{supp } \mu \to \text{supp } \mu'$,
\begin{align}
    &\Ex_{v \sim \mu}\Big[ \underline{q}(\mu, v) v - \underline{t}(\mu,v) \Big] \geq \Ex_{v \sim \mu}\Big[ \underline{q}(\mu', \sigma(v)) v - \underline{t}(\mu',\sigma(v)) \Big],  \tag{on-IC-0} \\ 
    &\underline{q}(\mu,v)v - \underline{t}(\mu,v) \geq \underline{q}(\mu,v')v - \underline{t}(\mu,v'). \tag{on-IC-1}
\end{align}
Condition (on-IC-1) is truthful valuation reporting after a truthful belief
report, and (on-IC-0) rules out the double deviation in which the buyer reports
belief $\mu'$  and then reports his valuation through any map $\sigma$. Unlike (IC-0), this cannot be reduced to a single deviation with truthful valuation reporting. Once the buyer misreports his belief as $\mu'$, his true valuation $v$ need not lie in the support of $\mu'.$ 

A \emph{full-support} direct mechanism $(q,t)$, with $q:\Delta_{v_0}\times V\to[0,1]$
and $t:\Delta_{v_0}\times V\to\mathbb{R}$, satisfies (IC-1) and (IC-0) of \cref{sec: model}
over all of $V$. The two mechanisms $(q,t)$ and $(\underline{q},\underline{t})$ \emph{yield the same outcome} if $q=\underline q$
and $t=\underline t$ on $M$.

\begin{proposition} \label{prop: full vs on}
    Every full-support direct mechanism has an outcome-equivalent on-support direct
mechanism, and every on-support direct mechanism has an outcome-equivalent
full-support direct mechanism.
\end{proposition}
\begin{proof} [Proof of \cref{prop: full vs on}]
    The first direction is immediate. The restriction of a full-support mechanism
$(q,t)$ to $M$ is an on-support mechanism, and (IC-1) and (IC-0) restrict to
(on-IC-1) and (on-IC-0).

    For the converse, fix an on-support mechanism $(\underline q,\underline t)$ and define, for each belief $\mu$,
    \begin{align*}
        u_\mu(v) = \sup_{u \in \text{supp } \mu} \underline{q}(\mu,u)v - \underline{t}(\mu,u).
    \end{align*}
    As a supremum of affine functions of $v$, $u_\mu$ is convex. By (on-IC-1), the buyer with belief $\mu$ and valuation $v\in\text{supp }\mu$ prefers to report $v$, so
    \begin{align} \label{eqn: u_mu}
u_\mu(v)=\underline q(\mu,v)v-\underline t(\mu,v)\qquad\text{for all }
v\in\operatorname{supp}\mu. 
\end{align}

    Extend $(\underline q,\underline t)$ to a full-support mechanism $(q,t)$ by setting
     \begin{align*}
        q (\mu,v) = \begin{cases}
            \underline{q}(\mu,v), & v\in\operatorname{supp}\mu,\\
            \text{any subderivative of $u_\mu$ at $v$},  &v\notin\operatorname{supp}\mu,
        \end{cases}
        \qquad t(\mu,v) = q(\mu,v)v - u_\mu(v).
    \end{align*}
    By \eqref{eqn: u_mu}, $q=\underline q$ and
$t=\underline t$ on $M$, so the two mechanisms yield the same outcome. Since
$u_\mu$ is convex, by (on-IC-1) and \eqref{eqn: u_mu}, the map $q(\mu,\cdot)$
is a subderivative of $u_\mu$ at every $v\in V$.

We first verify (IC-1). Fix $\mu$ and $v$. For every $u\in V$,
\begin{align*}
    q(\mu,u)v-t(\mu,u)=u_\mu(u)+q(\mu,u)(v-u)\ \le\ u_\mu(v),
\end{align*}
where the equality uses $t(\mu,u)=q(\mu,u)u-u_\mu(u)$ and the inequality is the
subderivative inequality for the convex function $u_\mu$. Equality holds at $u=v$,
so
\begin{align*}
    q(\mu,v)v-t(\mu,v)=u_\mu(v)=\sup_{u\in V}\ q(\mu,u)v-t(\mu,u),
\end{align*}
which is (IC-1). Next, we verify (IC-0). Fix $\mu$ and $\mu'$. By the identity above and then \cref{eqn: u_mu},
\begin{align*}
    \mathbb{E}_{v\sim\mu}\!\left[q(\mu,v)v-t(\mu,v)\right]
=\mathbb{E}_{v\sim\mu}\!\left[u_\mu(v)\right]
=\mathbb{E}_{v\sim\mu}\!\left[\underline q(\mu,v)v-\underline t(\mu,v)\right].
\end{align*}
Since $\sigma$ can be chosen pointwise, (on-IC-0) gives
\begin{align*}
\mathbb{E}_{v\sim\mu}\!\left[\underline q(\mu,v)v-\underline t(\mu,v)\right]
\ &\ge\ \sup_{\sigma}\ \mathbb{E}_{v\sim\mu}\!\left[\underline q(\mu',\sigma(v))v-\underline t(\mu',\sigma(v))\right]
\\
&=\mathbb{E}_{v\sim\mu}\!\left[\sup_{u\in\operatorname{supp}\mu'}\underline q(\mu',u)v-\underline t(\mu',u)\right]
\\
&=\mathbb{E}_{v\sim\mu}\!\left[u_{\mu'}(v)\right] \\
&= \Ex_{v \sim \mu}\Big[q (\mu',v)v - t(\mu',v) \Big].
\end{align*}
Hence, 
\begin{align*}
\mathbb{E}_{v\sim\mu}\!\left[q(\mu,v)v-t(\mu,v)\right]
\ \ge\ \mathbb{E}_{v\sim\mu}\!\left[q(\mu',v)v-t(\mu',v)\right],
\end{align*}
which is (IC-0).
\end{proof}

\subsection{Proof of \cref{lem: SOFP characterization}}
\begin{proof}[Proof of \cref{lem: SOFP characterization}]
    The set of single options with binding participation is clearly convex because the binding participation of single options is a linear constraint. Next, we characterize extreme points of the set of single options with binding participation. Consider any single option $(q,t).$ First, $q$ uniquely determines $t$ by the static envelope condition:
    \begin{align*}
        t(v_0) &= v_0q(v_0) - U(\delta_{v_0},v_0)   = v_0q(v_0) \\
        t(v) &= vq(v) - U(\delta_{v_0},v_0) - \int_{v_0}^v q(u) du,
    \end{align*}
    and thus $t(\cdot)$ is linear in $q(\cdot)$ as well. Hence, every extreme point of the set of single options with binding participation is induced by an extremal allocation rule $q_{ext}$ which can be written as $q_{ext}(v) = 1\{v \geq p\}$ for some $p \in V$ since any allocation rule is weakly increasing and lies in $[0,1]$. The induced transfer rule is
    \begin{align*}
        t_{ext}(v) &=  vq_{ext}(v_0) - U(\delta_{v_0},v_0) - \int_{v_0}^v q_{ext}(u) du = (v_0-p)^+ + p1\{v \geq p\},
    \end{align*}
    for every $ v \in V$, as required.
\end{proof}

\subsection{Proof of \cref{lem: no distortion on top}}
\begin{proof} [Proof of \cref{lem: no distortion on top}]
Define a new mechanism $(q_1,t_1)$ as follows: for every $\overline{v} \geq v_0$,
\begin{align*}
    q_1(\mu_{\overline{v}}, v) &= \begin{cases}
        q(\mu_{\overline{v}},v) + (1 - q(\mu_{\overline{v}},\overline{v})) &\text{if $v \leq \overline{v}$} \\
        1 &\text{if $v \geq \overline{v}$}
    \end{cases} \\
    t_1(\mu_{\overline{v}}, v) &= \begin{cases}
       t(\mu_{\overline{v}}, v) + v_0(1 - q(\mu_{\overline{v}},\overline{v})) &\text{if $v \leq \overline{v}$,} \\
         t(\mu_{\overline{v}}, \overline{v}) + v_0(1 - q(\mu_{\overline{v}},\overline{v})) &\text{if $v \geq \overline{v}$}.
    \end{cases}
\end{align*}

\underline{First, $q_1$ is feasible in the sense that $q_1 \in [0,1].$} This is because $q(\mu_{\overline{v}},\overline{v}) \geq  q(\mu_{\overline{v}},v)$ when $v \leq \overline{v}$ by IC-1 of $(q,t).$

\underline{Second, we verify IC-1.} Define the net utility functions $U = vq-t$ and $U_1 = vq_1-t_1$. From the standard envelope argument, it suffices to check the following
\begin{enumerate}
    \item \textbf{$q_1$ is increasing in $v.$} This is clearly true by monotonicity of $q$.
    \item \textbf{$\frac{\partial U_1}{\partial v} = q_1(\mu_{\overline{v}},v)$ almost everywhere.} This is true because, when $v \leq \overline{v}$,
    \begin{align*}
        U_1(\mu_{\overline{v}},v) =  U(\mu_{\overline{v}},v)  + (v-v_0)(1 - q(\mu_{\overline{v}},\overline{v})),
    \end{align*}
    implying
    \begin{align*}
        \frac{\partial U_1}{\partial v} = \frac{\partial U}{\partial v} + (1 - q(\mu_{\overline{v}},\overline{v})) =  q(\mu_{\overline{v}},v) + (1 - q(\mu_{\overline{v}},\overline{v})) = q_1(\mu_{\overline{v}}, v),
    \end{align*}
    where the second equality is from IC-1 for $(q,t).$ When $v \geq \overline{v}$, this is true because $\frac{\partial U_1}{\partial v} = 1 = q_1(\mu_{\overline{v}},v)$ as $t_1(\mu_{\overline{v}},v)$ is constant in $v$.
\end{enumerate}

\underline{Next, we verify IC-0.} First, we will show that
\begin{align*}
    U_1(\mu_{\overline{v}},v) \leq U(\mu_{\overline{v}},v)  + (v-v_0)(1 - q(\mu_{\overline{v}},\overline{v})),
\end{align*}
and it becomes equality whenever $v \leq \overline{v}.$ We earlier showed this for the case $v \leq \overline{v}.$ Suppose $v > \overline{v}$. We have
\begin{align*}
    U_1(\mu_{\overline{v}},v) &= v - t(\mu_{\overline{v}}, \overline{v}) - v_0(1 - q(\mu_{\overline{v}},\overline{v})) \\
    &= \big(vq(\mu_{\overline{v}},\overline{v})-t(\mu_{\overline{v}},\overline{v}) \big)  + (v-v_0)(1 - q(\mu_{\overline{v}},\overline{v})) \\
    &\leq \big(vq(\mu_{\overline{v}},v)-t(\mu_{\overline{v}},\overline{v}) \big)  + (v-v_0)(1 - q(\mu_{\overline{v}},\overline{v})) \tag{$v \geq \overline{v}$ and IC-1 for $(q,t)$} \\
    &= U(\mu_{\overline{v}},v)  + (v-v_0)(1 - q(\mu_{\overline{v}},\overline{v})),
\end{align*}
as required. This implies, for every $\mu \in \Delta_{v_0}$ and $\overline{v} \geq v_0$, we have
\begin{align*}
    \Ex_{v \sim \mu}[U_1(\mu_{\overline{v}},v)] \leq \Ex_{v \sim \mu}[U(\mu_{\overline{v}},v)]  + \Ex_{v \sim \mu}[v-v_0](1 - q(\mu_{\overline{v}},\overline{v})) = \Ex_{v \sim \mu}[U(\mu_{\overline{v}},v)],
\end{align*}
and it becomes equality whenever $\text{supp } \mu \subset [\underline{V},\overline{v}].$ Since $\text{supp } \mu_{\overline{v}} = \{\underline{v},\overline{v}\}$, we must have $\Ex_{v \sim \mu_{\overline{v}}} [U_1(\mu_{\overline{v}},v)] = \Ex_{v \sim \mu_{\overline{v}}}[U(\mu_{\overline{v}},v)]$. This concludes IC-0 because, for every $\mu \in \Delta_{v_0}$ and $\overline{v} \geq v_0$,
\begin{align*}
    \Ex_{v \sim \mu}[U_1(\mu,v)] = \Ex_{v \sim \mu}[U(\mu,v)] \overset{\text{IC-0}}{\geq} \Ex_{v \sim \mu}[U(\mu_{\overline{v}},v)] \geq \Ex_{v \sim \mu}[U_1(\mu_{\overline{v}},v)],
\end{align*}
and
\begin{align*}
    \Ex_{v \sim \mu_{\overline{v}}} [U_1(\mu_{\overline{v}},v)] = \Ex_{v \sim \mu_{\overline{v}}}[U(\mu_{\overline{v}},v)] \overset{\text{IC-0}}{\geq} \Ex_{v \sim \mu_{\overline{v}}}[U(\mu,v)] \geq \Ex_{v \sim \mu_{\overline{v}}}[U_1(\mu,v)].
\end{align*}
These together imply $(q_1,t_1)$ is a direct mechanism. However, under $\tau^*$, the seller's profit is improved by
    \begin{align*}
        \Ex[(v_0-c) (1 - q(\mu_{\overline{v}},\overline{v}))] \geq 0
    \end{align*}
    because $v_0 > c.$ If $(q,t)$ is optimal under $\tau^*$, then the above inequality must be equality. Hence, $q(\mu_{\overline{v}},\overline{v}) = 1$ almost surely, as required. This proves the case $v_0>c$. The case $v_0 <c$ follows by lowering the allocation probability instead.
\end{proof}

\subsection{Proof of \cref{lem: two options}}
For a nested pair $(\underline{v},\overline{v})$ we write $\alpha(\underline{v}) \coloneqq 1-\alpha(\overline{v})$ for the probability of the low valuation. For each belief $\mu_{\overline{v}}$ and valuation $v \in \{\underline{v},\overline{v}\}$, write $\hat{q}(v) \coloneqq q(\mu_{\overline{v}},v)$ and $\hat{t}(v) \coloneqq t(\mu_{\overline{v}},v),$ respectively. We begin a useful lemma.
\begin{lemma} \label{lem: 1-1 must come before 0-1 common mean}
    For every $\overline{u} < \overline{v}$, no incentive-compatible mechanism can have $q(\mu_{\overline{u}} , \overline{u}) =1$ and $q(\mu_{\overline{u}} , \underline{u}) =0$, but $q(\mu_{\overline{v}} , \overline{v}) = q(\mu_{\overline{v}} , \underline{v}) = 1$.
\end{lemma}
\begin{proof}[Proof of \cref{lem: 1-1 must come before 0-1 common mean}]
    Suppose a contradiction that such $\overline{u}$ and $\overline{v}$ exist. Since $\hat{q}(\underline{v}) = \hat{q}(\overline{v}) = 1$, implying $\hat{t}(\underline{v}) = \hat{t}(\overline{v})  \eqqcolon t^*$ by IC-1 for type $\mu_{\overline{v}}$. IC at time $0$ for type $\mu_{\overline{v}}$ implies
    

    \begin{align*}
        \underbrace{\alpha({\overline{v}}) (\overline{v} - t^*_v) + \alpha({\underline{v}}) (\underline{v} - t^*)}_{v_0 - t^*} &\geq \Ex_{v \sim \mu_{\overline{v}}}\Big[U(\mu_{\overline{u}}, v) \Big]
        > \Ex_{v \sim \mu_{\overline{u}}}\Big[U(\mu_{\overline{u}}, v) \Big],
    \end{align*}
    where the last inequality follows from the fact that $\mu_{\overline{v}}$ is a mean-preserving spread of $\mu_{\overline{u}}$, and the static utility function $U(\mu_{\overline{u}} , \cdot)$ is convex and not affine on $[\underline{v},\overline{v}]$ because $\hat{q}(\underline{u}) < \hat{q}(\overline{u})$.
    However, IC at time $0$ for type $\mu_{\overline{u}}$ implies
    \begin{align*}
        \Ex_{v \sim \mu_{\overline{u}}}\Big[U(\mu_{\overline{u}}, v) \Big] \geq \alpha({\overline{u}}) (\overline{u} - t^*) + \alpha({\underline{u}}) (\underline{u} - t^*) = v_0 - t^*,
    \end{align*}
    which contradicts the above inequality, as required.
\end{proof}

Fix any optimal deterministic mechanism $(q,t)$ under $\tau^*$. Assume $v_0 \geq c$. From \cref{lem: 1-1 must come before 0-1 common mean}, there exist $\overline{v}^*$ with its paired valuation $\underline{v}^*$ such that $\hat{q}(v) = 1\{v \geq \underline{v}^*\}$. 

First, we argue that $t(\mu_{v_0},v_0) = v_0$. Since $\underline{v}^* \leq v_0$, we have $q(\mu_{v_0},v_0) = 1$ and $\mu_{v_0}$'s net utility is $v_0-t(\mu_{v_0},v_0)$. Constraint $P_0$ then implies $t(\mu_{v_0},v_0) \leq v_0$. Suppose a contradiction that $t(\mu_{v_0},v_0) < v_0$. Raise every transfer by  constant $\epsilon > 0$. This leaves incentive compatibility unchanged, since every net utility falls by
the same $\epsilon$. By \cref{eqn: participation v_0}, $\mu_{v_0}$ attains the
lowest net utility among beliefs in $\Delta_{v_0}$, so for any $\epsilon<v_0-t(\mu_{v_0},v_0)$ every participation constraint still holds. However, this perturbation raises the seller's profit by
$\epsilon$, contradicting optimality. Hence $t(\mu_{v_0},v_0)=v_0$.

We construct a two-option mechanism $(q',t')$ by setting constants as appeared in the statement of \cref{lem: two options}:
\begin{align*}
     p_l = t(\mu_{\overline{v}^*}, \underline{v}^*), \quad   p_h = t(\mu_{\overline{v}^*}, \overline{v}^*).
\end{align*}
We first verify incentive compatibility at time 0 and ex ante participation. Write the strike $p \coloneqq p_h-p_l$. The buyer with belief $\mu$ obtains
\begin{itemize}
    \item from the outright option, $U_1(\mu) = \Ex_\mu[v] - v_0 = 0$.
    \item from the screening option, $U_2(\mu) = \Ex_\mu[(v-p)^+] - p_l$, which is increasing in mean-preserving order.
\end{itemize}
Hence, $U_2(\mu_{\overline{v}}) - U_1(\mu_{\overline{v}})$ is increasing in $\overline{v}$. If the threshold type $\mu_{\overline{v}^*}$ faces the screening option in the original mechanism, IC-0 implies $U_2(\mu_{\overline{v}^*}) - U_1(\mu_{\overline{v}^*}) \geq 0.$

Fully-served beliefs $(\overline{v} < \overline{v}^*)$ receive the good under any report, so misreporting within these beliefs is independent of resulting allocation. IC-0  therefore charges them all the same upfront $v_0$, giving $U(\mu_{\overline{v}}) = 0 = U_1(\mu_{\overline{v}})$ for every $\overline{v} \leq \overline{v}^*$. Hence, 
\begin{align*}
    U_2(\mu_{\overline{v}}) - U_1(\mu_{\overline{v}}) = U_2(\mu_{\overline{v}}) - U(\mu_{\overline{v}}) \leq 0,
\end{align*}
where the inequality is from IC-0, for every $\overline{v} \leq \overline{v}^*$. These together imply $U_2(\mu_{\overline{v}}) - U_1(\mu_{\overline{v}}) \leq 0 $ for $\overline{v} \leq \overline{v}^*$ and $\geq 0$ for $\overline{v} \geq \overline{v}^*$, which verifies incentive compatibility at time $0$. Ex ante participation holds because $U_1 \equiv 0 $.

Next, we verify this modification does not lower the profit for \emph{each} nested-pair belief. We only need to check screening beliefs because fully-served beliefs choose the same outright option before and after the modification. 

Consider any nested-pair belief $\mu_{\overline{v}}$ such that $\overline{v} > \overline{v}^*$. We will derive an upper bound of the seller's profit from this belief under the original mechanism. Suppose the buyer misreports his private belief as$\mu_{\overline{v}^*}$ at time $0$ and then  reports $\overline{v}^*$ and $\underline{v}^*$ at the second period if his true valuation is $\overline{v}$ and $\underline{v}$ at time 1, respectively. IC-1 and IC-0 imply
\begin{align*}
&\alpha(\overline{v})\underbrace{(\overline{v} - \hat{t}(\overline{v}))}_{\text{when $v = \overline{v}$}} + \alpha(\underline{v})\underbrace{( - \hat{t}(\underline{v}))}_{\text{when $v = \underline{v}$}} \geq \alpha(\overline{v})\underbrace{(\overline{v} - \hat{t}(\overline{v}^*))}_{\text{when $v = \overline{v}$}} + \alpha(\underline{v})\underbrace{( - \hat{t}(\underline{v}^*))}_{\text{when $v = \underline{v}$}},
    \end{align*}
where the left-hand and right-hand sides are the net ex ante payoffs from reporting truthfully and following the earlier double deviation, respectively. Hence, the seller's profit from belief $\mu_{\overline{v}}$ is
\begin{align*}
    \alpha({\overline{v}})\underbrace{( \hat{t}(\overline{v}) -c)}_{\text{when $v = \overline{v}$}} + \alpha({\underline{v}})\underbrace{(  \hat{t}(\underline{v}))}_{\text{when $v = \underline{v}$}} \leq \alpha({\overline{v}})(p_h-c) + \alpha({\underline{v}})p_l,
\end{align*}
where the right-hand-side is exactly the profit from belief type $\mu_{\overline{v}}$ choosing the screening option, as required. The case $v_0 <c$ follows by the same argument.

\subsection{Remaining proof of \cref{thrm: full characterization} (deterministic mechanisms)}
Fix $\overline{v}^*$, we optimize profit over $p_h$ and $p_l$ from \cref{lem: two options}. Throughout this subsection and the next we assume $v_0 \geq c$ and $F$ is weakly right-skewed. When $v_0<c$ and $F$ is weakly left-skewed, the argument follows by reflection.

\paragraph{Case 1: the outright option $(\overline{v} \leq \overline{v}^*)$.}
The buyer with such a belief always buys the good upfront with fee $v_0$, so the expected revenue from the event $\{\overline{v} \leq \overline{v}^*\}$ is $\big(F(\overline{v}^*) - F(\underline{v}^*)\big) (v_0-c),$ where the probability under $\tau^*$ that the buyer's belief is $\mu_{\overline{v}}$ with $\overline{v} \leq \overline{v}^*$. 
\paragraph{Case 2: the screening option $(\overline{v} \geq \overline{v}^*)$.} The buyer with such a belief pays $p_l$ and $p_h$ when valuations are low and high, respectively. Hence, this option yields the revenue:
\begin{align*}
    (1-F(\overline{v}^*))(p_h -c) + F(\underline{v}^*) p_l.
\end{align*}
The relationship of $p_h$ and $p_l$ can be derived from the IC-1 and the participation constraints for belief $\mu_{\overline{v}^*}$:
\begin{align*}
    -p_l \geq  \underline{v}^* - p_h \tag{IC-1: $\underline{v}^* \to \overline{v}^*$}\\
      \overline{v}^* - p_h  \geq - p_l   \tag{IC-1: $\overline{v}^* \to \underline{v}^*$}\\
    \alpha(\overline{v}^*)(\overline{v}^* - p_h) + \alpha(\underline{v}^*) (-p_l) \geq 0 \tag{$P_0$: $\mu_{\overline{v}^*}$}
\end{align*}
The first IC is when low valuation $\underline{v}^*$ does not want to report high valuation $\overline{v}^*$; the second IC is vice versa. 

Let $P = (1-F(\overline{v}^*)) + F(\underline{v}^*)$ and $\overline{\alpha}(\overline{v}^*) \coloneqq \frac{1-F(\overline{v}^*)}{P}$. We can bound the revenue as follows:
\begin{align*}
    &(1-F(\overline{v}^*))(p_h -c) + F(\underline{v}^*) p_l \\
    &= P\Big( \overline{\alpha}(\overline{v}^*)p_h + \big(1 - \overline{\alpha}(\overline{v}^*) \big)p_l \Big) - c(1-F_1(\overline{v}^*)) \\
    &= P\Big( \alpha(\overline{v}^*)p_h + \alpha(\underline{v}^*)p_l  + (\overline\alpha(\overline{v}^*) - \alpha (\overline{v}^*))(p_h - p_l)\Big) - c(1-F(\overline{v}^*)) \\
    &\leq P\Big(\alpha(\overline{v}^*)\overline{v}^* +  (\overline\alpha(\overline{v}^*) - \alpha (\overline{v}^*)) \underline{v}^* \Big)- c(1-F(\overline{v}^*)),
\end{align*}
where the inequality follows 1) $P_0$, 2) IC-1: $\underline{v}^* \to \overline{v}^*$, and 3) $\overline\alpha(\overline{v}^*) \leq \alpha(\overline{v}^*)$ from the main text. Note that $\alpha(\overline{v}^*) = \frac{v_0-\underline{v}^*}{\overline{v}^* - \underline{v}^*}$. Combining the revenue bounds gives the seller's expected profit under $\tau^*$ is bounded above by
\begin{align*}
    &\big(F(\overline{v}^*) - F(\underline{v}^*)\big)(v_0-c) + \bigg(P\Big(\alpha(\overline{v}^*)\overline{v}^* +  (\overline\alpha(\overline{v}^*) - \alpha (\overline{v}^*)) \underline{v}^* \Big)- c(1-F(\overline{v}^*))\bigg) \\
    &= \big(F(\overline{v}^*) - F(\underline{v}^*)\big)(v_0-c) + P (v_0 - \underline{v}^*) + \big(1-F(\overline{v}^*)\big) (\underline{v}^* - c) \\
    &= (v_0-c) - (\underline{v}^*-c)F(\underline{v}^*),
\end{align*}
which is achieved by the single option with the upfront fee $v_0 - \underline{v}^*$ and strike $\underline{v}^*$, as required. More intuitively, the equality holds whenever $P_0:\mu_{\overline{v}^*}$ and IC-1: $\underline{v}^* \to \overline{v}^*$ binds, implying that strike $p_h-p_l$ is exactly $\underline{v}^*$ and $p_h =v_0$, as required.

When $v_0 \leq c$ and $F$ is left-skewed, the seller wants to increase the strike as much as possible, so $p_h-p_l = \overline{v}^*$. Plugging this to $P_0:\mu_{\overline{v}^*}$ gives $p_l =0$ and $p_h = \overline{v}^*$, so the fully refundable option at price $\overline{v}^*$ is optimal, as required.

\subsection{Proof of \cref{thrm: full characterization} (stochastic mechanisms)}
We begin with a useful technical lemma:
\begin{lemma} \label{lem: variable change}
    For any bounded function $g: V \to \mathbb{R}$,
    \begin{align*}
        \Ex_{\overline{v}}[\alpha(\overline{v})g(\overline{v})] = \int_{v_0}^{\overline{V}} g(v)f(v)dv, \\
        \Ex_{\overline{v}}[\alpha(\underline{v})g(\underline{v})] = \int_{\underline{V}}^{v_0} g(v)f(v)dv
    \end{align*}
\end{lemma}
\begin{proof}[Proof of \cref{lem: variable change}]
    Consider that
    \begin{align*}
        \int_{v_0}^{\overline{V}} g(v)f(v) dv &= \Ex_{v \sim F}[g(v)1 \{v \geq v_0\}]  \\
        &= \Ex_{\overline{v}} \Big[\Ex_{v \sim \mu_{\overline{v}}} \big[g(v)1 \{v \geq v_0\}\big] \Big] \\
        &= \Ex_{\overline{v}}[\alpha(\overline{v})g(\overline{v})],
    \end{align*}
    as required. The second follows similarly.
\end{proof}
We are now ready to prove \cref{thrm: full characterization} for stochastic mechanisms.  We focus on the case that $v_0>c$ and right-skewed demand.

Step 1 shows that the double-deviation constraint, together with \cref{lem: no distortion on top} and right-skewness, reduces to a unidirectional incentive constraint of the modified utility function $R(\overline{v}) \coloneqq \frac{\widehat{U}(\overline{v})}{\alpha(\underline{v})}$, where $\widehat{U}(\overline{v})$ is the ex ante payoff of the buyer with belief $\mu_{\overline{v}}$. Step 2 applies the envelope bound of \cite{krahmer2025unidirectional}. Step 3 applies the bound and shows it is achieved by a single option.

\paragraph{Step 1: Derive the difference inequality for $R(\overline{v}) \coloneqq \frac{\widehat{U}(\overline{v})}{\alpha(\underline{v})}$} For optimality , it is without loss to assume $\widehat{U}(v_0) = 0$ because, if not, we can increase the transfer by a constant so that the ex ante utility of the lowest type $\delta_{v_0}$ remains nonnegative while the total profit increases.

From \cref{lem: no distortion on top}, we have $\hat{q}(\overline{v})=1$ for every $\overline{v} \geq v_0$. Consider the following deviation of the lowest type $\delta_{v_0}$: he reports belief $\mu_{\overline{v}}$ and then reports valuation $\overline{v}.$ 
Both IC-0 and IC-1 imply
\begin{align*}
    0 = \widehat{U}(v_0)\geq v_0 - \hat{t}(\overline{v}) \implies \hat{t}(\overline{v}) \geq v_0.
\end{align*}
Hence, 
\begin{align*}
    R(\overline{v}) &= \frac{1}{\alpha(\underline{v})}\Big(\alpha(\overline{v})(\overline{v} - \hat{t}(\overline{v})) + \alpha(\underline{v})(\underline{v}\hat{q}(\underline{v}) - \hat{t}(\underline{v}))\Big)  \\
    &= \big(\hat{t}(\overline{v}) - \hat{t}(\underline{v})\big) - \Delta(\overline{v})\underline{v} - \frac{\hat{t}(\overline{v}) - v_0}{\alpha(\underline{v})},
\end{align*}
where $\Delta(\overline{v}) \coloneqq \hat{q}(\overline{v}) - \hat{q}(\underline{v}) = 1 - \hat{q}(\underline{v})$. For any $\overline{u} \in [v_0,\overline{v}]$, double deviation implies
\begin{align*}
    &\alpha(\overline{v})(\overline{v} - \hat{t}(\overline{v})) + \alpha(\underline{v})(\underline{v}\hat{q}(\underline{v}) - \hat{t}(\underline{v})) \geq \alpha(\overline{v})(\overline{v} - \hat{t}(\overline{u})) + \alpha(\underline{v})(\underline{v}\hat{q}(\underline{u}) - \hat{t}(\underline{u})).
\end{align*}
Dividing both sides by $\alpha(\underline{v})$ yields
\begin{align*}
    R(\overline{v}) &\geq \big(\hat{t}(\overline{u}) - \hat{t}(\underline{u})\big) - \Delta(\overline{u})\underline{v} - \frac{\hat{t}(\overline{u}) - v_0}{\alpha(\underline{v})} \\
    &= R(\overline{u})  +\Delta(\overline{u})(\underline{u} - \underline{v}) + \big(\hat{t}(\overline{u}) - v_0 \big)\bigg(\frac{1}{\alpha(\underline{u})} - \frac{1}{\alpha(\underline{v})} \bigg).
\end{align*}
Since $\hat{t}(\overline{u}) \geq v_0$ and $\alpha(\underline{u}) \leq \alpha(\underline{v})$ from the right-skewness, the above inequality implies the following difference inequality of $R$:
\begin{align} \label{eqn: diff equation for R}
    R(\overline{v})  &\geq R(\overline{u})  +\Delta(\overline{u})(\underline{u} - \underline{v}) \quad \forall \overline{u} \leq \overline{v}.
\end{align}
\paragraph{Step 2: Bound $R(\overline{v})$ using the running supremum of $\Delta$.} Define
\begin{align*}
    \Delta^\uparrow(\overline{v}) \coloneqq \sup_{\overline{u} \in [v_0,\overline{v}]} \Delta(\overline{u}).
\end{align*}
Then, the lower bound of $R(\overline{v})$ is obtained from the following lemma
\begin{lemma} \label{lem: lower bound of R}
For every $\overline{v} \geq v_0$, we have
\begin{align*}
    R(\overline{v}) \geq \int_{\underline{v}}^{v_0}\Delta^\uparrow(\overline{u}) d\underline{u}.
\end{align*}
\end{lemma}
\begin{proof} [Proof of \cref{lem: lower bound of R}]
Let $S(-\overline{v}) = R(\overline{v})$. Define $\kappa(\Delta,-\overline{v}) \coloneqq \Delta \underline{v}$. Hence, \cref{eqn: diff equation for R} is equivalent to
\begin{align*}
    S(-\overline{v})  - S(-\overline{u}) \geq \kappa(\Delta(\overline{u}), -\overline{u} ) - \kappa(\Delta(\overline{u}), -\overline{v}) \quad \forall -\overline{u} \geq -\overline{v}.
\end{align*}
Proposition 1 of \cite{krahmer2025unidirectional} implies 
\begin{align*}
    R(\overline{v}) = S(-\overline{v}) &\geq S(-v_0) + \int_{-\overline{v}}^{-v_0} \frac{\partial \kappa}{\partial (-\overline{v})}\big(\Delta^\uparrow(\overline{u}), \overline{u} \big)d(-\overline{u})\\
    &\geq R(v_0)-\int_{v_0}^{\overline{v}} \frac{d\underline{u}}{d \overline{u}} \cdot\Delta^\uparrow(\overline{u}) d\overline{u}  \\
    &\geq \int_{\underline{v}}^{v_0} \Delta^{\uparrow}(\overline{u}) d\underline{u} \tag{$R(v_0) \geq 0$}
\end{align*}
as required, where $R(v_0) = 0$ by the normalization $\widehat{U}(v_0) = 0$.
\end{proof}

\paragraph{Step 3: Bound the seller's expected profit.}
First, the seller's expected profit from the buyer with private belief $\mu_{\overline{v}}$ is total surplus minus rent:
\begin{align*}
    \pi(\overline{v}) &= \alpha(\overline{v})(\overline{v}-c) + \alpha(\underline{v})\hat{q}(\underline{v})(\underline{v}-c) - \widehat{U}(\overline{v}) \\
    &= (v_0-c) + \alpha(\underline{v})\Big[ (c-\underline{v})\Delta(\overline{v}) - R(\overline{v}) \Big] \\
    &\leq (v_0-c) + \alpha(\underline{v})\bigg[ (c-\underline{v})\Delta(\overline{v}) - \int_{\underline{v}}^{v_0}\Delta^\uparrow(\overline{u})d\underline{u}  \bigg] \tag{\cref{lem: lower bound of R}}.
\end{align*}
This implies the seller's expected profit under $\tau^*$ is bounded above by
\begin{align*}
    \Ex_{\overline{v}}[\pi(\overline{v})]& \leq \Ex_{\overline{v}}\Bigg[ (v_0-c) + \alpha(\underline{v})\bigg[ (c-\underline{v})\Delta(\overline{v}) - \int_{\underline{v}}^{v_0}\Delta^\uparrow(\overline{u})d\underline{u}  \bigg]\Bigg] \\
    &= (v_0-c) + \int_{\underline{V}}^{v_0}\bigg[ (c-\underline{v})\Delta(\overline{v}) - \int_{\underline{v}}^{v_0}\Delta^\uparrow(\overline{u})d\underline{u}  \bigg] f(\underline{v}) d\underline{v} \tag{\cref{lem: variable change}} \\
    &= (v_0-c) + \int_{\underline{V}}^{v_0}\Big[ (c-\underline{v})\Delta(\overline{v})f(\underline{v}) - \Delta^\uparrow(\overline{v}) F(\underline{v})  \Big]  d\underline{v} \tag{Fubini} \\
    &\leq  (v_0-c) + \int_{\underline{V}}^{c}\Big[ (c-\underline{v})f(\underline{v}) - F(\underline{v})\Big] \Delta^\uparrow(\overline{v})    d\underline{v},
\end{align*}
where the last inequality follows from 1) when $\underline{v} > c$, the integrand of the third line is non-positive, and 2) when $\underline{v}<c$, we use the fact that $ \Delta^\uparrow (\overline{v}) \geq \Delta(\overline{v})$ by its definition. Since $\Delta^\uparrow(\overline{v}) \coloneqq \sup_{\overline{u} \in [v_0,\overline{v}]} \Delta(\overline{u})$, $\Delta^\uparrow$ is increasing and takes value in $[0,1].$ Hence,
\begin{align*}
    \Ex_{\overline{v}}[\pi(\overline{v})]& \leq \sup_{\text{increasing $\Delta^\uparrow: [v_0, \overline{V}] \to [0,1]$}} \bigg\{(v_0-c) + \int_{\underline{V}}^{c}\Big[ (c-\underline{v})f(\underline{v}) - F(\underline{v})\Big] \Delta^\uparrow(\overline{v})    d\underline{v}\bigg\}.
\end{align*}
Since the objective function is linear in $\Delta^\uparrow$, the maximum is attained at some threshold function $\Delta^*(\overline{v}) \coloneqq 1\{\overline{v} \geq \overline{v}^*\}$ for some $\overline{v}^* \geq v_0$. Therefore,
\begin{align*}
    \Ex_{\overline{v}}[\pi(\overline{v})]& \leq (v_0-c) + \int_{\underline{V}}^{\underline{v}^*}\Big[ (c-\underline{v})f(\underline{v}) - F(\underline{v})\Big]     d\underline{v} \\
    &= (v_0 -c) + (c -\underline{v}^*)F(\underline{v}^*),
\end{align*}
which is attained by the single partially refundable option with strike $\underline{v}^* \leq c$, as required. This concludes the full proof of \cref{thrm: full characterization}.

\section{Omitted Proofs from Uniqueness Results} \label{app: uniqueness proof}
This appendix collects formal proofs from \cref{sec: uniqueness}. We prove the results for $v_0>c$ with $F$ right-skewed. The case $v_0<c$ with $F$ left-skewed follows by the same argument.

Throughout this appendix, we take transfers nonnegative, $t \geq 0$, without loss. If $t(\mu,v) <0$ for some $(\mu,v)$, every type can secure strictly positive payoff by reporting $(\mu,v)$, so all participation constraints are \emph{uniformly} slack. A uniform increase of all transfers by a small $\epsilon$ then strictly raises revenue while preserving incentive compatibility and participation.
\subsection{Proof of cost genericity}

\begin{lemma}\label{lem: generic}
All but countably many costs $c \in \mathbb{R}$ are generic.
\end{lemma}

\begin{proof}[Proof of \cref{lem: generic}]
    For every $p \in V$ and $c \in \mathbb{R}$, define
    \[
\phi(p,c) \coloneqq (v_0-p)^+ + (1-F(p))(p-c), \qquad
W(c) \coloneqq \max_{p\in V} \phi(p,c),
\]
and let $P^*(c) \subseteq V$ be the set of maximizers. Since $V$ is compact and $\phi(\cdot,c)$ is continuous, $P^*(c)$ is nonempty. Note that $W$ is convex because $\phi(p,\cdot)$ is affine in $c$ for each $p$. This implies $W$ is differentiable except at countably many points.

For every $c$ at which $W$ is differentiable, the envelope theorem \citep{milgrom2002envelope} implies every $p^* \in P^*(c)$ satisfies $W'(c) = \frac{\partial\phi}{\partial c}(p^*,c) = -(1-F(p^*))$. Since $F$ is strictly increasing, the solution must be unique. Hence, $P^*(c)$ is a singleton whenever $W$ is differentiable at $c$, which happens everywhere except at countably many points.
\end{proof}

\subsection{Topological space of options}

We construct a topological space of options and then show that it is without loss to let seller offer a compact set of contracts.

Each contract $(q_i,t_i)$ is captured by its ex post utility $u_i(v) = vq_i(v)-t_i(v)$, and the buyer's choice depends only on $u$, since belief $\mu$ ranks contracts by $\Ex_{ v \sim \mu}[u(v)].$ We thus work in the space of utility functions, not the raw $(q,t)$. By IC-1, $u_i$ is induced by some contract $(q_i,t_i)$ if and only if $u_i$ is convex, non-decreasing, and 1-Lipschitz. The contract is recovered from its utility by $q_i = u'_i$ and $t_i(v) =v u'_i(v)-u_i(v)$, so the correspondence $(q_i,t_i) \leftrightarrow u_i$ is a bijection. We henceforth identify each contract with its utility and use $(q_i,t_i)$ and $u_i$ interchangeably.

Moreover, there exists a uniform bound $M$ for $u$: $|u(v)| \leq M$ for every $v \in V.$ To see this, if belief $\mu$ chooses contract $i$, then the constraint $P_0$ implies
\begin{align*}
    0 \leq \Ex_{v \sim \mu}[u_i(v)] \leq u_i(\overline{V}),
\end{align*}
since $u_i$ is increasing. Since $t_i \geq 0$, $u_i(\overline{V}) \leq \overline{V}$, so $u_i(\overline{V}) \in [0,\overline{V}]$, and 1-Lipschitz then yields $|u_i(v)| \leq \overline{V} + (\overline{V} - \underline{V}) \eqqcolon M$ for every $v \in V$.

Hence, the space of utility functions is
\begin{align*}
    \mathcal{U} = \Big\{u:V \to \mathbb{R}\text{ convex, nondecreasing, 1-Lipschitz, and } \|u\|_{\infty} \leq M  \Big\}.
\end{align*}
The topology on $\mathcal{U}$ is uniform convergence, induced by the sup norm on the space of continuous functions. Since $\mathcal{U}$ is uniformly bounded and equicontinuous by $1$-Lipschitz, $\mathcal{U}$ is compact by the Arzela-Ascoli theorem.


We argue that it is without loss to consider compact sets of contracts. 

\begin{lemma} \label{lem: compactness of contracts}
    Suppose a direct mechanism $(q,t)$ induces the set of contracts $\mathcal{M}$. Then,
    \begin{align*}
        (q(\mu, \cdot),t(\mu,\cdot)) \in \text{arg max}_{u \in \overline{\mathcal{M}}} \Ex_{v \sim \mu}[u(v)]
    \end{align*}
    for every $\mu \in \Delta_{v_0}$.
\end{lemma}
\begin{proof}
    Suppose belief $\mu \in \Delta_{v_0}$ chooses a contract $u^* \in \mathcal{M}$. The IC-0 implies
    \begin{align*}
        \Ex_{v \sim \mu}[u^*(v) ] \geq \Ex_{v \sim \mu}[u(v) ],
    \end{align*}
    for every $u \in \mathcal{M}$. The inequality also holds for every $u \in \overline{\mathcal{M}}$ because the expectation operator is continuous, as required.
\end{proof}

Since $\overline{\mathcal{M}}$ is a closed subset of the compact space $\mathcal{U},$ it is compact. By \cref{lem: compactness of contracts}, replacing the menu $\mathcal{M}$ with its closure $\overline{\mathcal{M}}$ leaves every belief's chosen contract optimal, so the mechanism's outcome is unchanged. It is therefore without loss to take the menu compact.

\subsection {Proof of \cref{lem: unique on support} }
\begin{proof}[Proof of \cref{lem: unique on support}]
First, we show that the embedded allocation $\hat{q}$ is unique by tracing inequality chains from the proof of \cref{thrm: full characterization}.

In \cref{lem: no distortion on top}, every optimal mechanism must satisfy $\hat{q}(\overline{v}) = q(\mu_{\overline{v}}, \overline{v}) = 1$ almost everywhere. Next, we will show that the optimal allocation is unique for low valuations. From Step 3 of the proof of \cref{thrm: full characterization} and genericity ofthe cost, any optimal mechanism requires
\begin{itemize}
    \item When $\underline{v}>c$, $\Delta(\overline{v}) = \Delta^\uparrow(\overline{v}) = 0$ almost everywhere.
    \item When $\underline{v} < c$, $\Delta(\overline{v}) = \Delta^\uparrow(\overline{v}) = \Delta^*(\overline{v}) = 1\{\overline{v} \geq \overline{v}^*\}$ almost everywhere.
\end{itemize}
Note that $\underline{v}^* < c$ because the optimal strike for a partially refundable option must be less than the cost. Hence, $\Delta(\overline{v}) = 1\{\overline{v} \geq \overline{v}^*\}$ almost everywhere. Together with $\hat{q}(\overline{v}) = 1$, we obtain $\hat{q}(v) = 1\{v \geq \underline{v}^*\}$ almost everywhere, as required.

Next, we show that $(q_{SO},t_{SO}) \in \mathcal{M}^*$ for any robustly optimal menu $\mathcal{M}^*$. Suppose $q_{SO}(v) = 1\{v \geq \underline{v}^*\}$.\footnote{In the main text the single-option's strike is denoted $p^*$. Throughout this proof we instead write it $\underline{v}^*$, so that $\underline{v}^* = p^*.$ This keeps it consistent with the pairing notation as $\underline{v}^*$ is low atom paired with $\overline{v}^*$.} Observe that $\widehat{U}(\overline{v}^*) = \widehat{U}(v_0) = 0$ because the threshold type $\mu_{\overline{v}^*}$ gets zero utility.\footnote{Note that $\widehat{U}(\overline{v}) = \max_{u \in \mathcal{M}} \Ex_{v \sim \mu_{\overline{v}}}[u(v)]$ is continuous in $\overline{v}$ because every option is 1-Lipschitz.}

 For small $\epsilon >0$, define $\overline{c}^\epsilon$ and $\overline{v}^\epsilon$ as valuations paired with $\underline{c}^\epsilon := v_0-\epsilon$ and $\underline{v}^\epsilon := \underline{v}^* - \epsilon$. Define the following private belief:
\begin{align*}
    \widetilde{\mu}^\epsilon := (1-\epsilon)\cdot F_{[\underline{c}^\epsilon, \overline{c}^\epsilon]} + \epsilon \cdot F_{[\underline{v}^\epsilon, \underline{v}^*] \cup[ \overline{v}^*, \overline{v}^{\epsilon}]},
\end{align*}
where a truncated distribution $F_S$ is defined in the proof of \cref{prop: small cost}.  Suppose that $(q_\epsilon,t_\epsilon)$ is a static contract chosen by belief $\widetilde{\mu}^\epsilon$, inducing the utility function $u_\epsilon.$ Our goal is to show that there exist constants $\beta_\epsilon,\gamma_\epsilon $ such that
\begin{align*}
    |u^\epsilon(v) - u_{SO}(v)| \leq \beta_\epsilon v + \gamma_\epsilon, \quad \lim_{\epsilon \to 0} \beta_\epsilon = \lim_{\epsilon \to 0} \gamma_\epsilon = 0 
\end{align*}
for every $v \in V$, i.e., $u^\epsilon$ is arbitrarily close to $u_{SO}$.

Since $\widetilde{\mu}^\epsilon$ has a bounded density with respect to $F$, there exists small $\lambda_\epsilon>0$ such that $F_2 \coloneqq F - \lambda_\epsilon\widetilde{\mu}^\epsilon$ is a non-negative measure and $\mu_2 \coloneqq F_2/(1-\lambda_\epsilon) \in \Delta_{v_0}$. 
Then, define an information structure
\begin{align*}
    \tau^\epsilon \coloneqq \lambda_\epsilon \delta_{\widetilde{\mu}^\epsilon} + (1-\lambda_\epsilon) \tau^{np}(\mu_2),
\end{align*}
i.e., under $\tau^\epsilon$ the buyer's belief is $\widetilde{\mu}^\epsilon$ with probability $\lambda_\epsilon$ and, with probability $1-\lambda_{\epsilon}$, is drawn from the nested-pair information structure of the remaining distribution. The main property of $\widetilde{\mu}^\epsilon$ is it is \emph{closed under pairing}: it contains every valuation together with its paired valuation under $F$'s nested-pair coupling. So the nested-pair coupling of $F$ splits into one coupling on $\widetilde{\mu}^\epsilon$ and one on the residual $\mu_2$:
\begin{align*}
    \tau^* = \lambda_\epsilon \tau^{np}(\widetilde{\mu}^\epsilon) + (1-\lambda_\epsilon) \tau^{np}(\mu_2),
\end{align*}
Hence, the only difference between $\tau^\epsilon$ and $\tau^*$ is $\tau^\epsilon$ aggregates nested-pair beliefs within $\widetilde{\mu}^\epsilon.$ 

From the proof of optimality (\cref{thrm: optimal symmetric,thrm: full characterization}), $(\mathcal{M}^*,\tau^*)$ must be a saddle point of the seller's minmax problem. Hence, the profit from the menu $\mathcal{M}^*$ under $\tau^*$ must be weakly less than that under $\tau^\epsilon$. Therefore, the profit under $\tau^{np}(\widetilde{\mu}^\epsilon)$ must be weakly less than that under its aggregate $\delta_{\widetilde{\mu}^\epsilon}.$


The profit from $\tau^{np}(\widetilde{\mu}^\epsilon)$ is calculated from the single option with strike $\underline{v}^*$:
\begin{align*}
    (v_0 -c) +  \epsilon \cdot \underline{\alpha}_\epsilon (c - \underline{v}^*),
\end{align*}
where $\underline{\alpha}_{\epsilon} = \Ex[\alpha(v) | v \in [\underline{v}^\epsilon, \underline{v}^*] ].$ Hence, the profit from belief  $\widetilde{\mu}^\epsilon$ must be at least $(v_0 -c) +  \epsilon \cdot \underline{\alpha}_\epsilon (c - \underline{v}^*)$ as well. Note that the social surplus for $\widetilde{\mu}^\epsilon$ under the contract $(q_\epsilon,t_\epsilon)$ must be greater than the corresponding revenue. Hence, the social surplus must be greater than the revenue from $\tau^{np}(\widetilde{\mu}^\epsilon)$:
\begin{align*}
&\Ex_{v \sim \widetilde{\mu}^\epsilon}[(v-c)q_\epsilon(v)] \geq (v_0 -c) +  \epsilon \cdot \underline{\alpha}_\epsilon (c - \underline{v}^*) .
\end{align*}
This implies
\begin{align}
0 &\geq \Ex_{v \sim \widetilde{\mu}^\epsilon}[(v-c)(1-q_\epsilon(v))] +  \epsilon \cdot \underline{\alpha}_{\epsilon}(c - \underline{v}^*) \nonumber\\
&=  \epsilon \Big(\Ex_{\underline{v}}\Big[\alpha(\underline{v})(\underline{v}-c) (1-q_{\epsilon}(\underline{v})) \Big| \underline{v} \in [\underline{v}^\epsilon , \underline{v}^*]\Big] +   \underline{\alpha}_{\epsilon}(c - \underline{v}^*)\Big)  \nonumber\\
& \quad \quad +  \Ex_{v \sim \widetilde{\mu}^\epsilon}\Big[(v-c)(1-q_\epsilon(v))1\{v \geq c\}\Big] \label{eqn: uniqueness approximation}
\end{align}
The next step is to show that $q_\epsilon(\underline{v}^\epsilon)$ is close to the 0. Since the second term of \cref{eqn: uniqueness approximation} is always nonnegative, we have
\begin{align*}
     \underline{\alpha}_{\epsilon}(c - \underline{v}^* )  &\leq \Ex\Big[{\alpha}(\underline{v})(c - \underline{v}) (1-q_{\epsilon}(\underline{v})) \Big| \underline{v} \in [\underline{v}^\epsilon , \underline{v}^*]\Big]  \\
     &\leq (c - \underline{v}^\epsilon) \Ex\Big[{\alpha}(\underline{v}) (1-q_{\epsilon}(\underline{v})) \Big| \underline{v} \in [\underline{v}^\epsilon , \underline{v}^*]\Big] \\
     &\leq (c - \underline{v}^\epsilon) \underline{\alpha}_\epsilon  \big(1 - q_\epsilon(\underline{v}^\epsilon) \big),
\end{align*}
where the last inequality is implied by that $q_\epsilon$ are increasing. Therefore,
\begin{align*}
q_\epsilon(\underline{v}^\epsilon) \leq \frac{\epsilon}{c - \underline{v}^\epsilon} \leq \frac{\epsilon}{c-\underline{v}^*}=: \underline{\epsilon}. 
\end{align*}
Next, we will show that the average of $q_\epsilon(v)$ in $[\underline{c}^\epsilon,\overline{c}^\epsilon]$ is close to 1. Consider \cref{eqn: uniqueness approximation} again. We bound the first term using $\underline{v} \geq \underline{v}^\epsilon$ and obtain
\begin{align*}
    0 &\geq  \epsilon \Big((\underline{v}^\epsilon-c)\Ex\Big[\underline{\alpha}(\underline{v}) (1-q_{\epsilon}(\underline{v})) \Big| \underline{v} \in [\underline{v}^\epsilon , \underline{v}^*]\Big] +   \underline{\alpha}_{\epsilon}(c - \underline{v}^*)\Big)  \nonumber\\
& \quad \quad +  \Ex_{v \sim \widetilde{\mu}^\epsilon}\Big[(v-c)(1-q_\epsilon(v))1\{v \geq c\}\Big] \\
&\geq \epsilon \Big(\alpha_\epsilon(\underline{v}^\epsilon-c) +   \underline{\alpha}_{\epsilon}(c - \underline{v}^*)\Big)  +   \Ex_{v \sim \widetilde{\mu}^\epsilon}\Big[(v-c)(1-q_\epsilon(v)) 1 \{v \in [\underline{c}^\epsilon, \overline{c}^\epsilon]\}\Big] \tag{$q_\epsilon \leq 1$} \\
&= -\epsilon^2\underline{\alpha}_{\epsilon} + (1-\epsilon) \Ex\Big[ (v-c)(1-q_{\epsilon}(v)) \Big| v \in [\underline{c}^\epsilon, \overline{c}^\epsilon]  \Big] \\
&\geq -\epsilon^2\underline{\alpha}_{\epsilon} + (1-\epsilon) \Ex\Big[(1-q_{\epsilon}(v)) \Big| v \in [\underline{c}^\epsilon, \overline{c}^\epsilon]  \Big] \cdot \frac{v_0-c}{2},
\end{align*}
for sufficiently small $\epsilon < \frac{v_0-c}{2}.$
Therefore,
\begin{align*}
    \Ex\Big[ 1-q_\epsilon(v) \Big| v \in [\underline{c}^\epsilon, \overline{c}^\epsilon] \Big] \leq \frac{2\epsilon^2 \underline{\alpha}_\epsilon}{(1-\epsilon)(v_0-c)}. 
\end{align*}
Consider that
\begin{align*}
     \Ex\Big[ 1-q_\epsilon(v) \Big| v \in [\underline{c}^\epsilon, \overline{c}^\epsilon] \Big] \geq \int_{\underline{c}^\epsilon}^{\overline{c}^\epsilon} \big( 1-q_\epsilon(v)\big) f(v) dv \geq \underline{f}\int_{\underline{c}^\epsilon}^{\overline{c}^\epsilon} \big( 1-q_\epsilon(v)\big) dv,
\end{align*}
where $\underline{f} := \inf_{v \in [\underline{c}^{\epsilon_0},\overline{c}^{\epsilon_0}]} f(v) > 0 $ for a fixed small $\epsilon_0 > 0$ and every $\epsilon < \epsilon_0$ ()so that $[\underline{c}^{\epsilon},\overline{c}^{\epsilon}] \subset [\underline{c}^{\epsilon_0},\overline{c}^{\epsilon_0}]$. Hence,
\begin{align}
    \int_{\underline{c}^\epsilon}^{\overline{c}^\epsilon} \big( 1-q_\epsilon(v)\big) dv \leq \frac{1}{\underline{f}} \cdot\frac{2\epsilon^2 \underline{\alpha}_\epsilon}{(1-\epsilon)(v_0-c)} =: \epsilon^*. \label{eqn: upper bdd allocation error}
\end{align}
We now use the bounds of $q_\epsilon$ to show $u_\epsilon(v_0)$ is close to zero. 
Under the optimal solution, type $\delta_{v_0}$ obtains zero utility, so
\begin{align*}
    u_\epsilon(v_0) = v_0q_\epsilon(v_0) - t_\epsilon(v_0) \leq 0,
\end{align*}
i.e., it is not profitable to choose contract $(q_\epsilon,t_\epsilon)$. The ex ante participation constraint for type $\widetilde{\mu}^\epsilon$ implies
\begin{align*}
    0 &\leq \Ex_{v \sim \widetilde{\mu}^\epsilon}\Big[u_\epsilon(v) \Big ] \\
    &=(1-\epsilon) \Ex\Big[  u_\epsilon(v) \Big | v \in [\underline{c}^\epsilon , \overline{c}^\epsilon]\Big] + \epsilon \Ex\Big[ u_\epsilon(v) \Big| v \in [\underline{v}^\epsilon , \underline{v}^*] \cup [\overline{v}^* , \overline{v}^\epsilon] \Big] \\
    &\leq (1-\epsilon)\Ex\Big[  u_\epsilon(v) \Big | v \in [\underline{c}^\epsilon , \overline{c}^\epsilon]\Big] + \epsilon  \overline{v}^\epsilon \tag{$t_\epsilon \geq 0$}
\end{align*}
For every $v \in [\underline{c}^\epsilon, \overline{c}^\epsilon]$, we have
\begin{align*}
    u_\epsilon(v) &= u_\epsilon(v_0) + \int_{v_0}^v q_\epsilon(u) du \\
    &= u_\epsilon(v_0) + (v-v_0) - \int_{v_0}^v(1-q_\epsilon(u)) du \\
    &\leq u_\epsilon(v_0) + (v-v_0)+ \bigg|\int_{\underline{c}^\epsilon}^{\overline{c}^\epsilon}(1-q_\epsilon(u)) du  \bigg| \\
    &\leq u_\epsilon(v_0) + (v-v_0)+ \epsilon^*
\end{align*}
By the definition of pairing, $\Ex[v | v \in \big[\underline{c}^\epsilon, \overline{c}^\epsilon]\big] = v_0$. With \cref{eqn: upper bdd allocation error}, we have
\begin{align*}
    0 \leq (1-\epsilon)(u_\epsilon(v_0) + \epsilon^*) + \epsilon \overline{v}^\epsilon \implies u_\epsilon(v_0) \geq -\frac{\epsilon}{1-\epsilon}\overline{v}^\epsilon - \epsilon^* =: -\epsilon_{v_0}. 
\end{align*}
Therefore, $|u_\epsilon(v_0)| \leq \epsilon_{v_0},$ as required. 
Finally, we are ready to bound $|u_\epsilon(v) - u_{SO}(v)|$ for every $v$.

\paragraph{Case 1: $v \in [v_0 , \overline{c}^\epsilon]$.} Note that $u_{SO}(v) = v-v_0$ for every $v \geq v_0$. Consider that
\begin{align*}
    u_\epsilon(v) &= u_\epsilon(v_0) + \int_{v_0}^v q_\epsilon(u) du \leq v-v_0. 
\end{align*}
Moreover, for every $v \in [v_0, \overline{c}^\epsilon]$, we have
\begin{align*}
    u_\epsilon(v) &= u_\epsilon(v_0) + \int_{v_0}^v q_\epsilon(u) du \\
    & \geq -\epsilon_{v_0} + (v-v_0) -  \bigg|\int_{\underline{c}^\epsilon}^{\overline{c}^\epsilon}(1-q_\epsilon(u)) du  \bigg| \\
    &\geq (v-v_0) - (\epsilon_{v_0} + \epsilon^*),
\end{align*}
implying
\begin{align*}
    |u_\epsilon(v) - u_{SO}(v)| \leq \epsilon_{v_0} + \epsilon^*,
\end{align*}
as required.

\paragraph{Case 2: $v > \overline{c}^\epsilon$.} From \cref{eqn: upper bdd allocation error}, we have
\begin{align*}
    \epsilon^* \geq \big(1-q_\epsilon(\overline{c}^\epsilon)\big) (\overline{c}^\epsilon - \underline{c}^\epsilon).
\end{align*}
By monotonicity of $q_\epsilon$, for every $v \geq \overline{c}^\epsilon$ we have $q_\epsilon(v) \geq 1- \beta_\epsilon$, where $\beta_\epsilon := \frac{\epsilon^*}{\overline{c}^\epsilon - \underline{c}^\epsilon}$. This implies
\begin{align*}
    u_\epsilon(v) &= u_\epsilon(\overline{c}^\epsilon) + \int_{\overline{c}^\epsilon}^v q_\epsilon(u) du \\
    &\geq \Big((\overline{c}^\epsilon-v_0) - (\epsilon_{v_0} + \epsilon^*)\Big) + (v-\overline{c}^\epsilon)(1-\beta_\epsilon) \\
    &= (v-v_0) - (\gamma^1_\epsilon + \beta_\epsilon v),
\end{align*}
where $\gamma^1_\epsilon := \epsilon_{v_0} + \epsilon^* - \beta_\epsilon \overline{c}^\epsilon$. Since $u_\epsilon(v) \leq u_\epsilon(v_0) + (v-v_0) = v-v_0 = u_{SO}(v)$, we have
\begin{align*}
    |u_\epsilon(v) - u_{SO}(v)| \leq \gamma^1_\epsilon + \beta_\epsilon v,
\end{align*}
as required.

\paragraph{Case 3: $v \in [\underline{v}^*,v_0]$.}
From the observation above that $\widehat{U}(\overline{v}^*) = 0$, we have
\begin{align*}
    0 &\geq \Ex_{v \sim \mu_{\overline{v}^*}}[u_\epsilon(v)] \\
    &= \alpha(\overline{v}^*) u_\epsilon(\overline{v}^*) + \alpha(\underline{v}^*) u_\epsilon(\underline{v}^*) \\
    &\geq \alpha(\overline{v}^*) \big((\overline{v}^*-v_0) - (\gamma_\epsilon^1 + \beta_\epsilon \overline{v}^*) \big)+ \alpha(\underline{v}^*) u_\epsilon(\underline{v}^*).
\end{align*}
Hence,
\begin{align*}
    u_\epsilon(\underline{v}^*) \leq \underline{v}^* - v_0   + \frac{\alpha(\overline{v}^*) (\gamma^1_\epsilon + \beta_\epsilon \overline{v}^*)}{\alpha(\underline{v}^*)}.
\end{align*}
For every $v \in [\underline{v}^*,v_0], $ we have
\begin{align*}
    u_\epsilon(v) &= u_\epsilon(v_0) - \int_{v}^{v_0} q_\epsilon(u) du \geq (v-v_0)-\epsilon_{v_0}.
\end{align*}
On the other hand,
\begin{align*}
    u_\epsilon(v) &\leq u_\epsilon(\underline{v}^*) + (v-\underline{v}^*) \leq (v-v_0) + \frac{\alpha(\overline{v}^*) (\gamma^1_\epsilon + \beta_\epsilon \overline{v}^*)}{\alpha(\underline{v}^*)}.
\end{align*}
Hence, for every $v \in [\underline{v}^*,v_0], $ we have
\begin{align*}
    \Big|u_\epsilon(v) - u_{SO}(v)\Big| \leq \max\Big\{\epsilon_{v_0}, \frac{\alpha(\overline{v}^*) (\gamma^1_\epsilon + \beta_\epsilon \overline{v}^*)}{\alpha(\underline{v}^*)} \Big\} =: \epsilon^*_1,
\end{align*}
as required.
\paragraph{Case 4: $v \in [\underline{v}^\epsilon, \underline{v}^*]$.} This case is direct from the previous case:
\begin{align*}
    &\Big|u_\epsilon(v) - u_{SO}(v)\Big| \\
    &\leq\Big|u_\epsilon(v) - u_\epsilon(\underline{v}^*)\Big| + \Big|u_\epsilon(\underline{v}^*) - u_{SO}(\underline{v}^*)\Big| +  \Big|u_{SO}(v) - u_{SO}(\underline{v}^*)\Big| \\
    &\leq 2\epsilon + \epsilon^*_1 =: \epsilon^*_2, \tag{$U_\epsilon$ and $U^*$ are 1-Lipschitz continuous}
\end{align*}
as required.

\paragraph{Case 5: $v < \underline{v}^\epsilon$.} Under this case, $u_{SO}(v) = \underline{v}^* - v_0$.  Consider that
\begin{align*}
    u_\epsilon(v) &= u_\epsilon(\underline{v}^\epsilon) - \int_{v}^{\underline{v}^\epsilon} q_\epsilon(u) du \\
    &\ge u_\epsilon(\underline{v}^\epsilon) - (\underline{v}^\epsilon - v)q_\epsilon(\underline{v}^\epsilon)\tag{$q_\epsilon$ is increasing} \\
    &\geq (\underline{v}^* - v_0) - \underline{v}^\epsilon  \underline{\epsilon} - \epsilon^*_2.
\end{align*}
Similarly,
\begin{align*}
    u_\epsilon(v) &= u_\epsilon(\underline{v}^\epsilon) - \int_{v}^{\underline{v}^\epsilon} q_\epsilon(u) du \leq (\underline{v}^* - v_0)  -+\epsilon^*_2.
\end{align*}
These together imply
\begin{align*}
    \Big|u_\epsilon(v) - u_{SO}(v)\Big| \leq \underline{v}^\epsilon  \underline{\epsilon} + \epsilon^*_2 =: \epsilon^*_3 ,
\end{align*}
as required. \\~\\
From all five cases, we conclude that, for every $v \in V$,
\begin{align*}
    \Big|u_\epsilon(v) - u_{SO}(v)\Big| \leq  \gamma_\epsilon + \beta_\epsilon v,
\end{align*}
where
\begin{align*}
    \gamma_\epsilon = \max\Big\{ \epsilon_{v_0}+\epsilon^*, \gamma^1_\epsilon, \epsilon^*_1,\epsilon^*_2, \epsilon^*_3 \Big\}.
\end{align*}
It is easy to verify that $\lim_{\epsilon \to 0} \gamma_\epsilon = \lim_{\epsilon \to 0} \beta_\epsilon = 0$ from their construction.

\paragraph{Conclusion.} We are ready to conclude. Consider that
\begin{align*}
    \lim_{\epsilon \to 0 } \sup_{v \in V}\big|u_\epsilon(v) - u_{SO}(v)\big| \leq \lim_{\epsilon \to 0 } \sup_{v \in V} \big|\gamma_\epsilon + \beta_\epsilon v \big| = 0
\end{align*}
since $V$ is bounded. Hence, $u_\epsilon \to u_{SO}$ uniformly. By the compactness of $\mathcal{M}^*$, we must have $u_{SO} \in \mathcal{M}^*$, as required.
\end{proof}

\subsection{Proof of \cref{lem: testing belief}}
\begin{proof} [Proof of \cref{lem: testing belief}]
    The converse is clear by the definition of dominance. We will show the forward direction. 
    Suppose that a buyer with belief $\widehat{\mu}_{p^*, \overline{V}}$ weakly prefers $(q_{SO},t_{SO})$ to $(q_i,t_i).$ This implies, 
    \begin{align} \label{eqn: initial testing belief}
        \alpha u_{SO}(p^*) + (1-\alpha)u_{SO}(\overline{V}) \geq \alpha u_i(p^*) + (1-\alpha) u_i(\overline{V}),
    \end{align}
    where $\alpha$ solves $\alpha p^* + (1-\alpha)\overline{V}= v_0$. Hence, either $u_{SO}(p^*) \geq u_{i}(p^*)$ or $u_{SO}(\overline{V}) \geq u_i(\overline{V}) $.

    Suppose that $u_{SO}(p^*) \geq u_{i}(p^*)$. Since $u_{i}$ is $1$-Lipschitz continuous and increasing, we must have, for every $v_+,v_-$ such that $v_+ > p^* > v_-$,
    \begin{align*}
        u_i(v_+) &\leq u_i(p^*) + (v_+-p^*)  \leq u_{SO}(p^*) + (v_+-p^*) = u_{SO}(v_+) \\
        u_i(v_-) &\leq u_i(p^*) \leq u_{SO}(p^*)  = u_{SO}(v_-).
    \end{align*}
    This implies $u_i \leq u_{SO}$, so $u_i$ is dominated, as required.

    Now suppose that $u_{SO}(\overline{V}) \geq u_i(\overline{V}) $. We will show step-by-step:
    
    \paragraph{Step 1: a buyer with belief $\widehat{\mu}_{v,\overline{V}}$ weakly prefers  $(q_{SO},t_{SO})$ to $(q_i,t_i)$ for every $v<p^*$.} Let $\alpha_v$ be the weight on $v$ on $\widehat{\mu}_{v,\overline{V}}$: it solves $\alpha_v v + (1-\alpha_v)\overline{V}= v_0$. Since $v<p^*$, we have $\alpha_v < \alpha$. Hence, the utility under $(q_i,t_i)$ is
    \begin{align*}
        \alpha_v u_i(v) + (1-\alpha_v) u_i(\overline{V}) \leq \alpha_v u_i(p^*) + (1-\alpha_v) u_i(\overline{V})  
    \end{align*}
    since $u_i$ is increasing. Therefore, the utility under $(q_{SO},t_{SO})$ minus that under $(q_i,t_i)$ is bounded below by 
    \begin{align*}
        \alpha_v (u_{SO}(p^*) - u_i(p^*)) + (1-\alpha_v) (u_{SO}(\overline{V}) - u_i(\overline{V}))  \geq 0
    \end{align*}
    because of $\alpha_v < \alpha$ and \cref{eqn: initial testing belief}, as required.

    \paragraph{Step 2: any belief over the support $\{v,p^*,\overline{V}\}$ with mean $v_0$ weakly prefers $(q_{SO},t_{SO})$ to $(q_i,t_i)$ for every $v<p^*$.} Since $v<p^*<v_0<\overline{V}$, every belief over the support $\{v,p^*,\overline{V}\}$ with mean $v_0$ can be written as a convex combination of $\widehat{\mu}_{v,\overline{V}}$ and $\widehat{\mu}_{p^*,\overline{V}}$. We argued in Step 1 that both beliefs  $\widehat{\mu}_{v,\overline{V}}$ and $\widehat{\mu}_{p^*,\overline{V}}$ weakly prefer $(q_{SO},t_{SO})$ to $(q_i,t_i),$ so the combined does so, as required.

    \paragraph{Step 3: a buyer with belief $\widehat{\mu}_{v_-,v_+}$ weakly prefers  $(q_{SO},t_{SO})$ to $(q_i,t_i)$ for every $v_- \leq v_0 \leq v_+$.} First suppose $v_- < p^*$. Consider instead the private belief $\mu'$ over the support $\{v_-,p^*,\overline{V}\}$  where $\mu'(v_-) = \widehat{\mu}_{v_-,v_+}(v_-)$. From the previous step, we must have
    \begin{align*}
        \sum_{v \in \{v_-,p^*,\overline{V}\}} \mu'(v) u_{SO}(v) \geq \sum_{v \in \{v_-,p^*,\overline{V}\}} \mu'(v) u_i(v). 
    \end{align*}
    Since $u_{SO}$ is linear on $v \geq \overline{V}$, we have 
    \begin{align*}
         \sum_{v \in \{v_-,p^*,\overline{V}\}} \mu'(v) u_{SO}(v) 
        &= \sum_{v \in \{v_-,v_+\}} \widehat{\mu}_{v_-,v_+}(v)u_{SO}(v).
    \end{align*}
    On the other hand, 
    \begin{align*}
        \sum_{v \in \{v_-,p^*,\overline{V}\}} \mu'(v) u_i(v) &= \mu'(v_-) u_i(v_-) + \sum_{v \in \{p^*,\overline{V}\}} \mu'(v)u_i(v) \\
        &\geq\widehat{\mu}_{v_-,v_+}(v_-) u_i(v_-) +\widehat{\mu}_{v_-,v_+}(v_+)u_i(v_+). \tag{Jensen}
    \end{align*}
    All of the above inequalities imply
    \begin{align*}
        \sum_{v \in \{v_-,v_+\}} \widehat{\mu}_{v_-,v_+}(v)u_{SO}(v) \geq \sum_{v \in \{v_-,v_+\}} \widehat{\mu}_{v_-,v_+}(v)u_{i}(v),
    \end{align*}
    as required. If instead $p^* \leq v_- \leq v_0 \leq v_+$, then $U_{SO} (\widehat{\mu}_{v_-,v_+}) = 0$ because $u_{SO}$ is affine on $[p^*,\overline{V}]$, while $\widehat{\mu}_{p^*,\overline{V}}$ is a mean-preserving spread of $\widehat{\mu}_{v_-,v_+}$, so the convexity of $u_i$ and  \cref{eqn: initial testing belief} gives 
    \begin{align*}
        U_i(\widehat{\mu}_{v_-,v_+}) \leq U_i(\widehat{\mu}_{p^*,\overline{V}}) \leq U_{SO}(\widehat{\mu}_{p^*,\overline{V}}) =0 =  U_{SO}(\widehat{\mu}_{v_-,v_+})
    \end{align*}

    \paragraph{Step 4: conclusion} Suppose $\mu$ is private belief with mean $v_0$. Since a belief on support of $\tau^{np}(\mu)$ has a binary support, Step 3 and linearity of expectation implies
    \begin{align*}
        U_{SO}(\mu) - U_i(\mu)  = \Ex_{\mu' \sim \tau^{np}(\mu)}\Big[\underbrace{U_{SO}(\mu') - U_i(\mu')}_{\geq 0} \Big] \geq 0,
    \end{align*}
    so the contract $(q_i,t_i)$ is weakly dominated by $(q_{SO},t_{SO})$, as required. 
    
    The remaining parts of \cref{lem: testing belief} follow directly from replacing weak inequalities by strict inequalities in the current proof.
\end{proof}
\subsection{Proof of \cref{lem: no undominated contract}}

\begin{proof} [Proof of \cref{lem: no undominated contract}]
We first define an \emph{eccentric} belief that is close to the testing belief $\widehat{\mu}_{\underline{v}^*, \overline{V}}$ (recall $\underline{v}^* = p^*$). For every small $\epsilon_1 >0$, define $\epsilon_2>0$ as the unique solution to
\begin{align*}
    \int_{[\underline{v}^*-\epsilon_1,\underline{v}^*] \cup [\overline{V}-\epsilon_2,\overline{V}]} (v-v_0) dF(v) = 0.
\end{align*}
To see the existence, the LHS is less than $0$ when $\epsilon_2 = 0$ and greater than $0$ when $\epsilon_2 = \overline{V}-v_0$ for sufficiently small $\epsilon_1$. Let 
\begin{align*}
    \mu^{ecc} \coloneqq F_{[\underline{v}^*-\epsilon_1,\underline{v}^*] \cup [\overline{V}-\epsilon_2,\overline{V}]} \in \Delta_{v_0}, \\
    \mu^{unsafe} \coloneqq F_{[\underline{V},\underline{v}^*-\epsilon_1] \cup [\overline{v}^*,\overline{V}-\epsilon_2]} \in \Delta_{v_0},
\end{align*}
 be the \emph{eccentric} and \emph{unsafe} beliefs, respectively. We construct the following information structure:
\begin{align*}
    \tau \coloneqq \rho_{safe}\tau^{np}(F_{[\underline{v}^*,\overline{v}^*]}) + \rho_{ecc} \delta_{\mu^{ecc}} + \rho_{unsafe} \delta_{\mu^{unsafe}},
\end{align*}
where $\rho_{safe} = F([\underline{v}^*,\overline{v}^*])$, $\rho_{ecc} = F([\underline{v}^*-\epsilon_1,\underline{v}^*] \cup [\overline{V}-\epsilon_2,\overline{V}])$, and $\rho_{unsafe} = F\big([\underline{V},\underline{v}^*-\epsilon] \cup [\overline{v}^*,\overline{V}-\epsilon] \big)$. Intuitively, beliefs in $\tau^{np}(F_{[\underline{v}^*,\overline{v}^*]})$ are \emph{safe} beliefs, which are nested-pair beliefs under which the buyer takes the outright option from the proof of \cref{thrm: full characterization}. Both eccentric and unsafe beliefs share a common structure: they hold no valuation in $[\underline{v}^*,c]$, which will be used soon. Lastly, the eccentric belief is \emph{close} to the testing belief $\widehat{\mu}_{\underline{v}^*, \overline{V}}:$  $\mu^{ecc}$ converges to $\widehat{\mu}_{\underline{v}^*, \overline{V}}$ under the weak topology as $\epsilon_1 \to 0$ because $[\underline{v}^*-\epsilon_1,\underline{v}^*]$ and $[\overline{V}-\epsilon_2,\overline{V}]$ shrink to $\delta_{\underline{v}^*}$ and $\delta_{\overline{V}}$ and the weight on $[\overline{V}-\epsilon_2,\overline{V}]$ converge the high-atom weight $\alpha(\overline{v}^*).$

Suppose a contradiction that there exists a competing option $(q_{0},t_{0})$ in a robustly optimal menu $\mathcal{M}^*$. We compute the revenue under the information structure $\tau$.

\paragraph{Case 1: Safe beliefs $\mu \in \text{supp } \tau^{np}(F_{[\underline{v}^*,\overline{v}^*]})$.} Since safe beliefs are nested-pair beliefs under which the buyer always exercise an option (\cref{lem: unique on support}), the seller's revenue from $\tau^*$-a.e. safe belief is $v_0-c$.

\paragraph{Case 2: Eccentric and unsafe beliefs $\mu^i$ for $ i\in \{{ecc} , {unsafe} \}$.} Suppose a buyer with belief $\mu^i$ chooses an option $(q_i,t_i).$ We know that $(q_{SO},t_{SO}) \in \mathcal{M}^*$ from \cref{lem: unique on support}.
IC-0 implies
\begin{align*}
     &U_i(\mu^i) \geq U_{SO}(\mu^i)= \Ex_{v \sim \mu^i}[\max\{v-\underline{v}^*,0\}] - (v_0 - \underline{v}^*). 
\end{align*}
Hence, the revenue under $\mu^i$ is obtained by the social surplus minus the rent:
\begin{align*}
    \Ex_{v \sim \mu^i}\big[ (v-c)q_i(v) \big] - U_i(\mu) &\leq \Ex_{v \sim \mu^i}\big[ (v-c)1 \{v \geq c\} \big] - U_i(\mu) \\
    &= \Ex_{v \sim \mu^i}\big[ (v-c)1 \{v \geq \underline{v}^*\} \big] - U_i(\mu) \\
    &\leq (v_0 - \underline{v}^*) + \Ex_{v \sim \mu^i}\big[ (\underline{v}^*-c)1 \{v \geq \underline{v}^*\} \big],
\end{align*}
where the equality follows from the fact that neither the unsafe nor the eccentric belief put mass on $[\underline{v}^*,c]$, so selling at strike $\underline{v}^*$ is efficient. 

Now, consider the eccentric belief. \cref{lem: testing belief} implies a buyer with belief $\widehat{\mu}_{\underline{v}^*,\overline{V}}$ strictly prefers $(q_0,t_0)$ to $(q_{SO},t_{SO}).$ Recall that, when $\epsilon_1 \to 0$, $\mu^{ecc}
$ converges to $\widehat{\mu}_{\underline{v}^*,\overline{V}}$ under the weak topology. Hence, there exists a sufficiently small $\epsilon_1>0$ such that the belief $\mu^{ecc}$ strictly prefers $(q_0,t_0)$ to $(q_{SO},t_{SO})$, i.e., $U_0(\mu^{ecc})> U_{SO}(\mu^{ecc})$. Hence, IC-0 for $\mu^{ecc}$ implies 
\begin{align*}
     U_{ecc}(\mu^{ecc}) \geq U_0(\mu^{ecc}) >  U_{SO}(\mu^{ecc}),
\end{align*}
which implies the strict bound of the profit conditional  on the eccentric belief:
\begin{align*}
    \Ex_{v \sim \mu^{ecc}}\big[ (v-c)q_{ecc}(v) \big] - U_{ecc}(\mu^{ecc}) < (v_0 - \underline{v}^*) + \Ex_{v \sim \mu^{ecc}}\big[ (\underline{v}^*-c)1 \{v \geq \underline{v}^*\} \big].
\end{align*}
\paragraph{Combine two cases.} The final profit under $\tau$ is bounded above by
\begin{align*}
    \Pi &= (v_0 -c) F( [\underline{v}^*, \overline{v}^*]) + \sum_{i\in \{ecc,unsafe\}} \rho_i \Big( \Ex_{v \sim \mu^i}\big[ (v-c)q_i(v) \big] - U_i(\mu)\Big)\\ 
    &< (v_0 -c) F( [\underline{v}^*, \overline{v}^*]) + \sum_{i\in \{ecc,unsafe\}} \rho_i \Big( (v_0 - \underline{v}^*) + \Ex_{v \sim \mu^i}\big[ (\underline{v}^*-c)1 \{v \geq \underline{v}^*\} \big]\Big) \\
    &= (v_0 - \underline{v}^*) + (\underline{v}^* -c)(1-F(\underline{v}^*))\\
    &= \Pi^*,
\end{align*}
which contradicts the fact that $\mathcal{M}^*$ is robustly optimal, as required.
\end{proof}
\subsection{Dominated options and the proof of \cref{thrm: uniqueness}}
We formulate the intuition from the main text that weakly dominated options are redundant:
\begin{lemma} \label{lem: dominated is knife-edge}
    Suppose $(q_i,t_i)$ is a weakly dominated contract, then either
    \begin{itemize}
        \item a buyer strictly prefers $(q_{SO} , t_{SO})$ to $(q_i,t_i)$ for every belief $\mu \ne \widehat{\mu}_{p^*,\overline{V}}$ that has mean $v_0$, or
        \item it is a flattened single option: there exists $\gamma \in [0,1]$ such that $u_i(v) = \gamma u_{SO}(v)$ for every $v \geq p^*$.
    \end{itemize}
    Moreover, if $u_i \ne u_{SO}$  and the buyer is indifferent between $(q_i,t_i)$ and $(q_{SO},t_{SO})$, his belief's support is contained in $[p^*,\overline{V}].$
\end{lemma}
\begin{proof}[Proof of \cref{lem: dominated is knife-edge}]
    If $(q_i,t_i)$ is strictly dominated, the first bullet holds trivially. Suppose $(q_i,t_i)$ is weakly but not strictly dominated.
    From \cref{lem: testing belief}, an option $(q_i,t_i)$ is weakly dominated if and only if a buyer with belief $\widehat{\mu}_{p^*,\overline{V}}$ is indifferent between $(q_i,t_i)$ and $(q_{SO},t_{SO})$. Since $u_{SO}$ is linear between $p^*$ and $ \overline{V}$, the utility of belief $\widehat{\mu}_{p^*,\overline{V}}$ under $u_{SO}$ is zero. Hence, the utility of belief $\widehat{\mu}_{p^*,\overline{V}}$ under $u_{i}$ is zero.

   If $u_{SO}(p^*) > u_i(p^*)$, then following the same proof of \cref{lem: testing belief} ($u_{SO}(p^*) \geq u_i(p^*)$ implies $u_i \leq u_{SO}$) implies  $u_{SO} > u_i$, so $u_i$ is strictly dominated. This is a contradiction. 

   If $u_{SO}(p^*) = u_i(p^*)$, then $u_{SO}(\overline{V}) = u_i(\overline{V})$ by the indifference between $u_{SO}$ and $u_i$ at the testing belief. Hence, $u_{SO} = u_i$ over $[p^*,\overline{V}]$ because $u_i$ is 1-Lipschitz continuous and $u_{SO}$ has slope 1 over  $[p^*,\overline{V}]$, which proves the first half of the lemma. For the second half of the lemma, consider the following cases:
   \begin{enumerate}
       \item  If $u_{SO}(v) = u_i(v)$ for some $v < p^*$. Since $u_{SO}(v) = u_{SO}(p^*) = u_i(p^*)$, $u_i$ must be constant over $[v,p^*]$ and hence over $[\underline{V},p^*]$ as well because of convexity and monotonicity of $u_i$. This implies $u_i = u_{SO}$, so they are the same contract.
       \item If $u_{SO}(v) > u_i(v)$ for every $v < p^*$, then $u_{SO} \geq u_i$ and strict over $v<p^*$. This directly implies the second half of the lemma.
   \end{enumerate}

   Now suppose that $u_{SO}(p^*) < u_i(p^*)$. We first prove the second half of the lemma.  We redo the steps from the proof of \cref{lem: testing belief}. 
    \begin{itemize}
        \item Step 1: a buyer with belief $\widehat{\mu}_{v ,\overline{V}}$ strictly prefers $(q_{SO},t_{SO})$ to $(q_i,t_i)$ for every $v<p^*$. This is because $u_{SO}(p^*) < u_i(p^*)$.
        \item Step 2: a buyer with belief with support $\{p,p^*,\overline{V}\}$ strictly prefers $(q_{SO},t_{SO})$ to $(q_i,t_i)$ for every $p<p^*$. Strictness is from the earlier step.
        \item Step 3: a buyer with belief $\widehat{\mu}_{v_-,v_+}$ strictly prefers $(q_{SO},t_{SO})$ to $(q_i,t_i)$ whenever $v_- < p^*$. Strictness is from the earlier step.
        \item Step 4: conclusion. We apply the same argument to show that, if the belief's support overlaps $[\underline{V},p^*)$, a buyer is strictly  prefers $(q_{SO},t_{SO})$ to $(q_i,t_i)$. This proves the second half of the lemma, as required. 
    \end{itemize}
    For the first half of the lemma, we consider $u_i$ case-by-case.
    \paragraph{Case 1: $u_i$ is linear over $[p^*,\overline{V}]$.} Write $u_i(v) = \gamma (v - v_0) + z_i$ for every $v \in [p^*,\overline{V}]$ for some constant $\gamma$ and $z_i$. Hence, the utility of belief  $\widehat{\mu}_{p^*,\overline{V}}$ under $u_{i}$ is
    \begin{align*}
        0 = \gamma \Ex_{v \sim \widehat{\mu}_{p^*,\overline{V}}}[v-v_0] + z_i = z_i,
    \end{align*}
    so $u_i$ satisfies the condition of flattened single options, as required.  

    \paragraph{Case 2: $u_i$ is nonlinear over $[p^*,\overline{V}]$.} This implies any belief $\widehat{\mu}_{v_-,v_+}$ strictly prefers $u_{SO}$ to $u_{i}$ for every $p^*<v_-<v_0<\overline{V}$. Step 3 can be improved to that a buyer with belief $\widehat{\mu}_{v_-,v_+}$ strictly prefers $(q_{SO},t_{SO})$ to $(q_i,t_i)$ unless $v_- = p^*$ and $v_+ = \overline{V}$. This is because strictness for the case $p^* \leq v_- \leq v_+ \leq \overline{V}$ except at the extremes is implied by nonlinearity of $u_i$ over $[p^*,\overline{V}].$ Using the same argument from Step 4, a buyer strictly prefers $(q_{SO} , t_{SO})$ to $(q_i,t_i)$ for every belief $\mu \ne \widehat{\mu}_{p^*,\overline{V}}$ that has mean $v_0$, as desired.

    
\end{proof}
Now we collect everything to prove \cref{thrm: uniqueness} by formalizing the intuition  why offering weakly dominated options never improves the profit. 
\begin{proof}[Proof of \cref{thrm: uniqueness}]
We will focus just on the case $v_0>c$. The result for the case $v_0<c$ similarly follows. Suppose a contradiction that there exists an information structure $\tau \in \mathcal{T}(F)$ and robustly optimal direct mechanism $(q^*,t^*)$ such that
\begin{align*}
    \Pr_{\mu \sim \tau, v \sim \mu}\Big( q^*(\mu,v) = q_{SO}(\mu,v), t^*(\mu,v) = t_{SO}(\mu,v)  \Big) < 1.
\end{align*}
This implies the set
\begin{align*}
    \Delta^o \coloneqq \bigg\{ \mu \in \Delta_{v_0}:  \Pr_{v \sim\mu} \Big(\big(q^*(\mu,v),t^*(\mu,v) \big) \ne \big(q_{SO}(v),t_{SO}(v) \big) \Big) >0  \bigg\}
\end{align*}
has positive measure under the measure $\tau.$ From \cref{lem: no undominated contract}, $(q^*(\mu,\cdot), t^*(\mu,\cdot))$ is a weakly dominated contract for every $\mu \in \Delta^o$, and $(q_{SO},t_{SO})$ belongs to the menu by \cref{lem: unique on support}. Hence, a buyer with belief $\mu$ is indifferent between $(q_{SO},t_{SO})$ and $(q(\mu,\cdot), t(\mu,\cdot))$. We consider the following two cases:

\paragraph{Case 1: $\mu = \widehat{\mu}_{p^*,\overline{V}}$.} Since $\mu$ is a discrete measure and $F$ is continuous distribution, it must be that $\mu$ happens with probability zero, i.e., $\Pr_\tau(\{\mu\}) = 0$. This is a knife-edge case.

\paragraph{Case 2: $\mu \ne \widehat{\mu}_{p^*,\overline{V}}$.} \cref{lem: dominated is knife-edge} implies that there exists $\gamma_\mu \in [0,1]$ such that \[u_{q^*(\mu, \cdot), t^*(\mu, \cdot) }(v) = \gamma_\mu u_{SO}(v), \quad \forall v \geq p^*, \] 
 and $\text{supp } \mu \subseteq [p^*,\overline{V}]$. Since the slope of the contract that the buyer with belief $\mu$ takes is $\gamma_\mu$ on $(p^*,\overline{V})$, he obtains the good with probability $\gamma_\mu$ at $\mu$-almost every valuation and earns zero rent. If $\gamma_\mu = 1$, then $u_{q^*(\mu, \cdot), t^*(\mu, \cdot) }$ and $ u_{SO}$ coincide on $[p^*,\overline{V}]$, so $(q^*,t^*)(\mu,\cdot) = (q_{SO},t_{SO})$ $\mu$-almost surely, which contradicts the definition of $\Delta^o$. Hence $\gamma_\mu < 1.$ This implies
 \begin{align*}
     \text{Rev}_{q^*,t^*}(\mu) = \gamma_\mu(v_0-c).
 \end{align*}

From these two cases, the total profit under the information structure $\tau$ is
\begin{align*}
    \Ex_{\mu \sim \tau}[\text{Rev}_{u^*}(\mu)] &= \Ex_{\mu \sim \tau}[\text{Rev}_{u_{SO}}(\mu)1 \{\mu \notin \Delta^o\}] + \Ex_{\mu \sim \tau}[\text{Rev}_{u^*}(\mu)1 \{\mu \in \Delta^o\}] \\
    &= \Ex_{\mu \sim \tau}[\text{Rev}_{u_{SO}}(\mu)1 \{\mu \notin \Delta^o\}] + \Ex_{\mu \sim \tau}[\gamma_\mu (v_0-c)1\{\mu \in \Delta^o\}] \\
    &< \Ex_{\mu \sim \tau}[\text{Rev}_{u_{SO}}(\mu)1 \{\mu \notin \Delta^o\}] + \Ex_{\mu \sim \tau}[ (v_0-c)1\{\mu \in \Delta^o\}] \\
    &= \Ex_{\mu \sim \tau}[\text{Rev}_{u_{SO}}(\mu)],
\end{align*}
where the equality follows from the fact that $\text{supp } \mu \subseteq [p^*,\overline{V}]$, so the single option sells for sure at zero rent under such $\mu$. This is a contradiction because the mechanism $(q^*,t^*)$ does not guarantee the profit of the single option, as required.
\end{proof}

\section{Proofs for the Conflict Case} \label{app: force conflict}

\subsection{Proof of \cref{prop: small cost}} 
We begin with two useful notations. First, for any Borel-measurable set $S \subseteq V$, we define a \emph{truncated} distribution $F_S$ over $V$ as follows: 
    \begin{align*}
        F_S(B) = \frac{F(B \cap S)}{F(S)}
    \end{align*}
    for every Borel-measurable set $B \subseteq V$. More generally, for a finite measure $G$ on $V$ we write $G|_S(B) \coloneqq G(B \cap S)$ for its (unnormalized) restriction to $S$ and $G_s \coloneqq G|_S/G(S)$ for its normalized restriction. Second, for any distribution $G$ with mean $v_0$, we write $\tau^{np}(G) \in \Delta(\Delta_{v_0})$ as the nested-pair information structure of $G$ as defined in \cref{def: canonical learning}. We are now ready to prove the optimality part \cref{prop: small cost}, followed by the uniqueness part.

\begin{proof}[Proof of \cref{prop: small cost} (Optimality)]
    We prove case-by-case:
    \paragraph{\underline{Case 1: $\lim_{v \downarrow \underline{V}} f(v) > 0$.}}
    For any cost $c \in (\underline{V},v_0)$, define $\overline{V}_c > v_0$ as the solution to the following equation:
    \begin{align*}
        \int_{\underline{V}}^c (v-v_0) dF(v) + \int_{v_0}^{\overline{V}_c} (v-v_0)dF(v) =0,
    \end{align*}
    i.e., the valuation mean within the set $[\underline{V},c] \cup [v_0,\overline{V}_c]$ is $v_0$. The term $\overline{V}_c$ is well-defined as the LHS is strictly increasing in $\overline{V}_c$ and
    \begin{align*}
        \int_{\underline{V}}^c (v-v_0) dF(v) + \int_{v_0}^{\overline{V}} (v-v_0)dF(v) &= -\int_{c}^{v_0}(v-v_0) dF(v) >0,\\
        \int_{\underline{V}}^c (v-v_0) dF(v) + \int_{v_0}^{v_0} (v-v_0)dF(v)&<0.
    \end{align*}
    This also implies $\overline{V}_c$ is increasing in $c$ and $\lim_{c \downarrow \underline{V}}\overline{V}_c = v_0.$  Let
    \begin{align*}
        S_1 \coloneqq [\underline{V},c] \cup [v_0,\overline{V}_c], \quad S_2 \coloneqq [c,v_0] \cup [\overline{V}_c, \overline{V}], \quad p_1 \coloneqq F(S_2).
    \end{align*}
    From the definition of $\overline{V}_c$, we obtain $\mu_1 \coloneqq F_{S_2} \in \Delta_{v_0}.$ Define an information structure
    \begin{align*}
        \tau_0 \coloneqq (1-p_1)\tau^{np}(F_{S_1}) + p_1 \delta_{\mu_1} \in \Delta (\Delta_{v_0}),
    \end{align*}
    i.e., there are two types of beliefs: first, nested-pair beliefs over $S_1$; second, single belief over $S_2$. For a mechanism $(q,t)$ and belief $\mu$, denote
    \begin{align*}
        \text{Rev}_{q,t}(\mu) \coloneqq \Ex_{v \sim \mu}[ t(\mu,v) - cq(\mu,v)]
    \end{align*}
    as the profit from belief $\mu$. The optimal total profit under the information structure $\tau_0$ is
    \begin{align*}
        &\sup_{(q,t)} \bigg\{p_1 \text{Rev}_{q,t}(\mu_1) + (1-p_1) \int \text{Rev}_{q,t}(\mu)\tau^{np}(F_{S_1})(d\mu) \bigg\} \\
        &\leq p_1 \sup_{(q,t)} \text{Rev}_{q,t}(\mu_1) + (1-p_1) \sup_{(q,t)}  \bigg\{\int\text{Rev}_{q,t}(\mu)\tau^{np}(F_{S_1})(d\mu)  \bigg\},
    \end{align*}
    i.e., we can solve optimal mechanism for each belief separately to obtain the upper bound. We first consider the first term:
    \begin{align*}
        \sup_{(q,t)} \text{Rev}_{q,t}(\mu_1) \leq \sup_{(q,t)} \Ex_{v \sim \mu_1} [(v-c)q(\mu_1,v)] \leq \Ex_{v \sim \mu_1}[v-c] =v_0-c.
    \end{align*}
    The first inequality follows from the participation constraint that the seller's revenue is bounded above by the social surplus. The second inequality follows from the construction of $\mu_1$ that $v \geq c$ for every $v$ in the support $\mu_1$. 

    Next, we will compute the second term, i.e., solve the following optimization problem:
    \begin{align*}
        \sup_{(q,t)}  \bigg\{\int\text{Rev}_{q,t}(\mu)\tau^{np}(F_{S_1})(d\mu)  \bigg\}
    \end{align*}
    We will show that $F_{S_1}$ is right-skewed. From \cref{lem: right-skewed equivalence} in \cref{app: right skew verification}, the necessary and sufficient condition for it is
    \begin{align*}
        (v_0 - \underline{v})^2 f(\underline{v}) \geq (v_0 - \overline{v})^2 f(\overline{v}),
    \end{align*}
    for every pair $(\underline{v},\overline{v})$ corresponding to $F_{S_1}.$ Consider that
    \begin{align*}
        \inf_{\underline{v} \leq c} (v_0 - \underline{v})^2 f(\underline{v}) \geq (v_0-c)^2 \inf_{\underline{v} \leq c} f(\underline{v})\\
        \sup_{\overline{v} \in [v_0,\overline{V}_c]}(v_0 - \overline{v})^2 f(\overline{v}) \leq (v_0 - \overline{V}_c)^2 \sup_{\overline{v} \in [v_0, \overline{V}_c]} f(\overline{v}).
    \end{align*}
    Hence,
    \begin{align*}
        \lim_{c \downarrow \underline{V}}  \inf_{\underline{v} \leq c} (v_0 - \underline{v})^2 f(\underline{v}) &\geq \lim_{c \downarrow \underline{V}}(v_0-c)^2 \cdot \liminf_{u \downarrow \underline{V} } f(u) = f(\underline{V})(v_0-\underline{V})^2, \\
        \lim_{c \downarrow \underline{V}}  \sup_{\overline{v} \in [v_0,\overline{V}_c]}(v_0 - \overline{v})^2 f(\overline{v}) &\leq \lim_{c \downarrow \underline{V}} (v_0 - \overline{V}_c)^2 \cdot \limsup_{\overline{v} \downarrow v_0} f(\overline{v}) = 0,
    \end{align*}
    where the last line follows from $\lim_{c \downarrow \underline{V}}\overline{V}_c = v_0.$ This implies there must be $c_1>\underline{V}$ such that, for every $c \in (\underline{V},c_1]$
    \begin{align*}
       \inf_{\underline{v} \leq c} (v_0 - \underline{v})^2 f(\underline{v}) \geq \sup_{\overline{v} \in [v_0,\overline{V}_c]}(v_0 - \overline{v})^2 f(\overline{v}),
    \end{align*}
    which implies the above equivalent condition of the right-skewed distribution, as required. Hence, \cref{prop: best response of symmetric} implies that the single option with some strike $p<c$  is optimal against $\tau^{np}(F_{S_1})$, i.e.,
    \begin{align*}
        \sup_{(q,t)}  \bigg\{\int\text{Rev}_{q,t}(\mu)\tau^{np}(F_{S_1})(d\mu)  \bigg\} = (v_0-p) + (p-c)(1-F_{S_1}(p)). 
    \end{align*}
    Combining inequalities together gives the following upper bound of the revenue under $\tau_0$:
    \begin{align*}
        &p_1(v_0-c) + (1-p_1) \Big( v_0-c - (p-c)\big(1-F_{S_1}(p) \big) \Big) \\
        &=v_0-c - (p-c) (1-p_1)F_{S_1}(p) \\
        &= v_0-c - (p-c)F(p),
    \end{align*}
    where the bound is attainable by setting upfront fee $v_0 -p$ and strike price $p$, as required.
    \paragraph{\underline{Case 2: $\lim_{v \downarrow \underline{V}} f(v) = 0$.}} We construct the information structure as follows. Fix $\alpha \in (0,1)$. For $\underline{v}< v_0$, let $\overline{v}_\alpha(\underline{v})$ solve
    \begin{align*}
        \alpha \overline{v}_\alpha + (1-\alpha) \underline{v} = v_0,
    \end{align*}
    i.e., the balanced weight of $\overline{v}_\alpha$ and $\underline{v}$ is $\alpha$. Define the binary-support sub-information structure
    \begin{align*}
        \tau_1 \coloneqq \frac{1}{1-\alpha} \int_{[\underline{V},c)} \delta_{\widehat{\mu}_{\underline{v}, \overline{v}_\alpha}} dF(\underline{v}),
    \end{align*}
    so that its low atoms reproduce $F|_{[\underline{V},c]}$ and its aggregate is $F_{\tau_1} = F|_{[\underline{V},c]} + \pi_1$, where $\pi_1$ is a measure over $V$ such that
    \begin{align*}
        \pi_1(B) =\frac{\alpha}{1-\alpha} \int_{[\underline{V},c)} 1\{\overline{v}_\alpha(\underline{v}) \in B\} dF(\underline{v}),
    \end{align*}
    for every Borel-measurable set $B.$ We choose $c$, given $\alpha$, so that $\pi_1 \leq F|_{[v_0,\overline{V}]}$, which will be verified later. Then, $F_2 \coloneqq F -F_{\tau_1}$ is a non-negative measure on $[c, \overline{V}]$ with $p_2 \coloneqq F_2([\underline{V},\overline{V}]) $ and $\mu_2 \coloneqq F_2/p_2 \in \Delta_{v_0}$. Finally, define an information structure
    \begin{align*}
        \tau_0 \coloneqq \tau_1 + p_2 \delta_{\mu_2},
    \end{align*}
 i.e., there are two types of beliefs: first, binary-support beliefs with weight $\alpha$ that covers $[\underline{V},c]$; second, single belief over the remainder. The revenue-optimization part follows by the same argument from Case 1 because the weight $\alpha$ is constant for binary-support beliefs, so a single option remains optimal under $\tau_0$, as required.

 Finally, we check that such $c$ exists for a suitable $\alpha$. First, we choose $\alpha$ so that $\overline{v}_\alpha(\underline{V}) < \overline{V}$, i.e., $\alpha > \frac{v_0-\underline{V}}{\overline{V}-\underline{V}}$. Consider that
    \begin{align*}
        \overline{v}_\alpha^{-1} (v) = v_0 - \frac{\alpha}{1-\alpha} \cdot (v -v_0).
    \end{align*}
    Let $\rho_1$ be the density of $\pi_1$.  For every $v \in [\overline{v}_\alpha(c) ,\overline{v}_\alpha(\underline{V}) ]$, we have
    \begin{align*}
        \rho_1(v) &= \lim_{\epsilon \to 0} \frac{ \pi_1([v, v+\epsilon])}{\epsilon }\\
        &= \frac{\alpha}{1-\alpha} \cdot \lim_{\epsilon \to 0} \frac{F( \overline{v}_\alpha^{-1}(v)) - F(\overline{v}_\alpha^{-1}(v+\epsilon))}{\epsilon } \\
        &= -\frac{\alpha}{1-\alpha} \cdot f(\overline{v}_\alpha^{-1}(v)) \cdot (\overline{v}_\alpha^{-1})'(v) \\
        &= \Big(\frac{\alpha}{1-\alpha}\Big)^2f(\overline{v}_\alpha^{-1}(v)) \\
        &\leq \Big(\frac{\alpha}{1-\alpha}\Big)^2 \sup_{u \leq c} f(u).
    \end{align*}
    Since $\lim_{v \downarrow \underline{V}} f(v)=0$, we choose $c$ sufficiently small so that
    \begin{align*}
        \sup_{u \leq c} f(u) \leq \Big(\frac{1-\alpha}{\alpha} \Big)^2\inf_{u \in [v_0, \overline{v}_\alpha(\underline{V})]} f(u),
    \end{align*}
    which is possible because 1) $\lim_{u \downarrow \underline{V}}{f(u)} = 0$, and 2) $\overline{v}_\alpha(\underline{V}) < \overline{V}$ so $\inf_{u \in [v_0, \overline{v}_\alpha(\underline{V})]} f(u) > 0$ by the continuity of $f$. Hence, for every $v \in [\overline{v}_\alpha(c) ,\overline{v}_\alpha(\underline{V}) ]$,
    \begin{align*}
        \rho_1(v) \leq \Big(\frac{\alpha}{1-\alpha}\Big)^2 \sup_{u \leq c} f(u) \leq \inf_{u \in [v_0, \overline{v}_\alpha(\underline{V})]} f(u) \leq f(v),
    \end{align*}
    implying $\pi_1 \leq F|_{[v_0,\overline{V}]}$, as required. The case for sufficiently high cost follows similarly.
\end{proof}

\begin{proof}[Proof of \cref{prop: small cost} (Uniqueness)]
Recall that $F_{\tau_1}$ is the sub-distribution of $F$ that its nested-pair coupling is weakly right-skewed.\footnote{For the case of $\lim_{v \downarrow \underline{V}} f(v) > 0$, $F_{\tau_1}$ refers $F|_{S_1}$ and $\tau_1$ to $(1-p_1)\tau^{np}(F_{S_1})$.} We follow the same proof of \cref{thrm: uniqueness} to show that for generic $c$ the realized allocation of private types in the support of $\tau^{np}(F_{\tau_1})$  is unique. \cref{thrm: full characterization}'s proof uses only weak skewness (\cref{app: uniqueness proof}), so it applies to $F_{\tau_1}$. Suppose that $p^*<c$ be the strike, where under every belief in the support of $\tau_1$ the buyer exercises the option if and only if $v > p^*$. 
We construct the following information structure:
\begin{align*}
    \tau \coloneqq \rho_{safe} \tau^{np}((F_{\tau_1})_{[\underline{v}^*,\overline{v}^*]}) + \rho_{ecc}\delta_{\mu^{ecc}} + \rho_{gen} \delta_{\mu^{gen}},
\end{align*}
where $\underline{v}^* \coloneqq p^*$ and $\overline{v}^*$ is its paired valuation under $F_{\tau_1}$, $\rho_{safe} = F_{\tau_1}([\underline{v}^*,\overline{v}^*])$, $\rho_{ecc}$ and $\mu^{ecc}$ are the same as the eccentric belief in the proof of \cref{lem: no undominated contract}, and $\mu^{gen}$ is defined the residual aggregate:
\begin{align*}
    \mu^{gen} \coloneqq \frac{1}{\rho_{gen}}\Big(F - \rho_{safe}(F_{\tau_1})_{[\underline{v}^*,\overline{v}^*]}  - \rho_{ecc}\mu^{ecc}\Big), \quad \rho_{gen} = 1- \rho_{safe} - \rho_{ecc}.
\end{align*}
Intuitively, $\tau^{np}((F_{\tau_1})_{[\underline{v}^*,\overline{v}^*]})$ consists of \emph{safe} beliefs, the binary-support beliefs appeared in the nested-pair information structure of the sub-distribution $F_{\tau_1}$, which always have value realization above $\underline{v}^*.$ The \emph{eccentric} belief is the same as before, and the \emph{general} belief $\mu^{gen}$ is the remaining. These two t still share a common property: they have no valuation in $[\underline{v}^*,c]$ in support because $\tau_1$ contains all of them.

Suppose a robustly optimal mechanism offers a competing option. The same logic from the proof of \cref{lem: no undominated contract} applies here. Safe beliefs are nested-pair beliefs under which the buyer always exercises an option, so the revenue from each of them is $v_0-c$. Under the eccentric buyers and general buyers, the single option is still the efficient contract because no valuation on support is in $[p^*,c]$. Hence, the option the buyer chooses under such beliefs must induce less revenue than the single option, and this becomes strict under the eccentric belief. This implies a contradiction as it gives lower value than the guaranteed revenue. Therefore, no robustly optimal mechanism offers a competing option. The argument of \cref{lem: dominated is knife-edge} is exactly the same. This concludes the uniqueness of the optimality of the single option.
\end{proof}
\subsection{Proof of \cref{prop: sofp dominated}}
\begin{proof}[Proof of \cref{prop: sofp dominated}]
We prove the case where $F$ is left-skewed. The right-skewed case follows similarly. The proof consists of two steps:
    \begin{itemize}
        \item Step 1: There exists $c^*$ such that, for every $c \in [c^*,v_0],$ a single fully refundable option $(p > v_0)$ gives more revenue than a single partially refundable option $(p<v_0)$.
        \item Step 2: Show a fully refundable option is dominated.
    \end{itemize}
    \paragraph{Step 1.} Consider the case when $c= v_0$. We will show that a fully refundable option gives more revenue than a partially refundable option. Consider a single partially refundable option with upfront fee $v_0-p$ and strike $p$, where $p \leq v_0.$ Under the nested-pair information structure, let $\overline{p}$ be the paired valuation of $p$.
    The net revenue from the single option is
    \begin{align*}
        \pi_{SO} = (v_0-p) + (p - v_0)(1-F(p)) = (v_0-p)F(p).
    \end{align*}
    The fully refundable option with strike $\overline{p}$ gives the net revenue $(\overline{p} - v_0) (1-F(\overline{p}))$. Since $F$ is strictly left-skewed, we must have
    \begin{align*}
        \frac{v_0-p}{\overline{p} - p}={\alpha}(\overline{p}) < \Ex_{\overline{v}\sim \tau^*}[{\alpha}(\overline{v}) | \overline{v} \geq \overline{p}] = \frac{\Pr(v \geq \overline{p})}{\Pr (v \geq \overline{p} ) + \Pr(v \leq p)} = \frac{1-F(\overline{p})}{1-F(\overline{p}) + F(p)}.
    \end{align*}
    Hence, $(\overline{p} - v_0) (1-F(\overline{p})) > (v_0-p)F(p)$ for every $p < v_0$. This implies, when $c =v_0$, a partially refundable option with strike $p$ always gives lower revenue than the fully refundable option whose strike is the paired valuation of $p$. Since the inequality is strict, we can lower cost by small amount from $v_0$ and the conclusion still holds.

    \paragraph{Step 2.} Fix a single fully refundable option with strike $p > v_0$ and let $\underline{p} \coloneqq \underline{v}(p)$ denote the paired valuation of $p$. Define the following menu of contracts:
    \begin{align*}
        \mathcal{M} = \{u_1, u_2\}, \quad u_1(v) \coloneqq (v-p)^+, \quad u_2(v) \coloneqq v-v_0.
    \end{align*}
    The first option $u_1$ is the fully refundable option with strike $p$; the second option $u_2$ is the outright option with fee $v_0$.
    We allow any tie-breaking rule. First, we show that under any belief $\mu$, the seller obtains revenue as least as just offering $u_1$. Note that the buyer never strictly prefers $u_2$ to $u_1$, i.e., the second option is dominated because for any belief $\mu \in \Delta_{v_0}$
    \begin{align*}
        \Ex_{v \sim \mu}[(v-p)^+] \geq 0 = \Ex_{v \sim \mu}[v-v_0]. 
    \end{align*}
    Now consider any belief $\mu \in \Delta_{v_0}$ under which the buyer is indifferent between two options. This means the above inequality must be an equality. Hence, equality holds if and only if $v \leq p$ $\mu-$almost. Hence, the seller obtains zero profit from offering $u_1$ to private type $\mu$. On the other hand, if the seller offers $u_2$ to this buyer, she will get net revenue $v_0 -c$, which is never worse than offering $u_1$. Therefore, under any information structure, the seller performs weakly better under the menu $\mathcal{M}$ than offering a single posted price $\{u_1\}$ no matter what a tie-breaking rule is. The construction of an information structure under which the seller performs strictly better under $\mathcal{M}$ is the following:
    \begin{align*}
        \tau = F([\underline{p},p]) \delta_{F_{[\underline{p},p]}} +  F([\underline{p},p]^c) \delta_{F_{[\underline{p},p]^c}} .
    \end{align*}
    The buyer with belief $F_{[\underline{p},p]^c}$ puts positive probability on $v>p$, so he strictly prefers $u_1$. The buyer with belief $F_{[\underline{p},p]}$ is indifferent, and under the seller-favorable tie-break, he chooses $u_2$. Hence, the total revenue is
    \begin{align*}
        \underbrace{(p-c) (1-F(p))}_{F_{[\underline{p},p]^c}} + \underbrace{(v_0-c) (F(p) - F(\underline{p}))}_{F_{[\underline{p},p]}} > (p-c) (1-F(p)).
    \end{align*}
    Hence, offering a single fully refundable option is dominated by offering a menu, as required.
\end{proof}

\subsection{Proof of \cref{prop: two option undominated}}

We focus on the case that $F$ is left-skewed and $v_0 > c$. The opposite follows similarly. We begin with showing an optimal solution under the nested-pair information structure is two-option and then show that such two-option is undominated.
\begin{lemma} \label{lem: optimal left-skewed under canonical}
    If $F$ is left-skewed and $v_0>c$, then
    \begin{align*}
        \Pi(\tau^*) = \sup_{\overline{v} \in [v_0,\overline{V}]} \Big\{(F(\overline{v}) - F(\underline{v})) ( v_0 -c) + (1-F(\overline{v}))(\overline{v}-c)\Big\},
    \end{align*}
    where $\Pi(\tau) \coloneqq \sup_{(q,t)} \Pi((q,t);\tau)$ denoted the optimal profit under $\tau$ and $\underline{v} = \underline{v}(\overline{v}).$
\end{lemma}
\begin{proof}[Proof of \cref{lem: optimal left-skewed under canonical}]
    We redo the full proof of \cref{thrm: full characterization}. Consider the following deviation of the lowest type $\delta_{v_0}$: he reports belief $\mu_{\overline{v}}$ and then reports valuation $\underline{v}$. Both IC-0 and IC-1 imply
    \begin{align*}
        0 = \widehat{U}(v_0) \geq v_0\hat{q}(\underline{v}) - \hat{t}(\underline{v}) \implies \hat{t}(\underline{v}) \geq v_0\hat{q}(\underline{v}).
    \end{align*}
    Let $R(\overline{v}) \coloneqq \frac{\widehat{U}(\overline{v})}{\alpha(\overline{v})}$. We have
\begin{align*}
    R(\overline{v}) &= \frac{1}{\alpha(\overline{v})}\Big(\alpha(\overline{v})(\overline{v} - \hat{t}(\overline{v})) + \alpha(\underline{v})(\underline{v}\hat{q}(\underline{v}) - \hat{t}(\underline{v}))\Big)  \\
    &= -\big(\hat{t}(\overline{v}) - \hat{t}(\underline{v})\big) + \Delta(\overline{v})\overline{v} - \frac{\hat{t}(\underline{v}) - v_0\hat{q}(\underline{v})}{\alpha(\overline{v})}.
\end{align*}
For any $\overline{u} \leq \overline{v},$ double deviation implies
\begin{align*}
    &\alpha(\overline{v})(\overline{v} - \hat{t}(\overline{v})) + \alpha(\underline{v})(\underline{v}\hat{q}(\underline{v}) - \hat{t}(\underline{v})) \geq \alpha(\overline{v})(\overline{v} - \hat{t}(\overline{u})) + \alpha(\underline{v})(\underline{v}\hat{q}(\underline{u}) - \hat{t}(\underline{u})).
\end{align*}
Dividing both sides by $\alpha(\overline{v})$ yields
\begin{align*}
    R(\overline{v}) &\geq -\big(\hat{t}(\overline{u}) - \hat{t}(\underline{u})\big) + \Delta(\overline{u})\overline{v} - \frac{\hat{t}(\underline{u}) - v_0 \hat{q}(\underline{u})}{\alpha(\overline{v})} \\
    &= R(\overline{u})  +\Delta(\overline{u})(\overline{v} - \overline{u}) + \big(\hat{t}(\underline{u}) - v_0 \hat{q}(\underline{u}) \big)\bigg(\frac{1}{\alpha(\overline{u})} - \frac{1}{\alpha(\overline{v})} \bigg).
\end{align*}
Since $\hat{t}(\underline{u}) \geq v_0\hat{q}(\underline{u})$ and $\alpha(\overline{u}) \leq \alpha(\overline{v})$ from the left-skewness, the above inequality implies the following difference inequality of $R$:
\begin{align} \label{eqn: diff equation for R}
    R(\overline{v})  &\geq R(\overline{u})  +\Delta(\overline{u})(\overline{v} - \overline{u}) \quad \forall \overline{u} \leq \overline{v}.
\end{align}
Applying the same argument as in the proof of \cref{lem: lower bound of R}, we obtain the following lower bound of $R(\overline{v})$:
\begin{align*}
    R(\overline{v}) \geq \int_{v_0}^{\overline{v}} \Delta^\uparrow(\overline{u}) d\overline{u},
\end{align*}
where $\Delta^\uparrow(\overline{v}) \coloneqq \sup_{\overline{u} \in [v_0,\overline{v}]}\Delta(\overline{u}).$ Hence, the seller's expected profit from the buyer with private belief $\mu_{\overline{v}}$ satisfies
\begin{align*}
    \pi(\overline{v}) &= \alpha(\overline{v})(\overline{v}-c) + \alpha(\underline{v})\hat{q}(\underline{v})(\underline{v}-c) - \widehat{U}(\overline{v}) \\
    &= (v_0-c) + \alpha(\underline{v}) (c-\underline{v})\Delta(\overline{v}) - \alpha(\overline{v}) R(\overline{v}) \\
    &\leq (v_0-c) + \alpha(\underline{v}) (c-\underline{v})\Delta(\overline{v}) - \alpha(\overline{v}) \int_{v_0}^{\overline{v}} \Delta^\uparrow(\overline{u}) d\overline{u} \\
    &\leq(v_0-c) + \alpha(\underline{v}) (c-\underline{v})^+\Delta^\uparrow(\overline{v})- \alpha(\overline{v}) \int_{v_0}^{\overline{v}} \Delta^\uparrow(\overline{u}) d\overline{u}.
\end{align*}
This implies the total profit is bounded above by
\begin{align*}
    \Ex_{\overline{v}}[\pi(\overline{v})]& \leq \Ex_{\overline{v}}\Bigg[ (v_0-c) + \alpha(\underline{v}) (c-\underline{v})^+\Delta^\uparrow(\overline{v})- \alpha(\overline{v}) \int_{v_0}^{\overline{v}} \Delta^\uparrow(\overline{u}) d\overline{u}\Bigg] \\
    &= (v_0-c) + \int_{\underline{V}}^{c}(c-\underline{v})f(\underline{v})\Delta^\uparrow(\overline{v})d\underline{v} - \int_{v_0}^{\overline{V}} \int_{v_0}^{\overline{v} }\Delta^\uparrow(\overline{u}) d\overline{u}f(\overline{v})d\overline{v} \tag{\cref{lem: variable change}} \\
    &=   (v_0-c) + \int_{\underline{V}}^{c}(c-\underline{v})f(\underline{v})\Delta^\uparrow(\overline{v})d\underline{v} - \int_{v_0}^{\overline{V}} \big(1 - F(\overline{v}) \big) \Delta^\uparrow(\overline{v})    d\overline{v}. \tag{Fubini}
\end{align*}
Since $\Delta^\uparrow$ is increasing and takes value in $[0,1]$, there exists a threshold function $\Delta^*(\overline{v}) \coloneqq 1\{\overline{v} \geq \overline{v}^*\}$ for some $\overline{v}^* \geq v_0$ such that
\begin{align*}
    \Ex_{\overline{v}}[\pi(\overline{v})]& \leq (v_0-c) + \int_{\underline{V}}^{c}(c-\underline{v})f(\underline{v})\Delta^*(\overline{v})d\underline{v} - \int_{v_0}^{\overline{V}} \big(1 - F(\overline{v}) \big) \Delta^*(\overline{v})    d\overline{v} \\
    &= (v_0-c) + \int_{\underline{V}}^{\underline{v}^*}(c-\underline{v})f(\underline{v})d\underline{v} - \int_{\overline{v}^*}^{\overline{V}} \big(1 - F(\overline{v}) \big)   d\overline{v} \\
    &= (v_0-c) + \bigg(cF(\underline{v}^*) -  \int_{\underline{V}}^{\underline{v}^*} \underline{v}f(\underline{v})d\underline{v} \bigg) + \bigg(\overline{v}^*(1-F(\overline{v}^*)) - \int_{\overline{v}^*}^{\overline{V}} \overline{v}f(\overline{v})d\overline{v}\bigg) \\
    &= (F(\overline{v}^*) - F(\underline{v}^*)) ( v_0 -c) + (1-F(\overline{v}^*))(\overline{v}^*-c),
\end{align*}
where the last equality follows from the definition of pairing:
\begin{align*}
    \int_{\underline{V}}^{\underline{v}^*} \underline{v}f(\underline{v})d\underline{v} + \int_{\overline{v}^*}^{\overline{V}} \overline{v}f(\overline{v})d\overline{v} &= \Big( 1- F(\overline{v}^*) + F(\underline{v}^*)\Big)\Ex\big[v \big| v \notin [\underline{v}^*,\overline{v}^*] \big] \\
    &= \Big( 1- F(\overline{v}^*) + F(\underline{v}^*)\Big)v_0.
\end{align*}
Moreover, it is without loss to consider $\underline{v}^* \leq c$, which is used in the second line above. This is because if $\underline{v}^* > c$ then the bound would be less than that of the case $\underline{v}^* = c$.

To obtain the equality, consider the following menu of options:
\begin{align*}
    \mathcal{M}_{two} = \{(q_p,t_p),(q_o,t_o)\}, \quad \begin{cases}
        q_p(v) = 1\{v \geq \overline{v}^*\}, \\  t_p(v) = \overline{v}^*1\{v \geq \overline{v}^*\},
    \end{cases}  \quad \begin{cases}
        q_o(v) = 1, \\  t_o(v) = v_0,
        \end{cases}
\end{align*}
where the first option $(q_p,t_p)$ is the fully refundable option with strike $\overline{v}^*$; the second option $(q_o,t_o)$ is the outright option with fee $v_0$, yielding the following allocation and transfer rules for nested-pair beliefs:
\begin{enumerate}
    \item (Lower-spread beliefs) For every $\overline{v} < \overline{v}^*$, $q(\mu_{\overline{v}},\overline{v}) = q(\mu_{\overline{v}},\underline{v}) = 1$ and $t(\mu_{\overline{v}}, \cdot) = v_0.$
    \item (Higher-spread beliefs) For every $v \geq \overline{v}^*$, $q(\mu_{\overline{v}},\overline{v}) = 1$, $q(\mu_{\overline{v}},\underline{v}) = 0$, $t(\mu_{\overline{v}}, \underline{v}) = 0$, and $t(\mu_{\overline{v}}, \overline{v}) = \overline{v}^*$,
\end{enumerate}
where the IC-0 is easily verified by the fact that threshold type $\mu_{\overline{v}^*}$ is indifferent between these two options, as required.
\end{proof}

To conclude \cref{prop: two option undominated}, we will show that the menu of two options $\mathcal{M}_{two}$ is undominated. Throughout, $v_0 >c$, $F$ is strictly left-skewed, and the maximizer $\overline{v}^*$ in \cref{lem: optimal left-skewed under canonical} is unique. We then call cost $c$ \emph{generic}. Write $p^* \coloneqq \overline{v}^*$ for the strike of $(q_p,t_p)$. Assume a contradiction that there exists a menu of options $\mathcal{M}$ that weakly dominates $\mathcal{M}_{two}$. Because $\mathcal{M}_{two}$ is optimal under $\tau^*$, so is $\mathcal{M}$.

We will show an analogous result of the uniqueness theorem (\cref{thrm: uniqueness}).
\addtocounter{lemma}{-1}
\renewcommand{\thelemma}{\ref{lem: unique on support}$'$}
\begin{lemma} \label{lem: unique on support left-skewed}
    If $c$ is generic and $F$ is strictly left-skewed with $v_0 >c$, then the embedded allocation $\hat{q}$ must be unique. Moreover, the option $(q_{p},t_{p})$ belongs to $\mathcal{M}$.
\end{lemma}
\renewcommand{\thelemma}{\arabic{lemma}}
\begin{proof}[Proof of \cref{lem: unique on support left-skewed}]
    The logic of the first part is the same as the proof of the first half of \cref{lem: unique on support}. By \cref{lem: no distortion on top}, $\hat{q}(\overline{v}) = 1$ almost everywhere, and $\widehat{U}(v_0) = 0$. Since the mechanism attains the bound in the proof of \cref{lem: optimal left-skewed under canonical}, every inequality there must bind almost everywhere. Uniqueness of $\overline{v}^*$ gives $\Delta = \Delta^{\uparrow}$, implying the unique embedded allocation. Equality in the lower bound of $R$ gives $\widehat{U}(\overline{v}) = \alpha(\overline{v})(\overline{v}-\overline{v}^*)^+$. For $\overline{v}^* < \overline{u} < \overline{v}$, we have
    \begin{align*}
        \overline{v} - \overline{u} = R(\overline{v}) - R(\overline{u}) \geq (\overline{v} - \overline{u}) + \hat{t}(\underline{u})\bigg(\frac{1}{\alpha (\overline{u})} - \frac{1}{\alpha(\overline{v})} \bigg),
    \end{align*}
    where the inequality follows from the proof of \cref{lem: optimal left-skewed under canonical}, $\Delta(\overline{u}) = 1$ and $\hat{q}(\underline{u}) = 0$. Together with strict left-skewness, the above inequality implies $\hat{t}(\underline{u}) = 0$ (recall that we showed $\hat{t}(\underline{u}) \geq v_0 \hat{q}(\underline{u}) = 0$). Then, $\widehat{U}(\overline{u}) = \alpha(\overline{u})(\overline{u}-\overline{v}^*)$ gives $\hat{t}(\overline{u}) = \overline{v}^*$. Hence, transfer is pinned down for each belief too.

    Consider any sequence $\overline{v}_n \downarrow \overline{v}^*$, let $\underline{v}_n \coloneqq \underline{v}(\overline{v}_n)$. Let $u_n$ be the utility of the option chosen under $\mu_{\overline{v}_n}$. From earlier, we must have $u_n(\underline{v}_n) = 0$ with $\hat{q}(\underline{v}_n) = 0$ and $u_n(\overline{v}_n) = \overline{v}_n - p^*$ with $\hat{q}(\overline{v}_n) = 1$. Since $u_n$ is convex, nondecreasing and 1-Lipschitz, $u_n = u_p$ outside $(\underline{v}_n, \overline{v}_n)$ and $ u_p \leq u_n \leq \overline{v}_n-p^*$ on $[\underline{v}_n,\overline{v}_n]$. Therefore,
    \begin{align*}
        \sup_{v \in V} |u_n(v) - u_p(v)| \leq \overline{v}_n - p^* \to 0,
    \end{align*}
    implying $u_p \in \mathcal{M}$ by compactness of $\mathcal{M}$, as required.
\end{proof}

The following is an analogue of \cref{lem: testing belief}, where the testing belief is changed to $\widehat{\mu}_{\underline{V},p^*}$ instead. The proof is exactly the same.
\renewcommand{\thelemma}{\ref{lem: testing belief}$'$}
\begin{lemma}
   An option $(q_i,t_i)$ is competing, strictly dominated by the option $(q_p,t_p)$, or weakly but not strictly dominated, if and only if $U_i(\widehat{\mu}_{\underline{V},p^*})$ is positive, negative, or zero, respectively.
\end{lemma}
\renewcommand{\thelemma}{\arabic{lemma}}
Using the previous lemma, \cref{lem: no undominated contract} still works: any menu $\mathcal{M}$ that weakly dominated $\mathcal{M}_{two}$ cannot contain a competing option under $u_p$. We show by using the same construction of the information structure with a small modification on the eccentric type to have belief $F_{[\underline{V},\underline{V}+\eta] \cup [p^*,p^*+\epsilon]}$, which converges to $\widehat{\mu}_{\underline{V},p^*}$, so that the buyer prefers $u_p$ under $\mathcal{M}_{two}$. The remaining argument remains the same.

\cref{lem: dominated is knife-edge} also similarly follows:
\renewcommand{\thelemma}{\ref{lem: dominated is knife-edge}$'$}
\begin{lemma} \label{lem: dominated is knife-edge: left-skewed}
     Suppose $(q_i,t_i)$ is weakly dominated by $(q_p,t_p)$, then either
    \begin{itemize}
        \item a buyer strictly prefers $(q_{p} , t_{p})$ to $(q_i,t_i)$ for every belief $\mu \ne \widehat{\mu}_{\underline{V},p^*}$ that has mean $v_0$, or
        \item it is a flattened single option: there exists $\gamma \in [0,1]$ such that $u_i(v) = \gamma (v-v_0)$ for every $v \leq p^*$.
    \end{itemize}
    Moreover, if $u_i \ne u_p$ and a buyer is indifferent between $(q_i,t_i)$ and $(q_{p},t_{p})$, his belief's support is contained in $[\underline{V},p^*].$
\end{lemma}
\renewcommand{\thelemma}{\arabic{lemma}}

Finally, we prove the second half of \cref{prop: two option undominated}.
\begin{proof} [Remaining proof of \cref{prop: two option undominated}]
Consider any belief $\mu \ne \widehat{\mu}_{\underline{V},p^*}$. If $\text{supp } \mu \not\subseteq [\underline{V},p^*]$, then buyers choose the option $(q_p,t_p)$ within the menu $\mathcal{M}_{two}$. From \cref{lem: no undominated contract}, there is no competing option against $(q_p,t_p)$ in $\mathcal{M}$, and $(q_p,t_p) \in \mathcal{M}$, so he is indifferent between  his chosen option and $(q_p,t_p)$. Hence, \cref{lem: dominated is knife-edge: left-skewed} implies buyers also choose the option $(q_p,t_p)$ within the menu $\mathcal{M}$ as well.

Next, if $\text{supp } \mu \subseteq [\underline{V},p^*]$, then buyers choose the option $(q_o,t_o)$ within the menu $\mathcal{M}_{two}$, yielding profit $v_0-c$. From  \cref{lem: dominated is knife-edge: left-skewed}, buyers choose some flattened single option $u_i$ within the menu $\mathcal{M}$, where $u_i(v) = \gamma(v-v_0)$ for every $v \leq p^*$. Hence, the option $u_i$ gives buyer whose valuation lower than $p^*$ the good with probability $\gamma$ with total payment $\gamma v_0$. The seller thus earns profit $\gamma(v_0-c)$ from belief $\mu$, which is weakly less than what she gets from the menu $\mathcal{M}_{two}.$

These together imply the seller earns weakly more from $\mathcal{M}_{two}$ than from $\mathcal{M}$ for every belief $\mu \ne \widehat{\mu}_{\underline{V},p^*}$. Because the belief $\widehat{\mu}_{\underline{V},p^*}$ happens with probability zero under any information structure, the seller's profit under $\mathcal{M}_{two}$ is always weakly greater than $\mathcal{M}$, contradicting the fact that $\mathcal{M}$ weakly dominates $\mathcal{M}_{two}$, as required.

\end{proof}

All machinery we have developed directly implies that optimality under $\tau^*$ does not give robust optimality as discussed in \cref{sec: prelim force conflict}:

\begin{proposition} \label{prop: conflict and impossible saddle point}
    Suppose the cost and skewness conflict: either $v_0>c$ and $F$ is strictly left-skewed, or $v_0<c$ and $F$ is strictly right-skewed, and the maximizer in \cref{lem: optimal left-skewed under canonical} is unique. Then, no mechanism forms a saddle point with the nested-pair information structure $\tau^*$.
\end{proposition}
\begin{proof} [Proof of \cref{prop: conflict and impossible saddle point}]
    We consider the case $v_0>c$. Suppose a contradiction that there exists a menu $\mathcal{M}$ such that $(\mathcal{M},\tau^*)$ forms a saddle point of the seller's maxmin optimization problem. Hence, $\mathcal{M}$ is optimal under the information structure $\tau^*$, so \cref{lem: unique on support left-skewed} applies since its proof uses only optimality against $\tau^*$. Consequently, $\Pi(\mathcal{M}; \tau) \geq \Pi(\mathcal{M};\tau^*) = \Pi(\tau^*)$ for every $\tau \in \mathcal{T}(F).$

We consider an information structure $\tau =\delta_F$, where the only belief on support is the belief according to $F$. The earlier proof shows that there is no competing option against $(q_p,t_p)$ in $\mathcal{M}$: the information structure $\tau'$ constructed earlier satisfies $\Pi(\mathcal{M}_{two};\tau') = \Pi(\tau^*)$, so a competing option would give $\Pi(\mathcal{M},\tau') < \Pi (\tau^*)$.
Moreover, \cref{lem: dominated is knife-edge: left-skewed} shows that this type of buyers strictly prefers $(q_p,t_p)$ to every dominated options because $\text{supp } F \not\subseteq [\underline{V},p^*]$. Hence, the buyer with belief $F$ chooses $(q_p,t_p),$ inducing the revenue
\begin{align*}
    (\overline{v}^* -c)(1-F(\overline{v}^*)) < (F(\overline{v}^*) - F(\underline{v}^*))(v_0-c) + (\overline{v}^* - c) (1-F(\overline{v}^*)) = \Pi(\tau^*),
\end{align*}
which contradicts the definition of a saddle point that $\tau^*$ is the worst information structure against the mechanism $\mathcal{M}$, as required.
\end{proof}

\subsection{Details of the numerical experiment} \label{app: numerical experiment}
\paragraph{Computation of boundary at extreme costs} We focus on increasing density with cost below mean. From the proof \cref{prop: small cost}, we show that the single option is uniquely robustly optimal if the following statement is true:
\begin{align} \label{eqn: first verify}
    \inf_{\underline{v} \leq c} (v_0 - \underline{v})^2 f(\underline{v}) \geq \sup_{\overline{v} \in [v_0,\overline{V}_c]} (v_0 - \overline{v})^2 f(\overline{v}).
\end{align}
Another sufficient condition of the optimality of the single option is from the constant-weight construction of Case~2 in the
proof of \cref{prop: small cost}. Feasibility require that there exists $\alpha \in [0,1]$ such that
\begin{align*} 
    \alpha \geq \frac{v_0 - \underline{V}}{\overline{V} - \underline{V}}, \quad \sup_{u \leq c} f(u) \leq \bigg( \frac{1-\alpha}{\alpha} \bigg) ^2 \inf_{u \in [\overline{v}_\alpha(c),\overline{v}_\alpha(0)]} f(u).
\end{align*}
Since $f$ is increasing, the above condition is equivalent to 
\begin{align}
    f(c) \leq \bigg( \frac{1-\alpha}{\alpha} \bigg) ^2 f(\overline{v}_\alpha(c)).  \label{eqn: second verify}
\end{align}
In the numerical experiment, we choose $\alpha = \frac{v_0 - \underline{V}}{\overline{V} - \underline{V}} = v_0$ and then verify either \eqref{eqn: first verify} or \eqref{eqn: second verify}.

\paragraph{Computation of boundary at deterministic mechanisms} Denote information structure $\tau(c)$ as the non-nested-pair information structure constructed in Case 1 of the proof of \cref{prop: small cost} (denoted $\tau_0$), where the general belief pools valuations over $[c,v_0] \cup [\overline{V}_c, \overline{V}]$. We show that the optimal total profit under $\tau(c)$ is bounded above by
\begin{align*}
p_1 (v_0-c) + (1-p_1) \sup_{(q,t)}  \bigg\{\int\text{Rev}_{q,t}(\mu)\tau^{np}(F_{S_1})(d\mu)  \bigg\}.
    \end{align*}
Solving for the optimization subproblem under the restriction to deterministic mechanisms is simple. By \cref{lem: two options}, it is sufficient to consider two options: one with outright option and another with the screening option parametrized by $\overline{v}^*,p_h,$ and $p_l$. Fixing $\overline{v}^*_c$, there are only two candidates of $(p_h,p_l)$ left to consider because of profit linearity in strike $p_h-p_l$:
\begin{itemize}
    \item (Lowest possible strike $p_h-p_l = \underline{v}^*_c$) $p_l = v_0 - \underline{v}^*_c$, and $p_h = v_0$. This induces a further reduction to a single option
    \item (Highest possible strike $p_h-p_l = \overline{v}^*_c$) $p_l = 0$, and $p_h = \overline{v}^*_c$.
\end{itemize}
Hence, a single option solves the optimization subproblem if and only if
\begin{align}
    &\sup_{\overline{v}^*_c} (v_0-c) - (\underline{v}^*_c-c)F_{S_1}(\underline{v}^*_c) \nonumber \\ & \quad \quad\geq \sup_{\overline{v}^*_c} (v_0-c) (F_{S_1}(\overline{v}^*_c) - F_{S_1}(\underline{v}^*_c)) + (\overline{v}^*_c - c) (1- F_{S_1}(\overline{v}^*_c)), \label{eqn: numerical deterministic SOFP}
\end{align}
where the LHS and RHS are the profits induced by the single-option with strike $\underline{v}^*_c$ and the two-options with $p_l = 0$ and $p_h = \overline{v}^*_c$. As in the proof of \cref{prop: small cost}, if a single option solves the optimization subproblem, it must solve the optimization problem under $\tau(c)$ as well. So the region of robustly optimal mechanism among deterministic mechanisms of \cref{fig:regime-and-loss} is exactly when the condition \eqref{eqn: numerical deterministic SOFP} holds, which requires just a one-dimensional computation.

For the uniqueness part, this follows directly from the proof of uniqueness in \cref{prop: small cost} since it just requires a single option is the only realized allocation for beliefs in the support $\tau^{np}(F_{S_1})$ is unique. Hence, we do not need to check all possible mechanisms but just verify whether the condition \eqref{eqn: numerical deterministic SOFP} holds under strict inequality. By \cref{lem: generic}, all but countably many costs are generic.


\section{Omitted Proofs from \cref{sec: Bayes vs maxmin}}
This appendix collects the proofs of \cref{prop: Bayes vs Robust,prop: quantitative value of info}.
\subsection{Proof of \cref{prop: Bayes vs Robust}}
\begin{proof} [Proof of \cref{prop: Bayes vs Robust}] \label{app: value of info proof}
    The first part is intuitive. If the seller sells everything upfront at price $v_0$, his net profit is $v_0-c.$ This implies
    \begin{align*}
        \Pi^*_{Bayes}(c) \geq \Pi^*(c) \geq v_0-c. 
    \end{align*}
    On the other hand, profit is bounded above by the social welfare:
    \begin{align*}
        \Pi^*(c)  \leq \Pi^*_{Bayes}(c) \leq \Ex_v[\max\{v-c,0\}].
    \end{align*}
    This implies
    \begin{align*}
        \lim_{c \to \underline{V}} \Delta_\Pi (c) \leq \lim_{c \to \underline{V}} \big(\Ex_v[\max\{v-c,0\}] - (v_0-c)\big) = 0,
    \end{align*}
    so $\lim_{c \to \underline{V}} \Delta_\Pi (c) = 0$, as required. When cost is high, we have
    \begin{align*}
        \lim_{c \to  \overline{V} } \Delta_\Pi(c) \leq \lim_{c \to \overline{V} } \Ex_v[\max\{v-c,0\}] = 0,
    \end{align*}
    so $\lim_{c \to \overline{V} } \Delta_\Pi(c) = 0$, as required.

    Next, we show the third part. Under the Bayesian setting, a buyer's type $t$ chooses the option with strike
    \begin{align*}
        p^*_t(c) = \frac{c - \lambda(t)v_0}{1 - \lambda(t)}. 
    \end{align*}
    Since $ v = v_0 + t\epsilon_t$, the distribution of $v$ must be symmetric because $\epsilon_t$ is also symmetric. \cref{thrm: optimal symmetric} implies the robustness payoff can be obtained using the following:
    \begin{align*}
        \Pi^*(c) = \max_{p} \Big\{\max\{v_0 -p,0\} + (p-c)(1-F(p)) \Big\}.
    \end{align*}
    Let $p^*_{Robust}(c)$ be a maximizer of the above problem. Consider that
    \begin{align*}
        \Pi^*(v_0) = \max_{p} \Big\{\max\{v_0 -p,0\} + (p-v_0)(1-F(p)) \Big\},
    \end{align*}
    which cannot be maximized at $v_0$ because otherwise $\Pi^*(v_0) = 0$. Hence, the maximizer of $\Pi^*(v_0)$ is at some $p=\underline{v}^*_0$ and $p=\overline{v}^*_0$  such that $v_0 \in (\underline{v}^*_0,\overline{v}^*_0)$.\footnote{Setting $p = \underline{v}$ and $p = \overline{v}$ gives the same revenue since $F$ is symmetric.} Hence,
    \begin{align*}
        \lim_{c \uparrow v_0} p^*_{Robust}(c) = \underline{v}^*_0 < v_0, \quad \lim_{c \downarrow v_0} p^*_{Robust}(c) = \overline{v}^*_0 > v_0, 
    \end{align*}
    Note that 
    \begin{align*}
        \lim_{c \to v_0} p^*_{\underline{t}}(c) =  \lim_{c \to v_0}\frac{c - \lambda(\underline{t})v_0}{1-\lambda(\underline{t})} = v_0.
    \end{align*}
    We consider the following two cases:

    \textbf{Case 1: $c < v_0$.} This implies
    \begin{align*}
        \lim_{c \uparrow v_0} p^*_{\underline{t}}(c) > \lim_{c \uparrow v_0} p^*_{Robust}(c).
    \end{align*}
    Hence, there exists $\underline{c} < v_0$ such that for every $c \in [\underline{c},v_0]$, $p^*_{\underline{t}}(c) > p^*_{Robust}(c)$.
    Since $\lambda$ is decreasing, we have $p^*_t(c) \geq p^*_{\underline{t}}(c)$, so 
    \begin{align*}
         p^*_{Robust}(c) < p^*_t(c) < c,
    \end{align*}
    as required.

    \textbf{Case 2: $c > v_0$.} This implies
    \begin{align*}
        \lim_{c \downarrow v_0} p^*_{\underline{t}}(c) < \lim_{c \downarrow v_0} p^*_{Robust}(c).
    \end{align*}
    Hence, there exists $\underline{c} > v_0$ such that for every $c \in [\underline{c},v_0]$, $p^*_{\underline{t}}(c) < p^*_{Robust}(c)$.
    Since $\lambda$ is decreasing, we have $p^*_t(c) \leq p^*_{\underline{t}}$,
    \begin{align*}
         p^*_{Robust}(c) > p^*_t(c) > c,
    \end{align*}
    as required. The efficiency part directly follows.

    Lastly, we prove the second part. \cite{Courty2000seqscreening} argues that the Bayesian setting solves the following relaxed optimization problem:
    \begin{align*}
        \Pi_{Bayes}(c) = \max_{q(t,v)}\Ex_{t,v}\Big[\big(v-c - (v-v_0) \lambda(t) \big)q(t,v)\Big].
    \end{align*}
    The envelope condition gives
    \begin{align*}
        \frac{d \Pi_{Bayes}(c)}{dc} = - \Ex_{t,v}\big[q^*_{Bayes}(t,v; c)\big],
    \end{align*}
    where $q^*_{Bayes}(t,v; c)$ is the optimal mechanism under the Bayesian setting. Similarly, the guaranteed value is given by
    \begin{align*}
        \Pi_{Robust}(c) = \max_{p} \Big\{\max\{v_0 -p,0\} + (p-c)(1-F(p)) \Big\}.
    \end{align*}
    Hence, the envelope condition gives
    \begin{align*}
        \frac{d \Pi_{Robust}(c)}{dc} = - \Ex_{t,v}[q^*_{Robust}(t,v; c)],
    \end{align*}
    where $q^*_{Bayes}(t,v; c)$ is the optimal mechanism under the maxmin setting. This implies
    \begin{align}
        \frac{d \Delta_\Pi}{dc}= -\Ex\big[q^*_{Bayes}(t,v; c) - q^*_{Robust}(t,v; c)\big]. 
    \end{align}
    We showed in the third part that $q^*_{Bayes}(t,v; c) \leq q^*_{Robust}(t,v; c)$ for all $t$ and $v$ with some strict inequality if $c \in [\underline{c},v_0]$. Hence, $\frac{d\Delta_\Pi }{dc} >0$, implying $\Delta_\Pi(v_0) > \Delta_\Pi(c)$ for every $c \in [\underline{c},v_0]$.

    Similarly, we know $q^*_{Bayes}(t,v; c) \geq q^*_{Robust}(t,v; c)$ for all $t$ and $v$ with some strict inequality if $c \in [v_0, \overline{c}]$. Hence, $\frac{d\Delta_\Pi}{dc} <0$, implying $\Delta_\Pi(v_0) > \Delta_\Pi(c)$ for every $c \in [v_0,\overline{c}]$. These together imply local optimality of $\Delta_\Pi$ at $ c = v_0$, concluding the second part. 
\end{proof}

\subsection{Proof of \cref{prop: quantitative value of info}}
\begin{proof} [Proof of \cref{prop: quantitative value of info}]
    First, we show that $\rho_H \geq 2$. Let $h$ be the density of $H$. Unimodality implies $h$ is nonincreasing over $[0,\infty)$, so $1-H$ is convex over such interval. For any $v > 0$, Jensen's inequality implies
    \begin{align*}
        \frac{1}{2v}\int_0^{2v} \big( 1-H(u)\big) du  \geq 1 - H\bigg(\frac{1}{2v} \int_0^{2v} u du\bigg) = 1 -H(v).
    \end{align*}
    Hence,
    \begin{align} \label{eqn: rhoH >= 2}
        & 1 - H(v) \leq \frac{1}{2v} \int_0^{2v} \big( 1-H(u)\big) du \leq \frac{1}{2v} \int_0^{\infty} \big( 1-H(u)\big) du = \frac{1}{2v} \Ex[\epsilon^+],
    \end{align}
    implying $\rho_H \geq 2$, as required. The equality holds when $H$ is uniform.

    Next, we show that $\Pi_{Bayes}(v_0) = \underline{t} \Ex[\epsilon^+].$ \cite{Courty2000seqscreening} argues that, when $\lambda$ is decreasing and below $1,$
    \begin{align*}
        \Pi_{Bayes}(c) = \Ex\big[\varphi_c(t,v)^+ \big], \qquad  \varphi_c(t,v) = (v-c) - (v-v_0) \lambda(t).
    \end{align*}
    Hence,
    \begin{align*}
        \Pi_{Bayes}(v_0) &= \Ex\big[ (v-v_0)^+ \big( 1-\lambda(t) \big)\big] \\ 
        &= \Ex\big[\epsilon^+t \big] -  \Ex \bigg[ \epsilon^+ t \cdot \frac{1-G(t)}{tg(t)} \bigg] \\
        &= \Ex \epsilon^+ \cdot \bigg( \Ex t -  \int_{\underline{t}}^{\overline{t}} \big(1-G(t)\big) dt\bigg) \\ 
        &= \underline{t} \cdot \Ex \epsilon^+.
    \end{align*}
    When $G$ is degenerate, the seller extracts the full surplus $\Ex[(v-v_0)^+] = \underline{t}\Ex\epsilon^+$, so the formula also holds. By \cref{thrm: full characterization}, the robust optimum for $c=v_0$ can be obtained by a single fully refundable option with strike $p>v_0$, implying
    \begin{align*}
        \Pi_{Robust}(v_0) &= \max_{p \geq v_0} (p-v_0)\big(1 - F(p) \big) \\
        &= \max_{p \geq v_0}\Ex_t\bigg[(p-v_0)\bigg(1-H\Big(\frac{p-v_0}{t} \Big)\bigg)  \bigg] \\
        &\leq \Ex_t\bigg[t \max_{p \geq v_0}\frac{p-v_0}{t} \bigg(1-H\Big(\frac{p-v_0}{t} \Big)\bigg)  \bigg] \\
        &\leq  \Ex[t] \cdot \max_u u(1-H(u)).
    \end{align*}
    These together imply 
    \begin{align*}
        \frac{\Pi_{Bayes}(v_0)}{\Pi_{Robust}(v_0)} \geq \rho_H \cdot \frac{\underline{t}}{\Ex t}.
    \end{align*}
    For the upper bound, consider that
    \begin{align*}
        \Pi_{Robust}(v_0) &= \max_{p \geq v_0}\Ex_t\bigg[(p-v_0)\bigg(1-H\Big(\frac{p-v_0}{t} \Big)\bigg)  \bigg] \\
        &\geq \max_{p \geq v_0}(p-v_0)\bigg(1-H\Big(\frac{p-v_0}{\underline{t}} \Big)\bigg) \\
        &= \underline{t}\cdot \max_u u(1-H(u)).
    \end{align*}
    Hence,
    \begin{align*}
        \frac{\Pi_{Bayes}(v_0)}{\Pi_{Robust}(v_0)} \leq \rho_H,
    \end{align*}
    as required. When $G$ is degenerate and $c =v_0$, there is only one belief type, implying $\Ex t = \underline{t}$, so the upper and lower bounds of  $\frac{\Pi_{Bayes}(v_0)}{\Pi_{Robust}(v_0)}$ coincide, obtaining the equality.
\end{proof}

\section{Proofs and Additional Results for Ambiguity about the Mean} \label{app: mean heterogeneity proof}
This appendix defines the \emph{left-curtain coupling} of \cite{Beiglbock2016MOT} and proves \cref{prop: optimality mean ambiguity}. We then give an example in which pure screening at the contracting stage is robustly optimal under large mean heterogeneity.

For an information structure $\tau$, let $F_{\tau,0}(u) \coloneqq \tau(\{\mu: m(\mu) \leq u\})$ denote the distribution of the buyer's prior mean. For a distribution $F_0$ supported on $[v_0-\epsilon,v_0+\epsilon]$, let $\mathcal{T}(F_0,F) \coloneqq \{\tau \in \mathcal{T}^\epsilon(F): F_{\tau,0} = F_0\}$ be the information structures that are also consistent with $F_0$. We prove a stronger version of \cref{prop: optimality mean ambiguity}: the adjusted single option is still robustly optimal among deterministic mechanisms even if the seller knows the distribution of means, i.e., with $\mathcal{T}^\epsilon(F)$ replaced by $\mathcal{T}(F_0,F)$, for every $F_0$ with mean $v_0$, supported on $[v_0-\epsilon,v_0+\epsilon]$ with density $f_0 \geq \kappa_0/\epsilon$, where $\kappa_0 \in (0,\frac{1}{2}]$ is fixed, but the threshold $\overline{\epsilon}$ may depend on $\kappa_0.$ 

Since $F$ has a positive density on its interval support and $F_0$ is an atomless mean-preserving contraction $F$, the left-curtain coupling admits the explicit representation of \citet{henrylabordere2016martingalecoupling}, which we adopt as our definition. For the distributions of means $F_0$, $f_0>f$ on $(v_0-\epsilon,v_0+\epsilon)$ and $f_0 = 0 \leq f$ elsewhere for small $\epsilon$, which is the dispersion assumption of \citet{hobson2015forwardstraddle}. Hence the left-curtain coupling has the following binary form \citep{hobson2022leftcurtain}.

\begin{definition}[Left-curtain coupling]\label{def:leftcurtain}
The \emph{left-curtain coupling} from $F_0$ to $F$ is the martingale coupling
$\tau^*_\epsilon\in\mathcal T(F_0,F)$, the set of information structures $\tau$ with $F_\tau = F$ whose distribution of belief means is $F_0$, under which each prior mean $m$ is sent to a binary belief
\begin{align*}
    \mu_{m}
  \;=\;
  \overline\alpha(m)\,\delta_{\overline v(m)}
  + \underline\alpha(m)\,\delta_{\underline v(m)},
  \qquad
  \underline v(m)\le m\le \overline v(m),
\end{align*}
so that $\text{supp }\tau^*_\epsilon=\{\mu_{m}:m\in\operatorname{supp}F_0\}$, and the weight
$\overline\alpha(m)=1-\underline\alpha(m)$ is pinned by the martingale condition,
$\underline\alpha(m)\,\underline v(m)+\overline\alpha(m)\,\overline v(m)=m$.
The coupled atoms $\underline v(\cdot)$ and $\overline v(\cdot)$ are, respectively,
nonincreasing and nondecreasing, and are determined by matching the mass and the mean
of the beliefs of all valuation means below $m$ to $F$ on the coupled interval:
\begin{align}
  F_0(m)
  &= F\!\big(\overline v(m)\big)-F\!\big(\underline v(m)\big),
  \label{eqn:lc-mass}\\[2pt]
  \mathbb E_{v\sim F_0}\!\big[v | v \leq m \big]
  &= \mathbb E_{v\sim F}\!\big[v | v\in[\underline v(m),\overline v(m)]\,\big].
  \label{eqn:lc-mean}
\end{align}
Moreover,, $\tau^*$ processes $F_0$ from the left: for every $M$,
\[
  \tau^*\big(\{\mu_{m}:m\le M\}\big)=F_0(M).
\]
\end{definition}

The coupling is characterized by \emph{left-monotonicity}: there are no
$m<m'$ in $\text{supp }F_0$ such that an atom of $\mu_{m'}$ lies strictly
inside $\big(\underline v(m),\overline v(m)\big)$. Intuitively, beliefs with higher means are more dispersed. Left-monotonicity is the defining
property of the left-curtain coupling \citep{Beiglbock2016MOT}, and it pins down
$\tau^*_\epsilon$ uniquely among martingale couplings in $\mathcal T(F_0,F)$.

\subsection{Proof of \cref{prop: optimality mean ambiguity}}
Throughout the proof, fix $F_0$ as above and let $\tau^*_\e$ be the left-curtain coupling from $F_0$ to $F$. Since the adjusted single option earns the same profit under every $\tau \in \mathcal{T}^\epsilon(F)$, it suffices to show it is optimal against $\tau^*_\epsilon$ among deterministic mechanisms. Denote each binary belief with mean $m$ in the left-curtain coupling as 
    \begin{align*}
        \mu^\e_m  =   \overline{\alpha}_\epsilon(m) \delta_{\overline{v}^\epsilon(m)} + \underline{\alpha}_\epsilon(m) \delta_{\underline{v}^\epsilon(m)}.
    \end{align*}
    To lighten notation we suppress $m$ throughout this subsection, writing $\overline{v}^\e$ and $\underline{v}^\e$ instead of $\overline{v}$ and $\underline{v}$.
    
    Then, \cref{eqn:lc-mean} is equivalent to
    \begin{align*}
        \int_{v_0-\epsilon}^{m} u f_0(u)du &= \int_{\underline{v}^\epsilon}^{\overline{v}^\epsilon} vf(v)dv.
    \end{align*}
    For every $m \in [v_0-\epsilon,v_0+\epsilon]$.

    We first show $\tau^*_\epsilon$ \emph{almost} preserves the right-skewness:
\begin{lemma} \label{lem: right skewness preserved under mean ambiguity}
    There exists a constant $\Gamma$ independent of $\epsilon$ such that, if $F_0(m) \geq \Gamma\epsilon^{1/3}$, then $\overline\alpha'_\epsilon<0$ and $\underline{\alpha}_\epsilon(m) \geq \frac{1}{3}$.
\end{lemma}

\begin{proof} [Proof of \cref{lem: right skewness preserved under mean ambiguity}]
    Let $\inf_{v \in [\underline{V},\overline{V}]} f(v) = \underline{f} > 0$ and $\sup_{v \in  [\underline{V},\overline{V}]} f(v) = \overline{f}$. Fix $m$. Let $\underline{v}^0$ and $\overline{v}^0$ be paired valuations under the nested-pair information structure of $F$ such that $F_0(m) = F(\overline{v}^0) - F(\underline{v}^0)$.  The Mean Value Theorem implies
    \begin{align*}
        F_0(m) = F(\overline{v}^0) - F(\underline{v}^0) \leq \overline{f} \cdot (\overline{v}^0- \underline{v}^0),
    \end{align*}
    implying $\overline{v}^0- \underline{v}^0 \geq \frac{F_0(m)}{\overline{f}}$. Similarly, $\overline{v}^\epsilon- \underline{v}^\epsilon \geq \frac{F_0(m)}{\overline{f}}$.

\paragraph{Step 1: $|\overline{v}^0 - \overline{v}^\epsilon|$ is $O(\e)$.} Consider that
\begin{align}
    \bigg|\int_{\underline{v}^0}^{\overline{v}^0} vf(v) dv - \int_{\underline{v}^\epsilon}^{\overline{v}^\epsilon} vf(v)dv \bigg| &= \bigg|v_0F_0(m) - \int_{v_0-\epsilon}^{m} uf_0(u)du \bigg| \nonumber \\
        &= \bigg|\int_{v_0-\epsilon}^{m} \underbrace{(v_0-u)}_{\leq \epsilon}f_0(u)du \bigg| \nonumber\\
        &\leq \epsilon F_0(m). \label{eqn: upper bound of closeness}
\end{align}
Next, we derive the lower bound of the LHS. For each $v^+$, define
\begin{align*}
    G(v^+) \coloneqq \int_{v^-}^{v^+} vf(v) dv, \quad v^- \text{ solves $F_0(m) = F(v^+) - F(v^-)$}. 
\end{align*}
The condition of $v^-$ implies $\frac{dv^-}{dv^+} = \frac{f(v^+)}{f(v^-)}.$ Hence, $G'(v^+) = (v^+ - v^-)f(v^+)$. This implies 
\begin{align}
    \bigg|\int_{\underline{v}^0}^{\overline{v}^0} vf(v) dv - \int_{\underline{v}^\epsilon}^{\overline{v}^\epsilon} vf(v)dv \bigg| &=  \Big| G(\overline{v}^0) - G(\overline{v}^\epsilon) \Big| \nonumber\\
    &\geq |\overline{v}^0 - \overline{v}^\epsilon| \cdot \inf_{v^+ \in [\overline{v}^0\wedge \overline{v}^\epsilon, \overline{v}^0 \vee \overline{v}^\epsilon]} (v^+ - v^-)f(v^+) \nonumber \\
    &\geq \frac{\underline{f} F_0(m)}{\overline{f}} |\overline{v}^0 - \overline{v}^\epsilon|. \label{eqn: lower bound of closeness}
\end{align}
\cref{eqn: upper bound of closeness,eqn: lower bound of closeness} thus imply
\begin{align*}
    \big|\overline{v}^0 - \overline{v}^\epsilon \big| \leq \frac{\epsilon \overline{f}}{\underline{f}},
\end{align*}
as required. Moreover, since $F(\overline{v}^0) - F(\underline{v}^0) = F(\overline{v}^\e) - F(\underline{v}^\e) = F_0(m)$, we have $|F(\overline{v}^0) - F(\overline{v}^\e)| = |F(\underline{v}^0) - F(\underline{v}^\e)|$, implying
\begin{align*}
    \big|\underline{v}^0 - \underline{v}^\epsilon \big| \leq \frac{\overline{f}}{\underline{f}} \big|\overline{v}^0 - \overline{v}^\epsilon \big| \leq \frac{\epsilon \overline{f}^2}{\underline{f}^2},
\end{align*}
where the first inequality follows from the Mean Value Theorem.

    \paragraph{Step 2:  $\overline\alpha'_\epsilon<0$}
    We take the first order condition of the system of equations \eqref{eqn:lc-mass} and \eqref{eqn:lc-mean} with respect to $m$:
    \begin{align*}
        f_0 (m) &= \frac{d\overline{v}^{\epsilon}}{dm}f(\overline{v}^\epsilon) - \frac{d\underline{v}^{\epsilon}}{dm}f(\underline{v}^\epsilon) \\
        mf_0(m) &= \frac{d\overline{v}^{\epsilon}}{dm}\cdot \overline{v}^\epsilon f(\overline{v}^\epsilon) - \frac{d\underline{v}^{\epsilon}}{dm} \cdot \underline{v}^\epsilon f(\underline{v}^\epsilon),
    \end{align*}
    implying,
    \begin{align*}
        \frac{d\overline{v}^\epsilon }{dm} = \lambda(m-\underline{v}^\epsilon) f(\underline{v}^\epsilon), \qquad \frac{d\underline{v}^\epsilon }{dm} = \lambda(m -\overline{v}^\epsilon)f(\overline{v}^\epsilon), \qquad \lambda \coloneqq \frac{f_0(m)}{f(\underline{v}^\epsilon) f(\overline{v}^\epsilon) (\overline{v}^\epsilon - \underline{v}^\epsilon)} > 0.
    \end{align*}
    The definition of $\overline\alpha_{\e}(m)$ implies
    \begin{align*}
         \frac{d \overline \alpha_{\e}}{dm} = \frac{(\overline{v}^\epsilon - \underline{v}^\epsilon) - \lambda D}{(\overline{v}^\epsilon - \underline{v}^\epsilon)^2},
    \end{align*}
    where $D \coloneqq (m - \underline{v}^\epsilon)^2f(\underline{v}^\epsilon)- (m-\overline{v}^\epsilon)^2f(\overline{v}^\epsilon)$. Hence, 
    \begin{align*}
        \overline\alpha'_{\e}(m) \leq 0 \iff \lambda D \geq \overline{v}^\epsilon - \underline{v}^\epsilon \iff  f_0(m)D \geq f(\underline{v}^\epsilon) f(\overline{v}^\epsilon) (\overline{v}^\epsilon - \underline{v}^\epsilon)^2.
    \end{align*}
    Since $f_0(m) \geq \kappa_0/\epsilon$ and $f(\overline{v}^\epsilon) (\overline{v}^\epsilon - \underline{v}^\epsilon)^2 \leq \overline{f}^2(\overline{V}-\underline{V})^2$, it suffices to show that $D > \overline{f}^2(\overline{V}-\underline{V})^2\epsilon/\kappa_0$. Consider that    
     \begin{align*}
         &(m - \underline{v}^\epsilon)^2f(\underline{v}^\epsilon) -(m-\overline{v}^\e)^2f(\overline{v}^\e) \\
         &= 
         \underbrace{\Big( (m - \underline{v}^\e)^2f(\underline{v}^\e) - (v_0 - \underline{v})^2f(\underline{v}^0)\Big)}_{=: A} + \underbrace{\Big( (v_0 - \underline{v}^0)^2f(\underline{v}^0) - (v_0 - \overline{v}^0)^2f(\overline{v}^0)\Big)}_{=: B} \\
         & \hspace{10mm} + \underbrace{\Big( (v_0 - \overline{v}^0)^2f(\overline{v}^0)-(m-\overline{v}^\e)^2f(\overline{v}^\e)\Big)}_{=: C}. 
     \end{align*}
    We bound each part in turn:
    \begin{itemize}
        \item \textbf{Bound A.} Consider that $|m -v_0| < \epsilon$ and $|\underline{v}^\e - \underline{v}^0| < \frac{\epsilon \overline{f}^2}{\underline{f}^2}$. Since $f$ is Lipschitz, there must be an absolute constant $\Gamma_a$ such that $|A| < \Gamma_a \epsilon$.
        \item \textbf{Bound B.}
        From uniform right-skewness of $F$, we have $\alpha'(\overline{v})
        \leq -\delta$ for every $\overline{v}$. From the proof of \cref{lem: right-skewed equivalence}, we have
        \begin{align*}
            B &= - \alpha'(\overline{v}^0) f(\underline{v}^0)(v_0 - \underline{v}^0) (\overline{v}^0 - \underline{v}^0)^2 \\
            &\geq \delta \underline{f}(\overline{v}^0 - \underline{v}^0)^2(v_0 - \underline{v}^0)  \\
       &= \delta \underline{f} \alpha(\overline{v}^0) (\overline{v}^0 - \underline{v}^0)^3 \\
       &\geq \delta\underline{f} \alpha_{min}  \bigg(\frac{\Gamma}{\overline{f}} \bigg)^3 \epsilon,
        \end{align*}
     where $\alpha_{min} = \alpha(\overline{V}) > 0$ (as $\alpha$ is decreasing), and the last inequality follows from $F_0(m) \geq \Gamma\e^{1/3}$ and $\overline{v}^0 - \underline{v}^0 \geq \frac{F_0(m)}{\overline{f}}.$
     \item \textbf{Bound C.} We can use the same bound as Bound A. There must be absolute constant $M_c$ such that $|C| < \Gamma_c \epsilon$.
    \end{itemize}
    Combining all these bounds gives
    \begin{align*}
       (m - \underline{v}^\epsilon)^2f(\underline{v}^\epsilon) -(m-\overline{v}^\e)^2f(\overline{v}^\e) \geq \bigg( \delta\alpha_{min}\underline{f}  \bigg(\frac{\Gamma}{\overline{f}} \bigg)^3 - \Gamma_a -\Gamma_c\bigg) \epsilon > \frac{\overline{f}^2 (\overline{V} - \underline{V})^2}{\kappa_0} \epsilon, 
    \end{align*}
   for an appropriate choice $\Gamma>0$ independent of $\epsilon$. Hence, $\overline\alpha'_\epsilon(m) \leq 0$ for every $m$ such that $F_0(m) \geq \Gamma\epsilon^{1/3},$ as required. 

   \paragraph{Step 3: $\alpha(\overline{v}^0) \leq \frac{1}{2}$ for every $\overline{v}^0 > v_0$} Consider that
    \begin{align*}
        \lim_{\overline{v}^0 \downarrow v_0}\frac{d\underline{v}^{0}}{d\overline{v}^{0}} =  \lim_{\overline{v}^0 \downarrow v_0}\frac{(\overline{v}^0 - v_0) f(\overline{v}^0)}{(\underline{v}^0-v_0) f(\underline{v}^0)} = \lim_{\overline{v}^0 \downarrow v_0}\frac{\overline{v}^0 - v_0}{\underline{v}^0-v_0} = \frac{1}{ \lim_{\overline{v}^0 \downarrow v_0} d\underline{v}^{0}/d\overline{v}^{0}} , 
    \end{align*}
    where the last equality is followed by L'Hospital rule. This implies
    \begin{align*}
        \lim_{\overline{v}^0 \downarrow v_0}\frac{d\underline{v}^{0}}{d\overline{v}^{0}} = -1 \implies \lim_{\overline{v}^0 \downarrow v_0} \alpha(\overline{v}^0)  = \frac{1}{2}.
    \end{align*}
    Since $F$ is right-skewed, we must have $\alpha(\overline{v}^0) \leq \frac{1}{2}$ for every $\overline{v}^0 > v_0$.
\paragraph{Step 4: show $\underline{\alpha}_\epsilon(m) > \frac{1}{3}$ for every $m$ such that $F_0(m) \geq \Gamma\epsilon^{1/3}.$}
Consider that
   \begin{align*}
       &\Gamma\epsilon^{1/3} \leq F(\overline{v}^\epsilon) - F(\underline{v}^\epsilon) \leq \overline{f}\big(\overline{v}^\epsilon - \underline{v}^\epsilon \big) 
       \implies  \overline{v}^\epsilon - \underline{v}^\epsilon \geq \frac{\Gamma\epsilon^{1/3}}{\overline{f}}.
   \end{align*}
    Moreover,
    \begin{align*}
        \Big|\big(m - \underline{v}^\epsilon \big) - \big(v_0 - \underline{v}^0 \big) \Big| &\leq |m-v_0| + |\underline{v}^\e - \underline{v}^0| \leq \bigg(1 + \frac{\overline{f}^2}{\underline{f}^2} \bigg)\epsilon, \\
        \Big|\big(\overline{v}^\e - \underline{v}^\e \big) - \big(\overline{v}^0 - \underline{v}^0\big) \Big| &\leq \frac{\overline{f}}{\underline{f}}\bigg(1+\frac{\overline{f} } {\underline{f}}\bigg) \epsilon.
    \end{align*}
    Hence,\footnote{If $|a-c| < x$, $|b-d| < y$, and $b \geq z >y$, then
    \begin{align*}
        \Big| \frac{a}{b} - \frac{c}{d} \Big| \leq \frac{1}{z}\Big( x + \Big|\frac{c}{d}\Big| y \Big)
    \end{align*}}
    \begin{align*}
        \bigg|\frac{m - \underline{v}^\e}{\overline{v}^\e - \underline{v}^\e} - \frac{v_0 - \underline{v}^0}{\overline{v}^0 - \underline{v}^0} \bigg| \leq \frac{\overline{f}}{\Gamma}\bigg(\Big(1 + \frac{\overline{f}^2}{\underline{f}^2} \Big) +   \underbrace{\frac{v_0 - \underline{v}}{\overline{v} - \underline{v}}}_{\alpha(\overline{v}^0)} \cdot \frac{\overline{f}}{\underline{f}}\Big(1+\frac{\overline{f} } {\underline{f}}\Big)\bigg) \epsilon^{2/3} \leq \Gamma^*\epsilon^{2/3}
    \end{align*}
    for some absolute constant $\Gamma^*$, where $\alpha(\overline{v}^0) \leq \frac{1}{2}$. This implies
    \begin{align*}
        \underline{\alpha}_\epsilon(m) = 1 - \overline{\alpha}_\epsilon(m) \geq 1-\alpha(\overline{v}^0) - \Gamma^*\epsilon^{2/3} \geq  \frac{1}{2} - \Gamma^*\epsilon^{2/3} \geq \frac{1}{3} 
    \end{align*}
    for every $m$ such that $F_0(m) \geq \Gamma\epsilon^{1/3}$ and sufficiently small $\epsilon$.
\end{proof}

Next, we modify \cref{lem: no distortion on top,lem: 1-1 must come before 0-1 common mean}. 
We further suppress $\epsilon$ throughout the remaining, writing $\mu_m,\overline{v},\underline{v},\overline{\alpha}$ for the objects of the left-curtain martingale coupling $\tau^*_\epsilon$, and $\overline{v}' \coloneqq \overline{v}(m')$ and $\underline{v}' \coloneqq \underline{v}(m')$. For each belief  $\mu_m$  in the support of the martingale coupling $\tau^*_\epsilon$, there are three (relevant) possible deterministic allocation rules:
\begin{enumerate}
    \item the \emph{no-allocation} rule $(0,0)$: $q\big(\mu_m, \underline{v} \big) = q\big(\mu_m, \overline{v} \big)  = 0$.
    \item the \emph{screening} rule $(0,1)$: $q\big(\mu_m, \underline{v} \big) = 0, $ and $q\big(\mu_m, \overline{v} \big)  = 1$.
    \item the \emph{full-allocation} rule $(1,1)$: $q\big(\mu_m, \underline{v} \big) = q\big(\mu_m, \overline{v} \big)  = 1$.
\end{enumerate}
We say the belief $\mu_m$ is $(i,j)$-type if it corresponds to the rule $(i,j)$, where $(i,j) \in \{(0,0), (0,1), (1,1)\}$. Under the common-mean assumption, having allocation $(0,0)$ is always suboptimal when $v_0 > c$ sue to the cost-force lemma (\cref{lem: no distortion on top}). After relaxing the assumption, \cref{lem: no distortion on top} no longer holds. We begin with useful lemmas telling the order of allocation rules:
\begin{lemma} \label{lem: (0-0) before (0-1) and (1-1)}
    Allocation rule $(0,0)$ must come before $(0,1)$ and $(1,1)$: if there exists $m \in [v_0-\epsilon,v_0+\epsilon]$ such that $\mu_m$ is $(0,0)$-type, then $\mu_{m'}$ is $(0,0)$-type for every $m' \leq m$.  
\end{lemma}
\begin{proof} [Proof of \cref{lem: (0-0) before (0-1) and (1-1)}]
    First, we show that $(0,0)$ must come before $(1,1)$. Suppose a contradiction that there exist $m' < m$ such that $q(\mu_{m'}, \underline{v}') = q(\mu_{m'}, \overline{v}') = 1$ and $q(\mu_{m}, \underline{v}) = q(\mu_{m}, \overline{v}) = 0.$ This implies $t(\mu_{m}, \underline{v}) = t(\mu_{m}, \overline{v}) \eqqcolon t_m $ and  $t(\mu_{m'}, \underline{v}') = t(\mu_{m'}, \overline{v}') \eqqcolon t_{m'} $. ICs at time $0$ for beliefs $\mu_m$ and $\mu_{m'}$ imply
    \begin{align*}
        &m' - t_{m'} \geq - t_{m} \\
        &-t_{m} \geq m - t_{m'},
    \end{align*}
    but this is a contradiction because $m > m'$, as required.

    Next, we show that $(0,0)$ must come before $(0,1).$ Suppose a contradiction that there exist $m' < m$ such that $q(\mu_{m'}, \underline{v}') = 0$, $q(\mu_{m'}, \overline{v}') = 1$, $q(\mu_{m}, \underline{v}) = q(\mu_{m}, \overline{v}) = 0.$ This implies $t(\mu_{m}, \underline{v}) = t(\mu_{m}, \overline{v}) \eqqcolon t_{m} $ The logic is similar to \cref{lem: 1-1 must come before 0-1 common mean}. IC at time $0$ for belief $\mu_{m}$ implies
    \begin{align*}
        -t_{m} &\geq \Ex_{v \sim \mu_{m}}\Big[U(\mu_{m'}, v) \Big]
        > \Ex_{v \sim \mu_{m'}}\Big[U(\mu_{m'}, v) \Big] 
    \end{align*}
    where the last inequality follows from the fact that $\mu_{m} $ dominates $ \mu_{m'}$ in the increasing convex order and $U(\mu_{m'},\cdot)$ is non-decreasing, convex, and strictly convex somewhere in the domain $[\underline{v},\overline{v}]$ because $q(\mu_{m'}, \underline{v}') = 0$ and $q(\mu_{m'}, \overline{v}') = 1$. However,  IC at time $0$ for type $\mu_{m'}$ implies
    \begin{align*}
        \Ex_{v \sim \mu_{m'}}\Big[U(\mu_{m'}, v) \Big] \geq -t_{m},
    \end{align*}
    which contradicts the above inequality, as required.
\end{proof}

\begin{lemma} \label{lem: (1-1) before (0-1) for right-skewed and uncommon mean}
    Consider any $m'<m$. Suppose $\mu_{m'}$ is $(0,1)$-type. Then, $\mu_{m}$ is also $(0,1)$-type if either of the following holds:
    \begin{itemize}
        \item (Right skew): $\overline{\alpha} (m) < \overline{\alpha} (m') $, or
        \item ($m$ and $m'$ are far apart): $\overline{v}' - \underline{v}' < \underline{\alpha}(m) (\overline{v}' - \underline{v})$
    \end{itemize}
\end{lemma}
We partially recover \cref{lem: 1-1 must come before 0-1 common mean} by imposing extra conditions. The first condition is the right-skewed condition. The second condition is when two beliefs are much far apart from each other in the sense that the value of learning of low type $(\overline{v}' - \underline{v}')$ is sufficiently low. The latter part will be useful when we consider belief types whose mean are near $v_0-\epsilon$.
\begin{proof}[Proof of \cref{lem: (1-1) before (0-1) for right-skewed and uncommon mean}]
    Suppose that $\mu_{m'}$ is $(0,1)$-type. We know from \cref{lem: (0-0) before (0-1) and (1-1)} that $\mu_m$ must be either $(0,1)$-type or $(1,1)$-type. Assume a contradiction that $\mu_m$ is $(1,1)$-type. Let 
    \begin{align*}
    t_{\overline{v}'} = t(\mu_{m'},\overline{v}'), t_{\underline{v}'} = t(\mu_{m'},\underline{v}'), \text{ and } t_m = t(\mu_{m},\overline{v}) = t(\mu_m,\underline{v}).
    \end{align*}
    IC-0s for belief types $\mu_m$ and $\mu_{m'}$ respectively imply
    \begin{align*}
    & m - t_m \geq \overline\alpha(m)(\overline{v} - t_{\overline{v}'}) + \underline\alpha(m)(-t_{\underline{v}'}) \\
        &\overline\alpha(m')(\overline{v}' - t_{\overline{v}'}) + \underline\alpha(m')(-t_{\underline{v}'})\geq m' - t_m. 
    \end{align*}
    These two inequalities imply
    \begin{align*}
        &\overline\alpha(m')( - t_{\overline{v}'}) + \underline{\alpha}(m')(-\underline{v}'-t_{\underline{v}'}) \geq -t_m \geq \overline\alpha(m)( - t_{\overline{v}'}) + \underline{\alpha}(m)(- \underline{v} - t_{\underline{v}'}) \\
        \Longrightarrow &(\overline\alpha(m') - \overline\alpha(m)) (t_{\overline{v}'} - t_{\underline{v}'}) \leq \underline{\alpha}(m)\underline{v} - \underline{\alpha}(m')\underline{v}'.
    \end{align*}
    We consider case-by-case:

    \paragraph{Case 1: (Right skew) $\overline{\alpha}(m) < \overline{\alpha}(m')$.} IC-1 for belief type $\mu_{m'}$ implies $t_{\overline{v}'} - t_{\underline{v}'} \geq \underline{v}'$. We must have
    \begin{align*}
        \underline{\alpha}(m)\underline{v} - \underline{\alpha}(m')\underline{v}'\geq (\overline\alpha(m') - \overline\alpha(m)) (t_{\overline{v}'} - t_{\underline{v}'}) \geq (\overline\alpha(m') - \overline\alpha(m)) \underline{v}'  \Longrightarrow \underline{v} \geq \underline{v}',
    \end{align*}
    but this is a contradiction because $\mu_{m}$ is more dispersed that $\mu_{m'}$, as required.

    \paragraph{Case 2: (Not right skew) $\overline{\alpha}(m) \geq \overline{\alpha}(m')$.} IC-1 for belief type $\mu_{m'}$ implies $t_{\overline{v}'} - t_{\underline{v}'} \leq \overline{v}'$. We must have
    \begin{align*}
        &\underline{\alpha}(m)\underline{v} - \underline{\alpha}(m')\underline{v}'\geq (\overline\alpha(m') - \overline\alpha(m)) (t_{\overline{v}'} - t_{\underline{v}'}) \geq (\overline\alpha(m') - \overline\alpha(m)) \overline{v}'  \\
        \Longrightarrow & \underline{\alpha}(m)(\overline{v}' - \underline{v}) \leq \underline{\alpha}(m')(\overline{v}' - \underline{v}') \leq \overline{v}' - \underline{v}',
    \end{align*}
    but this contradicts the second condition of \cref{lem: (1-1) before (0-1) for right-skewed and uncommon mean}, as required.
\end{proof}

Finally, we are ready to show \cref{prop: optimality mean ambiguity}.
\begin{proof}[Proof of \cref{prop: optimality mean ambiguity} (optimality)]
    Let $m^*$ be the threshold such that $F_0(m^*) = \Gamma\epsilon^{1/3}$.
    \paragraph{Step 1: Show that it is suboptimal to assign $\mu_m$ to $(0,1)$-type for every $m \leq m^*$.} Suppose a contradiction that there exist $m' \leq m^*$ such that $\mu_{m'}$ (with support $\{\underline{v}',\overline{v}'\}$) has $(0,1)$-type. \cref{lem: (1-1) before (0-1) for right-skewed and uncommon mean} implies every belief $\mu_m$ with $m > m'$ has $(0,1)$ type if $\overline{v}' - \underline{v}' < \underline{\alpha}(m) (\overline{v}' - \underline{v})$. We will show that the sufficient condition for this is $\underline{v} < v_0-\epsilon - 3\Gamma \epsilon^{1/3}/\underline{f}$. 
    The mean value theorem implies
    \begin{align*}
        F_0(m^*) \geq F_0(m') = F(\overline{v}') - F(\underline{v}') \geq \underline{f} \cdot (\overline{v}' - \underline{v}'),
    \end{align*}
    implying $\overline{v}' - \underline{v}' \leq \Gamma \epsilon^{1/3}/ \underline{f}.$ Hence,
    \begin{align*}
        \overline{v}' - \underline{v}' - \underline{\alpha}(m) (\overline{v}' - \underline{v}_0) < \frac{\Gamma \epsilon^{1/3}}{\underline{f}} - \frac{1}{3}((v_0-\epsilon) - \underline{v}) < 0
    \end{align*}
    because $\underline{\alpha}(m) > 1/3$ from \cref{lem: right skewness preserved under mean ambiguity} for every $\underline{v} < (v_0-\epsilon) -  \frac{3 \Gamma \epsilon^{1/3}}{\underline{f}}$ for sufficiently small $\epsilon>0$, where it applies because $F_0(m) \geq \underline{f} (m -\underline{v}) > 3\Gamma \epsilon ^{1/3}$.
 
    Let $m^*_0$ be a valuation mean such that $\underline{v}^*_0 \coloneqq \underline{v}(m^*_0) = v_0 - \epsilon - 3\Gamma\epsilon^{1/3}/\underline{f}$. Hence, for every $m \geq m^*_0$, belief $\mu_m$ has $(0,1)$-type.

    We will bound $F_0(m^*_0)$ and $\overline{v}^*_0 \coloneqq \overline{v}(m^*_0)$. We know that the conditional mean of $v$ under $F$ between $\underline{v}^*_0$ and $\overline{v}^*_0$ cannot exceed $v_0+\epsilon$:
    \begin{align*}
        &\int_{\underline{v}^*_0}^{\overline{v}^*_0} (v_0+\epsilon  -v ) f(v)dv \geq 0 \\
        \implies& \int^{\overline{v}^*_0}_{v_0+\epsilon}(v - v_0-\epsilon ) f(v)dv \leq \int_{\underline{v}^*_0}^{v_0+\epsilon} (v_0+\epsilon  -v ) f(v)dv \leq \frac{1}{2}\overline{f} \cdot  \bigg(2\epsilon + \frac{3\Gamma \epsilon^{1/3}}{\underline{f}} \bigg)^2. 
    \end{align*}
    If $\overline{v}^*_0 > v_0+\epsilon $ (otherwise there is nothing to show),
    the LHS is bounded below by
    \begin{align*}
        \int_{v_0+\epsilon}^{\overline{v}^*_0} (v-v_0-\epsilon ) f(v)dv \geq \frac{1}{2}\underline{f} \Big(\overline{v}^*_0 - ( v_0+\epsilon) \Big)^2.
    \end{align*}
    Hence, $\overline{v}^*_0  < v_0 + \gamma \epsilon^{1/3}$ for some absolute constant $\gamma$, implying 
    \begin{align*}
        F_0(m^*_0) = F(\overline{v}^*_0) - F(\underline{v}^*_0)  \leq 2\gamma \overline{f} \epsilon^{1/3}.
    \end{align*}
    Thus, the surplus that the seller can extract from beliefs $\mu_m$ swith $m \leq m^*_0$ is bounded above by
    \begin{align*}
        \Ex_{(m,v) \sim \tau^*}[\max\{v-c,0\}1\{m \leq m^*_0\}] \leq (\overline{v}^*_0-c) F_0(m^*_0) \leq 2\gamma(v_0+\gamma-c) \overline{f}\epsilon^{1/3}.
    \end{align*}
    Next, we bound the profit from more extreme beliefs $(m \geq m^*_0)$. Since $\mu_m$ has $(0,1)$ type for every $m \geq m^*_0$,
    We will use the same bound for more extreme types in \cref{thrm: full characterization}: for every $m \geq m^*_0$,
    \begin{align*}
        \overline{\alpha}(m) \hat{t}(\overline{v}) + \underline{\alpha}(m)\hat{t}(\underline{v}) &\leq \overline{\alpha}(m) \hat{t}(\overline{v}^*_0) + \underline{\alpha}(m)\hat{t}(\underline{v}^*_0),
    \end{align*}
    where $\hat{t}(v) = t(\mu_m ,v)$  such that $v \in \{\underline{v}(m),\overline{v}(m)\}$. This implies the profit from types $m \geq m^*_0$ is bounded above by
    \begin{align*}
        &\Ex_{m \sim F_0}\Big[  \Big(\overline{\alpha}(m) \big(\hat{t}(\overline{v}) -c\big) + \underline{\alpha}(m)\hat{t}(\underline{v})\Big) 1\{m \geq m^*_0\}\Big] \\
        &\leq \Ex_{m \sim F_0} \Big[  \Big(\overline{\alpha}(m) \big(\hat{t}(\overline{v}^*_0) -c\big) + \underline{\alpha}(m)\hat{t}(\underline{v}^*_0)\Big) 1\{m \geq m^*_0\}\Big] \\
        &= \Big(1-F(\overline{v}^*_0) \Big)\big( \hat{t}(\overline{v}^*_0) - c \big)+ F(\underline{v}^*_0)\hat{t}(\underline{v}^*_0) \\
        &\leq  \Big(1-F(\overline{v}^*_0) \Big)\big( \hat{t}(\overline{v}^*_0) - c \big)+ F(\underline{v}^*_0) \big(\hat{t}(\overline{v}^*_0) - \underline{v}^*_0 \big) \tag{IC-1 $\mu_{m^*_0}: \underline{v}^*_0 \to \overline{v}^*_0$} \\
        &= (1- F_0(m^*_0)) \hat{t}(\overline{v}^*_0) - c \big(1-F(\overline{v}^*_0) \big) - F(\underline{v}^*_0) \underline{v}^*_0 \\
        &\leq (1- F_0(m^*_0)) \overline{v}^*_0 - c \big(1-F(\overline{v}^*_0) \big) - F(\underline{v}^*_0) \underline{v}^*_0 \\
        &\leq (v_0 - c)(1-F(v_0)) + M_1 \epsilon^{1/3},
    \end{align*}
    for some absolute constant $M_1$ as $F_0(m^*_0)$, $\overline{v}^*_0 - v_0$ and $v_0 - \underline{v}^*_0$ are $O(\epsilon^{1/3})$ from the bounds above. These together imply the seller's profit is bounded above by
    \begin{align*}
    (v_0 - c)(1-F(v_0)) + \Big(M_1 +2\gamma(v_0 + \gamma-c) \overline{f} \Big) \epsilon^{1/3}.
    \end{align*}
    However, if the seller just charges the upfront fee $v_0-\epsilon$ at time $0$ and then the buyer buys it regardless of his belief buys it, she will get profit $v_0-\epsilon -c$ which is larger than the above upper bound when $\epsilon$ is sufficiently small:
    \begin{align*}
        \epsilon < \Bigg( \frac{(v_0-c) F(v_0)}{1+M_1 + 2\gamma (v_0+\gamma -c) \overline{f}} \Bigg)^3,
    \end{align*}
    which is a contradiction, as required.

    \paragraph{Step 2: order allocation types.} Since $\overline{\alpha}$ is decreasing when $ m \geq m^*$ and no $(0,1)$-type allocation for $m < m^*$ from the previous step, \cref{lem: (1-1) before (0-1) for right-skewed and uncommon mean} implies if $m < m'$ and $\mu_m$ is $(0,1)$-type, then so is $\mu_{m'}$. Together with \cref{lem: (0-0) before (0-1) and (1-1)}, there must be $m_0,m_1 \in [v_0-\epsilon,v_0+\epsilon]$ such that 
    \begin{enumerate}
        \item If $m \leq m_0$, then $\mu_m$ is $(0,0)$-type.
        \item If $m\in [m_0,m_1]$, then $\mu_m$ is $(1,1)$-type.
        \item If $m > m_1$, then $\mu_m$ is $(0,1)$-type, implying $m_1 \geq m^*.$
    \end{enumerate}

    \paragraph{Step 3: compute revenue each part in turn}
    \begin{enumerate}
        \item If $m \leq m_0$, the buyer does not buy regardless of his valuation on support, so he must not pay anything by the ex ante participation. Hence, the seller obtains zero profit.
        \item If $m \in [m_0,m_1]$, this is the same as less extreme beliefs in the proof of \cref{thrm: full characterization}. The buyer buys regardless of his valuation on support. From IC-0,  under every belief $\mu_m$ with $m$ in $[m_0,m_1]$ the buyer must buy good with the same total price at time $0$, and this price must be at most $m_0$ by the ex ante constraint of type $\mu_{m_0}$. Hence, the seller obtains profit at most $(m_0-c)\Pr(m \in [m_0,m_1])$.
        \item If $m >  m_1$, this is the same as more extreme beliefs in the proof of \cref{thrm: full characterization}. We can use the same bound as in \cref{thrm: full characterization}. Let $\mu_{m_1}$ has support $\{\underline{v}_1,\overline{v}_1\}$. Then,
        \begin{align*}
        \overline{\alpha}(m) \hat{t}(\overline{v}) + \underline{\alpha}(m)\hat{t}(\underline{v}) &\leq \overline{\alpha}(m) \hat{t}(\overline{v}_1) + \underline{\alpha}(m)\hat{t}(\underline{v}_1),
    \end{align*}
    IC-1 for belief $\mu_{m_1}$ implies $\hat{t}(\overline{v}_1) - \hat{t}(\underline{v}_1) \geq \underline{v}_1$. IC-0 for belief $\mu_{m_1}$ deviating to report belief $\mu_{m_0}$ implies
    \begin{align*}
      \overline{\alpha}(m_1) \big( \overline{v}_1 - \hat{t}(\overline{v}_1)\big) + \underline{\alpha}(m_1) \big( - \hat{t}(\underline{v}_1)\big) \geq \underbrace{m_1-m_0}_{\text{buy upfront with price $m_0$}}  
    \end{align*}
        Since $m >m_1 \geq m^*$, we have $\overline{\alpha}(m) \leq \overline{\alpha}(m_1)$. This implies the net profit from type $m$ is bounded by
        \begin{align*}
            &\overline{\alpha}(m) \big(\hat{t}(\overline{v}) -c\big) + \underline{\alpha}(m)\hat{t}(\underline{v}) \\
            &\leq \overline{\alpha}(m_1) \overline{v}_1+ \Big( \overline{\alpha}(m) - \overline{\alpha}(m_1) \Big)\underline{v}_1 - (m_1-m_0) - c\overline{\alpha}(m)\\
            &= (m_0-c) + \underline{\alpha}(m) (c-\underline{v}_1),
        \end{align*}
        where the last inequality is from $m_1 =  \overline{\alpha}(m_1) \overline{v}_1 +  \underline{\alpha}(m_1) \underline{v}_1$.
        Hence, the seller obtains expected profit from beliefs $\mu_m$ with $m > m_1$ at most
        \begin{align*}
            &\Ex_m\Big[\Big((m_0-c) + \underline{\alpha}(m) (c-\underline{v}_1) \Big) 1 \{m > m_1\} \Big]\\
            &=  (m_0-c)\Pr_{m \sim F_0}(m > m_1) + \Pr_{v \sim F}(v<\underline{v}_1)  \cdot (c-\underline{v}_1).
        \end{align*}
    \end{enumerate}

    \paragraph{Step 4: combine profit and show that $m_0 = v_0-\epsilon$.} The expected total revenue is bounded above by
    \begin{align*}
        \Pi &\leq (m_0-c)\Pr(m \in [m_0,m_1]) + \Big((m_0-c)\Pr(m > m_1) + \Pr(v<\underline{v}_1)  \cdot (c-\underline{v}_1) \Big) \\
        &= (m_0-c) \Pr(m \geq m_0) + (c-\underline{v}_1)\Pr(v<\underline{v}_1) . \\
        &= (m_0-c)(1-F_0(m_0)) + (c-\underline{v}_1)F(\underline{v}_1)
    \end{align*}
    We can  maximize each term. Let $\Pi_0(m) = (m-c)(1-F_0(m))$. Consider that
    \begin{align*}
        \Pi_0'(m) = (1-F_0(m)) - (m-c)f_0(m) \leq 1- (v_0-\epsilon-c)\cdot \frac{\kappa_0}{\epsilon} < 0
    \end{align*}
    for small $\epsilon$, where the first inequality is from the assumption of $f_0$. Hence, $\Pi_0$ is decreasing, implying $\Pi_0(m) \leq \Pi_0(v_0 -\epsilon) = v_0-\epsilon-c$. Thus,
    \begin{align*}
        \Pi &\leq \big((v_0- \epsilon) -c\big) + (c-\underline{v}_1)F(\underline{v}_1),
    \end{align*}
    where the bound is attained by a single option with upfront fee $v_0-\epsilon-\underline{v}_1$ with strike price $\underline{v}_1$, as required.
\end{proof}
\begin{proof}[Proof of \cref{prop: optimality mean ambiguity} (case $v_0 < c$)]
Analogous to \cref{lem: right skewness preserved under mean ambiguity}, $\tau^*$ almost preserves the left-skewness: there exists a constant $\Gamma$ independent of $\epsilon$ such that, if $F_0(m) \geq \Gamma \epsilon^{1/3}$, then $\overline{\alpha}'_{\epsilon}>0$, and $\overline{\alpha}_\epsilon(m) \geq \underline\alpha_{min} \coloneqq \frac{1-\alpha(\overline{V})}{2}$. The proof is the same as that of \cref{lem: right skewness preserved under mean ambiguity} with small modifications. In Bound $B$, uniform left-skewness $\alpha' > \delta$ and $\alpha \geq \frac{1}{2}$ give $B < -\frac{\delta f}{2}\big(\frac{\Gamma}{\overline{f}}\big)^3 \epsilon$, so $D <0$ and $\overline{\alpha}'_\epsilon > 0$ for $\Gamma$ large enough. In Step 4, left-skewness gives $\alpha(\overline{v}^0) \leq \alpha(\overline{V})$, so $\underline{\alpha}_\epsilon (m) \geq 1-\alpha(\overline{V})-\Gamma^* \epsilon^{2/3} \geq \underline\alpha_{min}$ for sufficiently small $\epsilon.$

Step 1 still applies by replacing $\frac{1}{4}$ by $\underline{\alpha}_{min}$, i.e., with $\underline{v}^*_0 \coloneqq v_0 -\epsilon - \Gamma \epsilon^{1/3}/(\underline{\alpha}_{min}\underline{f})$. Only modification in the final comparison is needed. If some $\mu_{m'}$ with $m' \leq m^*$ were $(0,1)$-type, the profit would be at most $(v_0-c)(1-F(v_0)) + O(\epsilon^{1/3})$, which is negative for sufficiently small $\epsilon $ because $v_0<c$, whereas offering nothing earns zero profit. Hence, it is suboptimal to assign $\mu_m$ to $(0,1)$-type for every $m \leq m^*$, where $m^*$ satisfies $F_0(m^*) = \Gamma \epsilon^{1/3}.$

We redo Step 2 of the earlier proof. Instead, we define
\begin{align*}
    m_1 \coloneqq \inf \{m \in V_0: \mu_m \text{ is $(0,1)$-type}\}.
\end{align*}
Hence, $m_1 > m^*$. Together with \cref{lem: (0-0) before (0-1) and (1-1)}, there exists $m_0 \in V_0$ such that
\begin{enumerate}
        \item If $m \leq m_0$, then $\mu_m$ is $(0,0)$-type.
        \item If $m\in (m_0,m_1)$, then $\mu_m$ is $(1,1)$-type.
        \item If $m > m_1$, then $\mu_m$ is either $(0,1)$-type or $(1,1)$-type.
\end{enumerate}
By the definition of $m_1$, it is without loss to assume $\mu_{m_1}$ is $(0,1)$-type. We bound the profit from belief $\mu_{m}$ for $m > m_1$. Let $\mu_{m_1}$ has support $\{\underline{v}_1,\overline{v}_1\}$. Then, using the usual double deviation ($\mu_{m}$ reports $\mu_{m_1}$ and then reports new high and low valuations) yields
\begin{align*}
    &\overline{\alpha}(m) \big( \overline{v} -   \hat{t}(\overline{v})  \big) + \underline{\alpha}(m) \big( \hat{q}(\underline{v}) \underline{v} -   \hat{t}(\underline{v})  \big) \geq \overline{\alpha}(m) \big( \overline{v} -   \hat{t}(\overline{v}_1)  \big) + \underline{\alpha}(m) \big(  -   \hat{t}(\underline{v}_1)  \big) \\
    \implies & \overline{\alpha}(m) \hat{t}(\overline{v}) + \underline{\alpha}(m)\hat{t}(\underline{v}) \leq \overline{\alpha}(m) \hat{t}(\overline{v}_1) + \underline{\alpha}(m)\hat{t}(\underline{v}_1) + \underline{\alpha}(m) \hat{q}(\underline{v}) \underline{v}.
\end{align*}
This implies the net profit from type $m$ is bounded above by
\begin{align*}
     &\overline{\alpha}(m) \big(\hat{t}(\overline{v}) -c\big) + \underline{\alpha}(m)\big(\hat{t}(\underline{v}) - c\hat{q}(\underline{v}) \big) \\
            &\leq  \overline{\alpha}(m) \big(\hat{t}(\overline{v}_1) - c\big) + \underline{\alpha}(m)\hat{t}(\underline{v}_1) + \underline{\alpha}(m) \hat{q}(\underline{v}) (\underline{v} -c) \\
            &\leq \overline{\alpha}(m) \big(\hat{t}(\overline{v}_1) - c\big) + \underline{\alpha}(m)\hat{t}(\underline{v}_1),
\end{align*}
where the last line follows from $\underline{v} < c$ because every valuation mean in $V_0$ is less than $c.$  IC-1 for belief $\mu_{m_1}$ implies $\hat{t}(\overline{v}_1) - \hat{t}(\underline{v}_1) \leq \overline{v}_1$. $P_0$ for belief $\mu_{m_1}$ implies
    \begin{align*}
      \overline{\alpha}(m_1) \big( \overline{v}_1 - \hat{t}(\overline{v}_1)\big) + \underline{\alpha}(m_1) \big( - \hat{t}(\underline{v}_1)\big) \geq 0
    \end{align*}
Since $m>m_1 \geq m^*$, we have $\overline{\alpha}(m) \geq \overline{\alpha}(m_1)$.
These together imply
\begin{align*}
    &\overline{\alpha}(m) \hat{t}(\overline{v}_1)  + \underline{\alpha}(m)\hat{t}(\underline{v}_1) \\
    &=  \overline{\alpha}(m_1) \hat{t}(\overline{v}_1)  + \underline{\alpha}(m_1)\hat{t}(\underline{v}_1) + \big(\overline{\alpha}(m) - \overline{\alpha}(m_1) \big)\big( \hat{t}(\overline{v}_1) - \hat{t}(\underline{v}_1)\big) \\
    &\leq 
    \overline{\alpha}(m_1) \hat{t}(\overline{v}_1)  + \underline{\alpha}(m_1)\hat{t}(\underline{v}_1) + \big(\overline{\alpha}(m) - \overline{\alpha}(m_1) \big)\overline{v}_1  \\
    &\leq \overline{\alpha}(m_1) \overline{v}_1   + \big(\overline{\alpha}(m) - \overline{\alpha}(m_1)\big)\overline{v}_1 \\
    &= \overline{\alpha}(m)\overline{v}_1.
\end{align*}
Hence, the seller obtains profit from $\mu_m$ for $m>m_1$ at most
\begin{align*}
  &\Ex_m\Big[ \Big( \overline{\alpha}(m)(\overline{v}_1-c) \Big) 1\{m > m_1\}\Big]  
  = (\overline{v}_1-c)\big(1-F(\overline{v}_1)\big).
\end{align*}
Therefore, the expected total profit is bounded above by
\begin{align*}
    \Pi  &\leq \underbrace{(m_0-c)}_{<0}\big(F_0(m_1)-F_0(m_0)\big) + (\overline{v}_1-c)\big(1-F(\overline{v}_1)\big) \\
    &\leq  (\overline{v}_1-c)\big(1-F(\overline{v}_1)\big),
\end{align*}
and the upper bound can be attainted by a single fully refundable option with strike $\overline{v}_1$, as required.
\end{proof}

\subsection{Pure screening at the contracting stage can be optimal}
We provide a class of mean-heterogeneity problems where robustly optimal solutions are completely opposite from a single option in the sense that they only screen valuation mean but do not screen final valuation at all. We begin with the definition of relative right-skewness.
\begin{definition}
    The distribution $F$ is \textit{more right-skewed} than the distribution of $F_0$ if $\overline{\alpha}(m)$ is weakly decreasing.
\end{definition}
Intuitively, the right tail of $F$ vanishes faster than that of $F_0$. A nice example of relatively right-skewed distribution is the following. Let $F_0$ and $F$ be the uniform distributions over the supports $[v_0-a,v_0+a]$ and $[v_0-b, v_0-b]$ for some $v_0 \in \mathbb{R}$ and $0 < a<b$, respectively. The support of the left-curtain martingale coupling from $F_0$ to $F$ is
\begin{align*}
    &\Big\{ \frac{b-a}{2b} \delta_{\underline{v}(m)} + \frac{b+a}{2b} \delta_{\overline{v}(m)}: m \in [v_0-a,v_0+a]   \Big\},
\end{align*}
so the weights of the left and right sides are constant over $m$. Hence,  The distribution $F$ is weakly more right-skewed than that of $F_0.$ However, the definition is quite limited, and we leave the general characterization to future work. 

\begin{proposition} \label{prop: mean hetero efficient trade}
    Suppose that trade is efficient $(c=0)$ and the distribution $F$ is more right-skewed than that of $F_0$. Then, among deterministic mechanisms, a robustly optimal mechanism is the posted price mechanism at time $0:$ there exists $p>0$ such that
    \begin{align*}
        q(\mu,v) &= 1\{\Ex_{v \sim \mu}[v] \geq p\}, \\
        t(\mu,v) &= p \cdot  1\{\Ex_{v \sim \mu}[v] \geq p\}.
    \end{align*}
\end{proposition}
The mechanism is simply setting the posted price $p$ at time $0$ with no refund at time $1.$ In other words, it is sufficient for the seller to screen the buyer's expectation valuation only at time $0$ under the assumption of right-skewed distribution and efficient trade. 

Qualitative aspects of mechanism are different from the single option. Single option does not screen the buyer's belief at time $0$, whereas the optimal mechanism does not screen his realized valuation at time $1$. 

\begin{proof}[Proof of \cref{prop: mean hetero efficient trade}]
We can use Step 2 and Step 3 from the previous proof to show that there exist $m_0,m_1 \in V_0 \coloneqq \text{supp } F_0$ that separate $(0,0)$-type, $(1,1)$-type, and $(0,1)$-type, and the expected total revenue is bounded above by
\begin{align*}
\Pi = m_0 (1-F_0(m_0)) - \underline{v}_1F(\underline{v}_1) \leq m_0 (1-F_0(m_0))
\end{align*}
because $\underline{v}_1 \geq 0$. Hence, the bound is attained by a single option with upfront fee $m_0$ with strike price $0$, as required.
\end{proof}

\section{Details on Right-Skewed Distributions} \label{app: right skew verification}
We first provide a necessary and sufficient condition for right-skewed distributions, which will be used to prove \cref{lem: decreasing pdf -> right-skewed}(ii). We then prove \cref{lem: decreasing pdf -> right-skewed}(iii) and verify right-skewness in \cref{table: right-skewed distribution}.

\begin{lemma} \label{lem: right-skewed equivalence}
    $F$ is weakly right-skewed if and only if $(v_0 - \underline{v})^2 f(\underline{v}) \geq (v_0 -\overline{v})^2 f(\overline{v})$ for every pair $(\underline{v},\overline{v}).$
\end{lemma}
\begin{proof} [Proof of \cref{lem: right-skewed equivalence}]
    Differentiating the balance condition gives
\begin{align*}
    \frac{d}{d\overline{v}} \int_{\underline{v}}^{\overline{v}} (v-v_0)f(v) dv = 0 
    &\implies (\overline{v} - v_0)f(\overline{v}) - \underline{v}' (\underline{v} -v_0)f(\underline{v}) = 0 \\
    &\implies  \underline{v}' = \frac{(\overline{v} - v_0)f(\overline{v})}{(\underline{v} -v_0)f(\underline{v})}. 
\end{align*}
Differentiating the Bayes constraint gives
\begin{align*}
    \frac{d}{d\overline{v}} \Big(\alpha(\overline{v})\overline{v} + \big(1 - \alpha(\overline{v}) \big) \underline{v} \Big) = 0 
    &\implies \alpha'(\overline{v})(\overline{v} - \underline{v}) +\Big( \alpha(\overline{v}) + \big(1 - \alpha(\overline{v}) \big) \underline{v}'  \Big) =0 \\
    &\implies  \alpha'(\overline{v}) = -\frac{ (v_0 - \underline{v}) + (\overline{v} - v_0) \underline{v}' }{(\overline{v} - \underline{v})^2}.
\end{align*}
Hence,
\begin{align*}
    \alpha'(\overline{v}) \leq 0 &\iff (v_0 - \underline{v}) + (\overline{v} - v_0) \underline{v}' \geq 0 \iff (v_0-\underline{v})^2 f(\underline{v}) \geq (v_0 - \overline{v})^2 f(\overline{v}),
\end{align*}
as required. 
\end{proof}

\subsection{Proof of \cref{lem: decreasing pdf -> right-skewed}(ii): non-increasing pdf implies weakly right-skewed distribution}
\begin{proof} [Proof of \cref{lem: decreasing pdf -> right-skewed}(ii)]
    The balance condition is equivalent to
    \begin{align*}
        \int_{\underline{v}}^{v_0} (v_0 -v) f(v) dv = \int_{v_0}^{\overline{v}} (v- v_0) f(v) dv.
    \end{align*}
    Since $f$ is non-increasing, we must have
    \begin{align*}
        \int_{\underline{v}}^{v_0} (v_0 -v) f(v) dv \leq \int_{\underline{v}}^{v_0}(v_0-v)dv \cdot f(\underline{v}) = \frac{1}{2}(v_0-\underline{v})^2 f(\underline{v}), \\
        \int_{v_0}^{\overline{v}} (v- v_0) f(v) dv \geq \int_{v_0}^{\overline{v}}(v-v_0)dv \cdot f(\overline{v}) = \frac{1}{2}(v_0-\overline{v})^2 f(\overline{v}).
    \end{align*}
    All of the above inequalities imply
    \begin{align*}
        (v_0-\underline{v})^2 f(\underline{v}) \geq (v_0-\overline{v})^2 f(\overline{v}),
    \end{align*}
    as required.
\end{proof}

\subsection{Proof of \cref{lem: decreasing pdf -> right-skewed}(iii)}

We begin with preliminaries. Let $H$ and $h$ be as in \cref{lem: decreasing pdf -> right-skewed}(iii). Since $F$ is the conditional distribution of $H$ on $V$, every nested pair $(\underline{v},\overline{v})$ of $F$ is also a nested pair of $H$. Hence, it suffices to show that $H$ is weakly right-skewed. In the rest of this subsection, we write $F$ and $f$ for $H$ and $h$, and $\underline{V}$ for the infimum of the support of $H$ (possibly $-\infty$). Let $\varphi^+(s) = f(v_0+s)$ and $\varphi^-(s) = f(v_0-s).$ Define the deviation moments
\begin{align*}
    M^+(s) = \int_{0}^s t\varphi^+(t) dt, \quad M^-(s) = \int_{0}^s t\varphi^-(t) dt.  
\end{align*}

We are ready to prove \cref{lem: decreasing pdf -> right-skewed}(iii).

\begin{proof}[Proof of \cref{lem: decreasing pdf -> right-skewed} (iii)] 
First, we show that $f'(v_0) \leq 0$. Write $g = f'/f$. Then,
\begin{align*}
    \Ex_{F}[g(v)] = \int_{\underline{V}}^\infty f'(v) dv = -f(\underline{V}) \leq 0.
\end{align*}
Since $g$ is convex and $\Ex_F[v] = v_0$, Jensen's inequality gives
\begin{align*}
    g(v_0) \leq \Ex_F[g(v)] \leq 0,
\end{align*}
 implying $f'(v_0)\leq 0$, as desired.

Next, we show that $s \mapsto s/t(s)$ is non-decreasing. Fix $\lambda> 0$ and define a function
\begin{align*}
    P_\lambda(t) \coloneqq M^-(t) - M^+(\lambda t), \quad t \geq 0.
\end{align*}
Then, $P_\lambda(0) = 0$ and $\lim_{t \to \infty}P_\lambda(t) = - \int_{-\infty}^{\infty}(v-v_0) f(v)dv = 0$. Moreover,
\begin{align*}
    P'_{\lambda}(t) = t\big(\varphi^-(t) - \lambda^2  \varphi^+(\lambda t)\big),
\end{align*}
so for $t>0$, $P'_{\lambda}(t) > 0$ if and only if $w_\lambda(t) > 2 \log \lambda$, where $w_\lambda(t) \coloneqq \log \varphi^-(t) - \log \varphi^+(\lambda t)$.

\paragraph{Step 1: $\{t>0: P'_\lambda>0\}$ is an interval} Consider that
\begin{align*}
    w'_\lambda(t) = -g(v_0-t) - \lambda g(v_0+\lambda t).
\end{align*}
Since $g$ is convex, $w'_\lambda$ is concave (hence, quasi-concave). This implies $\{t>0 : w'_\lambda > 0\}$ is an interval. We proved earlier that $g(v_0) \leq 0$. Hence,  $w'_\lambda(0) = - (1+\lambda) g(v_0) \geq 0$, so $\{t>0 : w'_\lambda > 0\} = (0,t_1)$ for some $t_1>0$. This implies $w_\lambda$ is quasi-concave, and thus $\{t>0: P'_\lambda>0\}$ is an interval, as required.

\paragraph{Step 2: $P_\lambda$ is never positive before negative} We show there are no $t_1<t_2$ such that $P_\lambda(t_1) > 0 > P_\lambda(t_2)$.

Suppose a contradiction that such $t_1$ and $t_2$ exist. Write $\{t>0: P'_\lambda>0\} = (a,b)$. This implies $P_\lambda$ is increasing over $(a,b)$ and non-increasing otherwise. Hence, for every $t \in [0,a]$, $P_\lambda(t) \leq P_\lambda(0) = 0$, so $t_1 > a$. For every $t \in [b, \infty)$, $P_\lambda(t) \geq \lim_{s \to \infty} P_\lambda(s) = 0$, so $t_2<b$. Since $a <t_1<t_2<b$, we must have $P_\lambda(t_1) < P_\lambda(t_2)$, which is a contradiction as required.

\paragraph{Step 3: conclude} Suppose $s/t(s)$ is not non-decreasing. Pick $s_1<s_2$ such that $\lambda_1 \coloneqq s_1/t(s_1) > s_2/t(s_2) \eqqcolon \lambda_2$, and fix $\lambda \in (\lambda_2,\lambda_1).$ Rewrite $t_i \coloneqq t(s_i)$, so $t_1<t_2$ and $M^-(t_i) =M^+(s_i).$ Thus,
\begin{align*}
    P_\lambda(t_1) = M^-(t_1) - M^+(\lambda t_1)  > M^-(t_1) - M^+(s_1) = 0,\\
    P_\lambda(t_2) = M^-(t_2) - M^+(\lambda t_2)  < M^-(t_2) - M^+(s_2) = 0,
\end{align*}
so $ P_\lambda(t_1) > 0 > P_\lambda(t_2)$, which contradicts the previous step. Hence, $s/(t(s))$ is non-decreasing and thus $F$ is right-skewed, as required.
\end{proof}
\subsection{Verification of \cref{table: right-skewed distribution}}
Note that $f'(v_0) \leq 0$ is equivalent to $g(v_0) \leq 0$. We verify right-skewness of each distribution in \cref{table: right-skewed distribution}:

\begin{table}[tb] 
\begin{tabular}{|l|l|l|l|} 
\hline
Distribution& pdf& Verification method\\ \hline
Any symmetric distribution& - & $\alpha \equiv 1/2$  \\ \hline
\begin{tabular}[c]{@{}l@{}} Decreasing pdf:\\ exponential, Pareto, power\end{tabular} & -& \cref{lem: decreasing pdf -> right-skewed}(ii)\\ \hline
Gamma$(\alpha,\beta)$& $ \propto x^{\alpha - 1}e^{-\beta x}$ & \begin{tabular}[c]{@{}l@{}}  \cref{lem: decreasing pdf -> right-skewed}(ii) ($\alpha \leq 1$);\\ \cref{lem: decreasing pdf -> right-skewed}(iii) ($\alpha \geq 1$)\end{tabular} \\ \hline
Gumbel& $ \propto \exp \big( - (x+ e^{-x})\big)$& \cref{lem: decreasing pdf -> right-skewed}(iii)\\ \hline
Skew normal, when $\lambda > 0$& \begin{tabular}[c]{@{}l@{}}$ \propto \phi(x) \Phi( \lambda x)$\end{tabular} & \cref{lem: decreasing pdf -> right-skewed}(iii)\\ \hline
Chi$(k)$, $k \geq 1$& \begin{tabular}[c]{@{}l@{}}$\propto x^{k-1}e^{-x^2/2}$\end{tabular} & \cref{lem: decreasing pdf -> right-skewed}(iii)\\ \hline
Weibull$(\lambda,k)$, $k\le k^\ast\approx 3.31$ & $ \propto x^{k-1} e^{-(x/\lambda)^k}$ &   
\begin{tabular}[c]{@{}l@{}}  \cref{lem: decreasing pdf -> right-skewed}(ii) ($k \leq 1$);\\ \cref{lem: decreasing pdf -> right-skewed}(iii) ($k \in [1,2]$);  \\ Numerical ($k \in (2,k^*]$)\end{tabular} \\ \hline
Log-normal$(\mu,\sigma)$& $\propto \frac{1}{x} \exp \big( - \frac{(\log x - \mu)^2}{2\sigma^2} \big)$ & \begin{tabular}[c]{@{}l@{}}  Closed-form pairing\\ (\cref{app: right skew verification}) \end{tabular} \\ \hline

\end{tabular}
\caption{Examples of right-skewed distributions}
\label{table: right-skewed distribution} 
\end{table}

\begin{itemize}
    \item Gamma$(\alpha,\beta)$: $g(x) = \frac{\alpha-1}{x} - \beta$ is convex for $\alpha \geq 1$. When $\alpha \leq 1$, $f$ is decreasing.
    \item Gumbel: $g(x) = -1+ e^{-x}$ is convex.
    \item Skew-normal: $g(x) = -x + \alpha \zeta (\alpha x)$ with $\zeta = \phi/\Phi$ the inverse Mills ratio. It is known that $\zeta$ is decreasing and convex (e.g., \citealp{baricz2008millsratio}).
    \item Chi$(k)$: $g(x) = \frac{k-1}{x} -x$ is convex.
    \item Weibull$(\lambda,k)$: $g(x) = \frac{k-1}{x} - \frac{k}{\lambda^k} x^{k-1}$, and the second term is convex if and only if $k \in [1,2].$ Hence, $g$ is convex for $k \in [1,2]$. When $k \leq 1$, $f$ is decreasing. Weibull is thus right-skewed analytically for $k \leq 2.$ When $k = k^* \approx 3.31$, the mode and the mean coincide.
\end{itemize}
For a log-normal distribution, we will show that every pairing satisfies $\underline{v}\overline{v} = v_0^2$. The truncated-mean formula of a log-normal distribution is given as following (See \cite{johnson1994continuous}): let $X = \exp (Y)$ with $Y \sim N(\mu,\sigma^2)$. Then,
\begin{align*}
    \Ex\big[X| X \in [a,b]\big] = \exp\Big(\mu + \frac{\sigma^2}{2}\Big) \cdot\frac{\Phi\big( \frac{\log b - \mu}{\sigma} - \sigma\big) - \Phi \big(\frac{\log a - \mu}{\sigma} - \sigma\big)}{ \Phi\big( \frac{\log b - \mu}{\sigma} \big) - \Phi \big(\frac{\log a - \mu}{\sigma}\big)}.
\end{align*}
For any $\overline{v}$ and $\overline{v}$ such that $\underline{v}\overline{v} = v_0^2$, we have
\begin{align*}
    \frac{\log \overline{v} - \mu}{\sigma} - \sigma = -\frac{\log \underline{v} - \mu}{\sigma} \implies \Phi \bigg(\frac{\log \overline{v} - \mu}{\sigma} - \sigma\bigg) = 1-\Phi\bigg(\frac{\log \underline{v} - \mu}{\sigma}\bigg).
\end{align*}
Hence, $\Ex\big[X| X \in [\underline{v},\overline{v}]\big] = \exp(\mu + \sigma^2/2)= v_0$, so $\underline{v}(\overline{v}) = v_0^2/\overline{v}$, as required. This implies the high-atom weight is 
\begin{align*}
    \alpha(\overline{v}) = \frac{v_0-\underline{v}}{\overline{v} - \underline{v}} = \frac{v_0-v_0^2/\overline{v}}{\overline{v} - v_0^2/\overline{v}} = \frac{v_0}{\overline{v}+v_0},
\end{align*}
which is strictly decreasing in $\overline{v}$, so $F$ is right-skewed.

\section{Suboptimality of Dynamic Pricing} \label{app: dynamic pricing}
\Cref{sec: model} argued that allowing full mechanisms, rather than restricting to dynamic pricing, is substantive and not an artifact of the instrument space. This appendix makes that precise: dynamic pricing is with loss. A seller who forgoes a contract might instead post a (possibly random) price in each period and let the buyer choose when, if ever, to buy. We show that even random pricing under commitment guarantees no more than the optimal single option, for every distribution.

A dynamic random pricing mechanism is a distribution (or a pricing scheme) $P \in \Delta(\mathbb{R}_+ \times \mathbb{R}_+)$ over price pairs.  The seller commits to $P$, and a pair $(p_0,p_1)$ is drawn. At time $0,$ the buyer observes $p_0$ but not $p_1$ and decides whether to buy at price $p_0$. If not, at time $1,$ the buyer observes $p_1$ and decides whether to buy at $p_1.$

\begin{proposition} \label{prop: suboptimality of dynamic pricing}
The guarantee of any dynamic random pricing mechanism is at most that of the optimal single option.
\end{proposition}
The single option thus outperforms dynamic pricing robustly under the maxmin criterion.
This echoes \cite{Courty2000seqscreening}, where a menu of refund contracts is optimal in the Bayesian benchmark.

\begin{proof}[Proof of \cref{prop: suboptimality of dynamic pricing}]
    Consider a simple information structure $\tau = \delta_{\mu_1}$, where $\mu_1 = F$, i.e., the buyer receives no information at time $0$. Then, the buyer chooses a (mixed) strategy $(\sigma^*_0,\sigma^*_{1,p_0})$, where $\sigma^*_0: \mathbb{R}_+ \to [0,1]]$ is the probability of buying at time $0$ and $\sigma^*_{1,p} : V \times \mathbb{R}_+ \to [0,1]$ is the decision rule of buying at time $1$ given price $p_0$ at time $0$ and true valuation $v$ at time $1.$ The rule $\sigma^*_{1,p_0}$ is trivial by backward induction:
    \begin{align*}
        \sigma^*_{1,p_0}(v,p_1) = 1\{v \geq p_1 \}.
    \end{align*}
    The decision rule at time $0$ might not be monotone, but we know that
    \begin{align*}
        p_0 > v_0 \implies \sigma^*_0(p_0) = 0 \text{ a.s.} 
    \end{align*}
    This is because we can set $\sigma'_0(p_0) = 1\{p_0 \leq v_0\} \sigma^*_0(p_0)$ and $\sigma'_1 = \sigma^*_{1,p_0}$, i.e., $\sigma'$ and $\sigma^*$ share the same strategy whenever $p_0 \leq v_0$ but $\sigma'$ always chooses not to buy at time $0$ when $p_0>v_0$. Hence, if this fails, the buyer's utility is improved by
    \begin{align*}
        \Ex\Big[ \big((v-p_1)1\{v \geq p_1\} - (v_0-p_0)\big) \underbrace{\sigma^*_0(p_0)1\Big\{ p_0>v_0 \Big\}}_{\text{when $p_0>v_0$ and buyer stops}}\Big] > 0
    \end{align*}
    because $(v-p_1)1\{v \geq p_1\} \geq 0$ and $v_0 < p_0$ under such event.

    The buyer's strategy $(\sigma^*_0,\sigma^*_{1,p_0})$ maps to allocation and transfer rules for a buyer with belief $\mu_1$:
    \begin{align*}
        q(\mu_1,v) &= \Ex_{(p_0,p_1) \sim P}\Big[\sigma^*_0(p_0) + \big(1-\sigma^*_0(p_0)\big)1\{v \geq p_1\} \Big] \\
        t(\mu_1,v) &= \Ex_{(p_0,p_1) \sim P}\Big[p_0\sigma^*_0(p_0) + \big(1-\sigma^*_0(p_0)\big)1\{v \geq p_1\} p_1 \Big].
    \end{align*}
    Hence, the profit under the information structure $\tau$ and the pricing scheme $P$ is $\Ex_{v \sim F}[t(\mu_1,v) - cq(\mu_1,v)]$. Consider that
    \begin{align*}
        &v_0q(\mu_1,v_0) - t(\mu_1,v_0) \\
        &= \Ex_{(p_0,p_1) \sim P} \bigg[(v_0-p_0)\sigma^*_0(p_0) + \big(1-\sigma^*_0(p_0)\big) \underbrace{\big( v_0 - p_1 \big) 1\{v_0 \geq p_1\}}_{\geq 0} \bigg],
    \end{align*}
    which is nonnegative because $(v_0-p_0)\sigma^*_0(p_0) \geq 0$. Hence, if the seller just offers a contract $(q(\mu_1,\cdot), t(\mu_1,\cdot))$, then the resulting mechanism is a single option mechanism. Therefore, the profit $\Ex_{v \sim F}[t(\mu_1,v) - cq(\mu_1,v)]$ from this pricing scheme is simply that from a single option. Since $\delta_{\mu_1} \in \mathcal{T}(F)$, the guarantee of $P$ is at most this profit, which is at most the right-hand side of \cref{eqn: guaranteed lower bound}.  
    Equivalently, dynamic random pricing cannot guaranteed the revenue greater than the single option $(q(\mu_1,\cdot), t(\mu_1,\cdot))$, as required.
\end{proof}

\end{document}